\documentclass[11pt]{article}

\usepackage[T1]{fontenc}
\usepackage[utf8]{inputenc}
\usepackage{lmodern}
\usepackage{microtype}
\usepackage{amsmath,amssymb,amsthm}
\usepackage{booktabs}
\usepackage{tabularx}
\usepackage{array}
\usepackage{xcolor}
\usepackage{enumitem}
\usepackage[margin=1in]{geometry}
\usepackage{xurl}
\usepackage{pgfplots}
\pgfplotsset{compat=1.18}
\usepgfplotslibrary{fillbetween}
\usepackage{float}
\usepackage{listings}
\usepackage[numbers,sort&compress]{natbib}
\usepackage[colorlinks=true,linkcolor=blue!50!black,citecolor=blue!50!black,urlcolor=blue!50!black]{hyperref}

\newcolumntype{L}{>{\raggedright\arraybackslash}X}
\newcolumntype{R}{>{\raggedleft\arraybackslash}p{3.1cm}}
\newcommand{\usd}[1]{\$#1}
\newcommand{\rel}[1]{\textsuperscript{\textsc{#1}}}
\theoremstyle{plain}
\newtheorem{theorem}{Theorem}
\newtheorem{proposition}{Proposition}
\newtheorem{lemma}{Lemma}
\newtheorem{corollary}{Corollary}
\theoremstyle{definition}
\newtheorem{assumption}{Assumption}

\title{\textbf{Patent-as-a-Service: Frontier Labs Towards the Global Economy}\\[0.4em]
\large When Does an Intellectual-Property Line Add to Tokens? A Conditional Analysis of Frontier AI Business Models}
\author{Jeremy Canale\\\texttt{contact@jeremycanale.com}}
\date{October 2026}

\begin{document}
\maketitle

\begin{abstract}
Frontier AI laboratories present investors with a total addressable market of ``over \$30 trillion'' and have signed compute commitments and raised capital at valuations that their token revenue cannot yet service. In October~2026, OpenAI and Anthropic held about \$1.9 trillion of compute commitments against combined annualised revenue on the order of \$100 billion, while the price of a token at constant capability fell about tenfold per year.

We ask under what conditions a laboratory should add an intellectual-property line, supplying co-invented patents to production-heavy incumbents against a share of the resulting operating profit, to the sale of tokens, and what that line becomes as capability matures. We call the line \emph{Patent-as-a-Service}. The analysis applies Teece's account of profiting from innovation to frontier AI, using standard tools: a task-based economy with open-weight competition, Nash bargaining with outside options, free entry into product classes, and present-value comparison. It keeps revenue, value added, royalties and profits distinct, and it separates intensity (rent per dollar of value added) from scale (total profit) and cash from rent.

The results are conditional and stated with their conditions. An accounting decomposition of GDPval's review workflow shows that the share of a task's value customers pay for AI execution equals the model's win rate minus the review burden, so it rises from about 15\% today towards about 76\%. The laboratory's profit share is one half only under symmetric outside options; observed royalties imply about one quarter. Appropriability under cheap design-around converges to the ratio of physical entry cost to class profit, and AI-assisted patents face a rising obviousness bar. Per dollar of value added, patents dominate every admissible token strategy whenever a Rent Ratio exceeds one, a sufficient condition that is necessary only against token strategies at their bound.

Calibrated on GDPval, measured deflation, the open-weight lag, pharmaceutical R\&D returns and 2026 disclosures, the Rent Ratio is 4.6 at the current value cap and about one at its limit; the sufficient condition holds over about four fifths of the calibrated parameter box in the current regime and about half at maturity. On an apportioned pool of patentable operating profit of \$1--2.5 trillion, from which finance is excluded, the IP line contributes a tenth to a fifth of the investor requirement at near-term penetration: it adds to tokens. In the terminal state, however, commodity execution earns the cost of capital, the frontier rent shrinks to the band of new tasks, and patents are the residual durable rent; they dominate once AI co-invents about a quarter to a half of patentable production at terms near the ceiling. Code and seeds are provided.
\end{abstract}



\tableofcontents
\newpage
\section{Introduction}
\label{sec:intro}

No private companies have raised capital as fast as the frontier AI laboratories.
\begin{itemize}[nosep]
  \item OpenAI closed a \usd{122}\,bn round at an \usd{852}\,bn valuation in March~2026~\citep{siliconangle_openai_122b}.
  \item Anthropic raised \usd{65}\,bn at \usd{965}\,bn two months later~\citep{anthropic_seriesh}, and is preparing a public listing at around \usd{2}\,tn~\citep{graniteshares_anthropic_ipo}.
  \item Together the two companies hold roughly \usd{1.9}\,tn of compute commitments~\citep{techstartups_openai_compute,implicator_anthropic_518}.
  \item Their combined annualised revenue in autumn~2026 was on the order of \usd{100}\,bn~\citep{bloomberg_openai_50b,techcrunch_anthropic_65b}.
  \item The market they present to investors is ``over \$30 trillion''~\citep{reuters_anthropic_30t}.
\end{itemize}

At the same time, the good they sell is losing its price. At constant capability, the price of a token falls about tenfold every year~\citep{a16z_llmflation,epoch_price_trends}. Open-weight models, most of them Chinese, reproduce the capabilities of the closed frontier within four to seven months~\citep{epoch_open_lag,epoch_china_lag}. OpenAI's own benchmark finds that its frontier model performs expert tasks for about \usd{0.76} of API spending, against \usd{361} of expert labour cost~\citep{gdpval}.

\paragraph{Research question.} This paper asks under what conditions a frontier laboratory should add an intellectual-property line to the sale of tokens, and what that line becomes as capability matures. The line, which we call \emph{Patent-as-a-Service} (PaaS), supplies \emph{inventions} to production-heavy incumbents through researchers who become co-inventors on the resulting patents, against a share of the operating profit of the production those patents support, while the partner keeps the plants, the approvals and the distribution. The question has three parts, which the paper keeps separate:
\begin{itemize}[nosep]
  \item \emph{intensity}: per dollar of value added, when does a patent rent exceed the rent from selling tokens?
  \item \emph{scale}: in total, how much of the laboratories' investor requirement can an IP line carry, given the size of the patentable base?
  \item \emph{the terminal state}: once execution has become a commodity, which rents remain?
\end{itemize}

\paragraph{Approach.} The analysis is Teece's~\citep{teece_1986} account of profiting from innovation, applied to frontier AI and calibrated. Its tools are standard: a task-based economy in which open weights reach frontier capability with a lag; Nash bargaining with outside options, in which partners can turn to rival laboratories or to in-house discovery; free entry into product classes, which makes cheap invention also cheap design-around; and present-value comparison. We keep a strict distinction between revenue, value added, royalties and profits (Section~\ref{sec:accounting}), and between cash and rent. We calibrate every parameter on a hand-collected evidence base, state which parameters are assumptions, and subject the results to sensitivity analysis with a reproducible Monte Carlo and named scenarios in which they fail (Section~\ref{sec:calibration}).

\paragraph{Results.} The results are conditional and come with their conditions.
\begin{enumerate}[nosep]
  \item \emph{The value cap} (Proposition~\ref{prop:valuecap}). An accounting decomposition of the review workflow that GDPval uses shows that the share of a task's value a customer pays for AI execution equals the model's win rate against experts minus the review burden, about 24\% of the task on GDPval's cost structure. It is not an independent validation, but it fixes the direction and the limit of the token side: the value cap rises from about 15\% in 2025 towards about 76\% as win rates approach one.
  \item \emph{The contested half} (Proposition~\ref{prop:half}). Standard Nash bargaining with outside options gives the laboratory a profit share of $\tfrac12+(\lambda_L-\omega)/2$. One half requires symmetric outside options. Observed AI-discovery royalties, converted to a profit base, imply a share near one quarter and a net outside-option advantage for partners of about 0.5, which the model's own open-weight lag helps explain.
  \item \emph{Appropriability} (Proposition~\ref{prop:appropriability}). Under free entry, when invention and design-around become equally cheap, the share of a product class that the original patent protects converges to the ratio of physical entry cost to class profit. Durable patent rents therefore concentrate in sectors with trials and plants. A second channel, a higher obviousness bar for AI-assisted inventions, has no such floor.
  \item \emph{A conditional Rent Ratio} (Theorem~\ref{thm:rentratio}). Per dollar of value added, patent capture dominates every admissible token strategy whenever $\Lambda_r>1$. The condition is sufficient; against a strategy attaining a share $\theta$ of its bound, patents dominate if and only if $\Lambda_r>\theta$.
  \item \emph{The terminal state} (Proposition~\ref{prop:terminal}). As win rates approach one, commodity execution earns the competitive return on its capital, the frontier rent shrinks to a flow of order $g_WL$ of the economy from newly created tasks, and patents are the residual durable rent. They dominate once co-invented production exceeds a penetration threshold $p^\ast$.
\end{enumerate}
Three further results hold unconditionally: with a fixed task set the frontier-only share of the economy vanishes and cumulative frontier token profit is bounded; with task creation a thin frontier flow persists; and commodity tokens converge to a cost-plus utility whose total profit scales with the compute base (Propositions~\ref{prop:lifetime}--\ref{prop:utility}).

\paragraph{Empirical results.} The Rent Ratio is 4.6 at the current value cap and 0.93 at its limit. In a reproducible Monte Carlo analysis (200{,}000 draws, fixed seeds, code as an ancillary file), the sufficient condition holds over about four fifths of the calibrated parameter box in the current regime, about half at maturity and about a fifth under deliberately pessimistic priors; these shares measure the width of a chosen box, not a probability over the world. In scale, on an apportioned pool of patentable operating profit of \usd{1}--\usd{2.5}\,tn, from which finance is excluded as unpatentable, the IP line contributes \usd{17}--\usd{57}\,bn per year at 10\% penetration, a tenth to a fifth of the \usd{270}--\usd{500}\,bn that investors require. In the terminal state, the utility route returns 5--10\% on \usd{1.9}\,tn of commitments, at or below the cost of capital, and patents become the dominant rent once AI co-invents about a quarter to a half of patentable production at terms near the ceiling.

\paragraph{Evidence on the transition.} Sections~\ref{sec:phases} and~\ref{sec:sectors} document what the laboratories are doing. Phase~I, embedding forward-deployed engineers in firms through dedicated ventures, is industrialised. Phase~II is beginning: unreleased models produce mathematical and biological results, OpenAI's chief financial officer describes ``IP-based agreements'' and ``outcome-based pricing'', and OpenAI is hiring to negotiate royalties. These are signals, not contracts, and ``outcome-based pricing'' is evidence for a rising value cap on tokens as much as for an IP line. Two appendices document the context in academic research and in U.S.\ policy; they are not used in the derivations.

\paragraph{Contributions.} The paper's contribution is the assembly: a calibrated, conditional version of Teece's argument for frontier AI, with competition on both sides, accounting bases stated, intensity separated from scale and cash from rent, a reproducible sensitivity analysis, an explicit terminal state, and testable predictions. The model's components are not new, and we say so where they appear.

Section~\ref{sec:literature} reviews the literature. Section~\ref{sec:data} describes the data and conventions. Sections~\ref{sec:gap}--\ref{sec:capital} establish the empirical facts. Section~\ref{sec:paas} defines Patent-as-a-Service. Sections~\ref{sec:model} and~\ref{sec:calibration} present the model and its calibration. Sections~\ref{sec:phases}--\ref{sec:implications} document the transition and its implications. Section~\ref{sec:indicators} states testable predictions, and Section~\ref{sec:conclusion} concludes.

\section{Related Literature}
\label{sec:literature}

The paper draws on seven bodies of work. This section situates it in each and states what it adds.

\subsection{The macroeconomics and productivity of AI}

A first literature estimates the aggregate effect of AI.
\begin{itemize}[nosep]
  \item Aghion, Jones and Jones~\citep{aghion_jones_jones_2019} model AI as the automation of an expanding set of tasks. They show that growth can be limited by the tasks that remain essential and hard to automate, a form of Baumol's cost disease~\citep{baumol_1967}.
  \item Acemoglu and Restrepo~\citep{acemoglu_restrepo_2018} add the creation of new tasks.
  \item Acemoglu~\citep{acemoglu_2024} combines task shares and cost savings to obtain a total factor productivity gain of at most about 0.7\% over ten years.
  \item Micro-evidence measures large gains on specific tasks, such as a 14\% productivity increase in customer support~\citep{brynjolfsson_2025}.
  \item OpenAI's GDPval benchmark finds that frontier models perform expert tasks at a small fraction of their cost~\citep{gdpval}.
\end{itemize}
Our model borrows the task-based representation of the economy. It asks a question this literature leaves aside: what share of the value of automated tasks the \emph{supplier} of AI can capture. Our answer is that, under token pricing, this share tends to zero even when the aggregate productivity gain is large. That is why the macroeconomic optimism of the laboratories and the financial pessimism of their critics can both be right.

\subsection{Pricing information goods}

A second literature studies goods with high fixed costs and near-zero marginal costs.
\begin{itemize}[nosep]
  \item Under Bertrand competition~\citep{bertrand_1883}, prices of undifferentiated goods fall to marginal cost.
  \item Shapiro and Varian~\citep{shapiro_varian_1998} show how information goods escape this through differentiation, versioning and lock-in.
  \item Coase~\citep{coase_1972} shows that even a monopolist of a durable good loses its pricing power when buyers can wait for the price to fall, and the release of model weights is close to such a durability.
  \item The fall of unit costs with cumulative output, first documented by Wright~\citep{wright_1936}, and the expansion of total use when efficiency rises, first noted by Jevons~\citep{jevons_1865}, frame the two forces that dominate the token market today.
\end{itemize}
Our Assumptions~\ref{ass:deflation} and~\ref{ass:fringe} combine these forces. A commoditised API becomes a cost-plus utility (Proposition~\ref{prop:costplus}). The Jevons effect cannot rescue it, because adoption is bounded.

\subsection{Profiting from innovation: complementary assets}

The closest antecedent of our hypothesis is Teece's \emph{Profiting from Technological Innovation}~\citep{teece_1986}. Teece asks why innovators so often fail to capture the value of their innovations. His answer turns on two variables:
\begin{itemize}[nosep]
  \item the \emph{regime of appropriability}, meaning how easily the innovation can be imitated;
  \item the ownership of the \emph{complementary assets}, such as manufacturing, distribution and regulatory capabilities, needed to commercialise it.
\end{itemize}
When imitation is easy and the complementary assets are held by incumbents, the innovator loses unless it contracts with them under strong intellectual-property protection.

Frontier AI fits this case closely. Open weights make the appropriability regime for model capabilities weak, with imitation within four to seven months. The complementary assets needed to turn discoveries into drugs, materials, weapons systems and financial products are held by incumbents in pharmaceuticals, defense, finance and manufacturing. Teece's framework predicts that the innovator will seek a tight appropriability regime and contract with the asset holders. Patent-as-a-Service is that prediction applied to AI: the patent restores tight appropriability, and the production share is the contract.

Gans and Stern~\citep{gans_stern_2003} formalise the choice between competing with incumbents and cooperating with them through the ``market for ideas''. Arora, Fosfuri and Gambardella~\citep{arora_fosfuri_gambardella_2001} document the growth of markets for technology in which inventors license rather than produce. Our Proposition~\ref{prop:make} is a version of their make-or-license condition, in which the capital wall of Section~\ref{sec:capital} tips the balance.

\subsection{Property rights, incomplete contracts and bargaining}

Grossman and Hart~\citep{grossman_hart_1986} and Hart and Moore~\citep{hart_moore_1990} show that ownership of assets determines bargaining power when contracts are incomplete, and that unverifiable quantities cannot be contracted on. Under Patent-as-a-Service the relevant assets are the patent and the plant, and the relevant unverifiable quantity is the operating profit of a single line, which depends on cost allocation under the partner's control. This is why we treat profit shares as implementable only in co-funded ventures with audit rights, and otherwise as royalties on verifiable sales (Lemma~\ref{lem:contract}). Joint ownership of the patent, which follows from co-inventorship (Section~\ref{sec:coinvention}), gives each party a claim; the plant gives the partner the ability to exploit it.

The division of surplus between two essential parties is a classical problem. The Nash bargaining solution~\citep{nash_1950}, the Shapley value~\citep{shapley_1953} and the limit of Rubinstein's alternating-offers game~\citep{rubinstein_1982} all give an equal split when the parties have symmetric outside options. Proposition~\ref{prop:half} applies these results to derive an equal split of operating profit from the complementarity of invention and production.

\subsection{The economics of patents and cumulative innovation}

Arrow~\citep{arrow_1962} identified the appropriability problem of information. Nordhaus~\citep{nordhaus_1969} derived the optimal patent life as a trade-off between incentives and deadweight loss. Scotchmer~\citep{scotchmer_1991} showed how the division of rights between successive innovators shapes incentives in cumulative research. Our contribution reverses the usual direction of analysis. We take patent law as given, including the limits of patentable subject matter~\citep{alice_2014,bilski_2010} and the apportionment of value to the patent at stake~\citep{laserdynamics}, and we show that, when the cost of invention collapses with the cost of computation, so does the cost of designing around a patent; durable rents then survive only where physical entry costs are high, and we state the conditions under which a patent line is worth adding to the sale of tokens.

\subsection{AI as a method of invention}

Cockburn, Henderson and Stern~\citep{cockburn_2019} argue that deep learning is not only a general-purpose technology but an ``invention of a method of invention''. Agrawal, McHale and Oettl~\citep{agrawal_mchale_oettl_2019} model AI as a tool that finds valuable combinations in a vast space of possibilities. Bloom, Jones, Van Reenen and Webb~\citep{bloom_2020} document that research productivity has been falling steadily: ideas are getting harder to find. Romer~\citep{romer_1990} placed the production of ideas at the centre of growth.

Read together, these works imply that whoever owns a method that makes ideas cheaper again stands at the source of growth. Our Assumption~\ref{ass:invcost} and Proposition~\ref{prop:divergence} make this quantitative: the cost of an invention falls at the rate of token deflation, about tenfold per year. The evidence of Section~\ref{sec:phases}, such as a 10{,}000-agent mathematical proof and a 950-agent biological discovery, shows the method at work.

\subsection{Scaling, compute and the business of frontier AI}

Scaling laws~\citep{kaplan_2020,hoffmann_2022} and the measured growth of training compute~\citep{sevilla_2022} explain why frontier laboratories must spend ever more on computation to stay at the frontier. On the business side:
\begin{itemize}[nosep]
  \item Cahn~\citep{sequoia_600b} posed the ``\$600\,bn question'' of how AI investment would be repaid;
  \item Bain~\citep{bain_2025} estimated that \usd{2}\,tn of annual revenue is needed by 2030;
  \item Korinek and Suh~\citep{korinek_suh_2024} explore scenarios for the transition to general AI, including the distribution of its rents.
\end{itemize}
This paper answers the repayment question with a mechanism. It also provides a calibrated sufficient condition, the Rent Ratio of Theorem~\ref{thm:rentratio}, whose inputs can be measured from the laboratories' disclosures as they become public companies.

\section{Data, Accounting Conventions and Method}
\label{sec:data}

\subsection{Research design}

The paper combines four elements:
\begin{itemize}[nosep]
  \item a hand-collected evidence base on the finances, contracts and research output of frontier AI laboratories and their partners, compiled on 14~October~2026;
  \item a formal model of the rents a laboratory can earn from frontier tokens, from a commodity utility and from supplying patents, with competition on both the token and the patent side (Section~\ref{sec:model});
  \item a calibration of every model parameter on the evidence base, with its accounting basis (Section~\ref{sec:calibration});
  \item a sensitivity analysis: one-at-a-time ranges, two-way domination frontiers, a reproducible Monte Carlo analysis under several prior designs, and a set of named scenarios, including scenarios in which patent dominance is not established.
\end{itemize}

\paragraph{Code availability.} All quantitative results of Section~\ref{sec:calibration} are produced by a single script, \texttt{anc/calibration\_sensitivity.py}. It is distributed with the paper as an ancillary file, together with its output. The script uses fixed seeds and only the Python standard library. Appendix~\ref{app:mc} documents the design.
The empirical sections that follow the model (Sections~\ref{sec:phases} and~\ref{sec:sectors}) document the institutional evidence on the two phases of the transition. They are evidence for the hypotheses of the model, not tests of them. Two appendices document the context in academic research and in U.S.\ policy; they are not used in the derivations. Section~\ref{sec:indicators} states the predictions that future disclosures can test.

\subsection{Sources and reliability}

The evidence base draws on five kinds of material:
\begin{enumerate}[nosep]
  \item regulatory filings (Forms 10-K, 10-Q, 8-K, 20-F and S-1);
  \item company announcements and on-record statements;
  \item internal documents---investor decks, audited accounts, draft prospectuses---as reported by reference outlets (\emph{The Wall Street Journal}, \emph{Financial Times}, Bloomberg, Reuters, \emph{The Information});
  \item estimates by analysts and research organisations;
  \item academic and official statistical work.
\end{enumerate}

Every figure carries one of four reliability grades:
\begin{description}[nosep,leftmargin=1.2cm,labelwidth=1cm]
  \item[\textsc{A}] official or academic: filing, published results, on-record statement, peer-reviewed or official statistic;
  \item[\textsc{B}] leaked internal document reported by a reference outlet;
  \item[\textsc{C}] analyst estimate, or a calculation by the author from \textsc{A}/\textsc{B} figures;
  \item[\textsc{D}] single weak source or unconfirmed report.
\end{description}
Neither OpenAI nor Anthropic publishes audited financial statements. Their figures are graded \textsc{B} at best. Quotations originally in French are translated by the author.

\subsection{Accounting conventions}
\label{sec:accounting}

The argument compares quantities that are easily confused. We use the following definitions throughout and state the basis of every figure.

\begin{description}[nosep,leftmargin=0.4cm]
  \item[Revenue (sales, $Q$).] Amounts invoiced to customers. For AI laboratories, revenue is reported either on a \emph{net} basis or on a \emph{gross} basis. On a gross basis, sales through cloud marketplaces are booked in full and the partner's share is booked as a cost; Anthropic follows this method for about 47\% of its 2025 revenue~\citep{tradingkey_anthropic_ipo}. OpenAI reports net. The \emph{run-rate} is the latest month's revenue multiplied by twelve. It is not revenue recognised over a year.
  \item[Value added ($V\!A$).] Revenue minus intermediate inputs. Value added is the sum of labour income and gross operating surplus, and the concept used in national accounts and in sector sizes. The value of a task performed by a worker, measured at the cost of that worker, is a component of value added.
  \item[Operating profit ($\Pi$).] Revenue minus all operating costs, or equivalently value added minus labour costs and depreciation. We write $\Pi=mQ=\pi_{V\!A}V\!A$, where $m$ is the operating margin and $\pi_{V\!A}$ the profit share of value added. \emph{Gross profit} (revenue minus cost of revenue) is larger and is the base of several pharmaceutical alliances.
  \item[Royalties.] Payments computed as a percentage of a licensee's net sales, that is, a revenue base. A royalty rate $\rho$ corresponds to a share $\rho/m$ of operating profit.
  \item[Profit shares.] Payments computed as a percentage of operating or gross profit, as in the fifty-fifty alliances of Table~\ref{tab:precedents}.
  \item[Costs and capital expenditure.] The capitalised R\&D cost of a drug, a laboratory's compute spending and a cloud provider's capital expenditure are costs or investments. They are not measures of revenue or value.
  \item[Equity value.] Valuations of laboratories are equity values. They are compared with the present value of future profits, not with revenue.
\end{description}

Table~\ref{tab:bases} records the basis of the main figures used in the paper.

\begin{table}[ht]
\centering
\footnotesize
\caption{Accounting basis of the main figures.}
\label{tab:bases}
\begin{tabularx}{\textwidth}{L >{\raggedright\arraybackslash}p{3.2cm} >{\raggedright\arraybackslash}p{3.8cm}}
\toprule
\textbf{Figure} & \textbf{Value} & \textbf{Basis} \\
\midrule
Anthropic's addressable market~\citep{reuters_anthropic_30t} & $>$\usd{30}\,tn & value of work that AI could perform (labour value) \\
Manufacturing; finance and insurance~\citep{worldbank_mva,eurostat_finance,bea_finance} & \usd{17.6}\,tn; \usd{5.9}--\usd{10.7}\,tn & value added \\
World military expenditure~\citep{sipri_2026} & \usd{2.9}\,tn & government spending (overlaps manufacturing value added) \\
World pharmaceutical spending~\citep{iqvia_2025} & \usd{1.74}\,tn & revenue at list prices \\
World receipts for the use of intellectual property~\citep{worldbank_ip} & \usd{0.63}\,tn & royalties and licence fees (revenue of IP owners) \\
OpenAI and Anthropic run-rates & $\approx$\usd{50}\,bn; $>$\usd{65}\,bn & revenue, net and gross respectively \\
OpenAI operating loss 2025 & \usd{20.9}\,bn & operating profit (negative) \\
GDPval expert cost per task~\citep{gdpval} & \usd{361} & labour cost (a component of value added) \\
Capitalised cost per approved drug~\citep{dimasi_2016} & \usd{2.56}\,bn & cost, including failures \\
Isomorphic--Lilly royalties~\citep{isomorphic_lilly} & ``low double digits'' & royalty on net sales (revenue base) \\
Eliquis, Leqembi, Comirnaty splits & 50/50 & profit (operating or gross) \\
Required value $V$; required profit $\Pi^\ast$; required revenue $R^\ast$ & \usd{5.4}--\usd{10}\,tn; \usd{0.27}--\usd{0.50}\,tn; \usd{1.1}--\usd{2.0}\,tn & equity value; net profit; revenue \\
\bottomrule
\end{tabularx}
\end{table}

All monetary amounts are in U.S.\ dollars; ``bn'' denotes $10^9$ and ``tn'' $10^{12}$.

\section{The Investor Gap}
\label{sec:gap}

\subsection{Revenues, losses and commitments}

Table~\ref{tab:labs} summarises the financial position of the two leading frontier laboratories in October~2026. Three facts stand out.

First, revenue growth is real and historically fast. OpenAI's recognised revenue rose from \usd{3.7}\,bn in 2024 to \usd{13.07}\,bn in 2025~\citep{zitron_openai_2025}. Anthropic's rose from roughly \usd{0.39}\,bn to \usd{4.59}\,bn over the same period, according to its leaked draft prospectus~\citep{fortune_anthropic_s1}. By mid-2026 OpenAI reported a run-rate approaching \usd{50}\,bn on a net basis~\citep{bloomberg_openai_50b}, and Anthropic one above \usd{65}\,bn on a gross basis~\citep{techcrunch_anthropic_65b}.

Second, losses grow in absolute terms. OpenAI's operating loss reached \usd{20.9}\,bn in 2025, then \usd{21.6}\,bn in the first half of 2026 alone~\citep{zitron_openai_2025,wsj_openai_q2,tradingkey_openai_q1}. Its July~2026 investor deck projects a cumulative negative free cash flow of about \usd{278}\,bn over 2026--2030, with the first positive year in 2030~\citep{gvwire_openai_278b}. Each successive vintage of its internal projections has raised the expected burn~\citep{decoder_openai_111b}. Anthropic is the partial exception: it reported an \emph{adjusted} operating profit, excluding stock-based compensation, in the second quarter of 2026~\citep{techcrunch_anthropic_profit,yahoo_anthropic_q2}.

Third, commitments dwarf revenue. OpenAI's chief executive has described roughly \usd{1.4}\,tn of compute commitments covering about 30\,GW~\citep{techstartups_openai_compute}. Anthropic's draft prospectus lists at least \usd{518}\,bn, about 80\% of it non-cancellable~\citep{implicator_anthropic_518}. Each figure is more than one hundred times the company's 2025 revenue.

\begin{table}[ht]
\centering
\small
\caption{Frontier laboratory financials, October 2026 (US\$ bn unless stated). Superscripts give the reliability grade (Section~\ref{sec:data}).}
\label{tab:labs}
\begin{tabularx}{\textwidth}{L R R}
\toprule
 & \textbf{OpenAI} & \textbf{Anthropic} \\
\midrule
Revenue 2024 & 3.7\rel{b} & $\approx$0.39\rel{b} \\
Revenue 2025 & 13.07\rel{b} & 4.59\rel{b} \\
Revenue Q2 2026 & 6.7\rel{b} & $>$11.5\rel{b} (gross) \\
Latest run-rate & $\approx$50 (net, Sep.)\rel{b} & $>$65 (gross, Jul.)\rel{b} \\
Operating loss 2025 & 20.9\rel{b} & 8.06\rel{b} \\
Net loss 2025 & 38.5\rel{b} & $\approx$42\rel{b} \\
Compute commitments & $\approx$1{,}400\rel{a} & $\ge$518\rel{b} \\
Commitments / 2025 revenue & $\approx$107$\times$\rel{c} & $\approx$113$\times$\rel{c} \\
Last closed post-money valuation & 852 (Mar.)\rel{a} & 965 (May)\rel{a} \\
Valuation under discussion & 1{,}200--1{,}400\rel{b} & $\approx$2{,}000 (IPO)\rel{b} \\
\bottomrule
\end{tabularx}
\par\smallskip\raggedright\footnotesize Sources: \citep{zitron_openai_2025,wsj_openai_q2,bloomberg_openai_50b,techstartups_openai_compute,siliconangle_openai_122b,valueadd_openai_278b,fortune_anthropic_s1,techcrunch_anthropic_65b,yahoo_anthropic_q2,implicator_anthropic_518,anthropic_seriesh,graniteshares_anthropic_ipo}. Net losses include large non-cash charges on financing instruments ($\approx$\usd{41.6}\,bn for OpenAI, $\approx$\usd{34}\,bn for Anthropic).
\end{table}

\subsection{How much they burn per day}

Table~\ref{tab:burn} converts these figures into daily rates. The measures differ, cash for some lines and operating loss for others, and are labelled accordingly. The scale is the point. In 2026, OpenAI's operating loss runs at more than \usd{100}\,m per day. On the supplier side, the five largest cloud providers plan to invest about \usd{2.2}\,bn per day~\citep{alphabet_q2_2026,amazon_q2_2026,meta_q2_2026,msft_fy26q4,oracle_q1fy27}.

\begin{table}[ht]
\centering
\small
\caption{Daily burn and spending rates (derived: period amount divided by number of days).}
\label{tab:burn}
\begin{tabularx}{\textwidth}{L l r}
\toprule
\textbf{Entity and measure} & \textbf{Period} & \textbf{Per day} \\
\midrule
OpenAI, cash burn ($\approx$\usd{8}\,bn) & 2025 & $\approx$\usd{22}\,m\rel{c} \\
OpenAI, operating loss (\usd{20.9}\,bn) & 2025 & $\approx$\usd{57}\,m\rel{c} \\
OpenAI, cash burn (\usd{3.7}\,bn) & Q1 2026 & $\approx$\usd{41}\,m\rel{c} \\
OpenAI, operating loss (\usd{12.3}\,bn) & Q2 2026 & $\approx$\usd{135}\,m\rel{c} \\
OpenAI, projected negative FCF (\usd{278}\,bn) & 2026--2030 & $\approx$\usd{152}\,m\rel{c} \\
Anthropic, operating loss (\usd{8.06}\,bn) & 2025 & $\approx$\usd{22}\,m\rel{c} \\
Microsoft, Alphabet, Amazon, Meta, Oracle: capex ($\approx$\usd{810}--\usd{840}\,bn) & 2026 guidance & $\approx$\usd{2.2}--\usd{2.3}\,bn\rel{c} \\
\bottomrule
\end{tabularx}
\end{table}

\subsection{A thirty-trillion-dollar ambition}
\label{sec:tam}

Frontier laboratories now size their market in tens of trillions of dollars. On 25~August~2026, \emph{The Wall Street Journal} reported that Anthropic would present the investors in its initial public offering with a total addressable market (TAM) of more than \usd{30}\,tn~\citep{reuters_anthropic_30t,pymnts_anthropic_30t}. According to the reporting, the figure is not built from a software category. It rests on ``the full scope of work that could be completed with AI models''~\citep{fortune_anthropic_tam}. Other frontier entities size their markets the same way:
\begin{itemize}[nosep]
  \item The registration statement of SpaceX, which absorbed xAI in February~2026, claims ``the largest actionable total addressable market in human history'': \usd{28.5}\,tn, of which \usd{26.5}\,tn is attributed to AI~\citep{fortune_spacex_tam,sherwood_spacex_tam}.
  \item OpenAI frames its market by the value of the work its models can perform. Its GDPval benchmark covers ``9 sectors and 44 occupations that collectively earn \$3T annually''~\citep{gdpval}. Its chief financial officer writes that ``our business model should scale with the value intelligence delivers''~\citep{friar_blog}.
  \item Nvidia's chief executive speaks of ``a hundred trillion dollars of industry'' moving onto AI~\citep{rev_ces2026}.
\end{itemize}

Table~\ref{tab:tam} puts the figure in proportion and records the accounting basis of each item. The \usd{30}\,tn is reported as the value of the work that AI could perform, a labour-value concept. It is about a quarter of world GDP~\citep{imf_weo} and about half of world labour income~\citep{ilo_labour_share}.

It is also of the same order as the combined \emph{value added} of the sectors this paper is about, \usd{23.5}--\usd{28.3}\,tn:
\begin{itemize}[nosep]
  \item manufacturing, which includes pharmaceuticals, chemicals, semiconductors and arms production~\citep{worldbank_mva};
  \item finance and insurance~\citep{eurostat_finance,bea_finance}.
\end{itemize}
Military expenditure is a spending concept and partly overlaps manufacturing value added through arms production, so it is reported as a memo item and not added.

This coincidence of orders of magnitude motivates the paper. It sizes the laboratories' stated ambition; it is not the base of any calculation below. The base of the IP line is a much narrower pool of patentable, apportioned operating profit (Section~\ref{sec:apportionment}). Revenue for the laboratories of the order of their stated market cannot come from selling software to these sectors. Whether, and how much, can come from a share of the profit generated by their production is the question the model answers.

\begin{table}[ht]
\centering
\small
\caption{The \$30 trillion TAM and the target sectors (2025, US\$ tn), with accounting basis.}
\label{tab:tam}
\begin{tabularx}{\textwidth}{L r l l}
\toprule
\textbf{Item} & \textbf{US\$ tn} & \textbf{Basis} & \textbf{Source} \\
\midrule
TAM presented by Anthropic to IPO investors & $>$30\rel{b} & labour value of work & \citep{reuters_anthropic_30t} \\
TAM in SpaceX--xAI registration statement (of which AI) & 28.5 (26.5)\rel{a} & company estimate & \citep{fortune_spacex_tam} \\
\midrule
Manufacturing (incl.\ pharmaceuticals, chemicals, semiconductors, arms) & 17.6\rel{a} & value added & \citep{worldbank_mva} \\
Finance and insurance (5--9\% of world GDP) & 5.9--10.7\rel{c} & value added & \citep{eurostat_finance,bea_finance} \\
\textbf{Target sectors, total} & \textbf{23.5--28.3}\rel{c} & value added & \\
\midrule
\emph{Memo:} world military expenditure & 2.9\rel{a} & spending (overlaps) & \citep{sipri_2026} \\
\emph{Memo:} world pharmaceutical spending (2024) & 1.74\rel{a} & revenue & \citep{iqvia_2025} \\
\emph{Memo:} world receipts for the use of IP & 0.63\rel{a} & royalties and fees & \citep{worldbank_ip} \\
\emph{Memo:} world GDP & 118.5\rel{a} & value added & \citep{imf_weo} \\
\bottomrule
\end{tabularx}
\end{table}

\subsection{What investors need}
\label{sec:investors-need}

The valuations in Table~\ref{tab:labs} imply a requirement that can be made explicit. It must be stated in profit, because an equity value is the present value of profits, not of sales. Let $V$ be the combined equity value investors expect to realise and $M$ the long-run price-to-earnings multiple of a mature firm. The required annual net profit is
\begin{equation}
  \Pi^\ast=\frac{V}{M},\qquad R^\ast=\frac{\Pi^\ast}{\eta}=\frac{V}{M\,\eta},
  \label{eq:rstar}
\end{equation}
where $R^\ast$ is the corresponding revenue for a business with net margin $\eta$.

The last closed rounds value the two laboratories at about \usd{1.8}\,tn combined. The valuations under discussion put them at \usd{3.2}--\usd{3.4}\,tn. An investor entering at those prices and seeking a threefold return needs $V\approx\usd{5.4}$--\usd{10}\,tn. With $M=20$:
\begin{itemize}[nosep]
  \item the required net profit is $\Pi^\ast\approx\usd{0.27}$--\usd{0.50}\,tn per year;
  \item for a business with a 25\% net margin, typical of mature software, this means revenue of $R^\ast\approx\usd{1.1}$--\usd{2.0}\,tn.
\end{itemize}
The revenue figure is ten to twenty times the combined run-rate of autumn~2026. For two companies alone, it is of the order of the \usd{2}\,tn that Bain estimates the whole industry must earn by 2030 to fund its compute~\citep{bain_2025}.

The distinction between $\Pi^\ast$ and $R^\ast$ matters below. A business whose revenue is a share of other firms' profits, as under Patent-as-a-Service, has a much higher net margin than 25\%, so it needs far less revenue to deliver the same profit. Comparisons across business models are therefore made on profit.

Section~\ref{sec:tokens} examines whether selling tokens can deliver $\Pi^\ast$, and Section~\ref{sec:capital} whether vertical integration into physical production can. Sections~\ref{sec:paas}--\ref{sec:calibration} examine under which conditions Patent-as-a-Service can.

\section{The Token Trap}
\label{sec:tokens}

Today frontier laboratories earn almost all their revenue by selling access to models: consumer subscriptions, enterprise seats and metered API calls priced per token. This section argues that the token business cannot deliver $R^\ast$, for three reasons.

\subsection{Unit prices collapse}

At constant capability, the price of a token falls by roughly an order of magnitude per year. Andreessen Horowitz measures about 10$\times$ per year~\citep{a16z_llmflation}. Epoch AI measures between 9$\times$ and 900$\times$ per year depending on the capability threshold~\citep{epoch_price_trends}. Demand does respond. Google processed more than 3.2 quadrillion tokens per month in May~2026, about 330 times its volume two years earlier~\citep{google_tokens_2026}. On OpenRouter, the average prompt grew fourfold and reasoning models came to exceed half of all tokens~\citep{openrouter_state_2025}.

But a Jevons effect on volume does not guarantee margin. OpenAI's adjusted gross margin fell from 40\% in 2024 to 33\% in 2025. Its inference bill reached \usd{8.4}\,bn against \usd{6.6}\,bn planned, about \usd{3.9}\,bn of which served users who pay nothing, roughly 95\% of the user base~\citep{biggo_margins,decoder_openai_111b}. Heavy subscribers are loss-making by the companies' own account. OpenAI's chief executive said the \usd{200}-per-month plan loses money~\citep{techcrunch_altman_pro}. Anthropic introduced weekly limits after one subscriber ``consumed tens of thousands in model usage on a \$200 plan''~\citep{willison_anthropic_limits}.

\subsection{Open weights erase the premium}

The premium a closed model can charge lasts only as long as its lead. Epoch AI finds that Chinese models have trailed the U.S.\ frontier by seven months on average since 2023~\citep{epoch_china_lag}, and that open-weight models trail closed ones by about four months~\citep{epoch_open_lag}. In October~2026 the six best open-weight models on the Artificial Analysis index were Chinese. The best of them completed a benchmark task for about \usd{0.13}, against \usd{5.98} for the leading closed model~\citep{artificialanalysis_2026}. Chinese models accounted for 57--67\% of tokens routed through OpenRouter in mid-September~2026~\citep{digitalapplied_openrouter}.

Tokens are not revenue: on one developer platform, DeepSeek carried about 17\% of tokens but about 1\% of spend~\citep{datagravity_openweight}. Commoditised volume migrates to cheap open models. The closed laboratories keep a frontier rent that lasts four to seven months per model generation.

\subsection{A treadmill, not a business}

The two effects combine into a treadmill. Let $p_k(t)$ be the price of a token at capability level $k$, falling at rate $\delta$ (on the order of $\ln 10$ per year). Let $L$ be the lag after which an open-weight substitute reaches the same capability at a price close to marginal cost $c$. A closed laboratory then earns a premium only on the window $[0, L]$ of each generation:
\begin{equation}
  \Pi_k \approx \int_0^{L} \big(p_k(t) - c\big)\, Q_k(t)\, dt,
  \qquad L \approx 4\text{--}7 \text{ months}.
  \label{eq:rent}
\end{equation}
To keep the window open, the laboratory must train the next generation. That cost grows by roughly $2.4\times$ per year. OpenAI alone projects about \usd{440}\,bn of training compute to 2030~\citep{decoder_openai_111b}.

Revenue under Equation~\eqref{eq:rent} is indexed to the \emph{cost of computation}, which falls, and protected by a lead measured in \emph{months}. Investors' requirement $R^\ast$ is indexed to the \emph{value of the economy}, over horizons measured in \emph{decades}. The token model struggles to bridge the two. Section~\ref{sec:model} generalises Equation~\eqref{eq:rent} to the whole economy and shows that the integral of frontier rents over all time is bounded by $\bar\kappa_F L W$ (Proposition~\ref{prop:lifetime}). Whether that bound falls short of investors' requirements, and whether another source of rents does better, are the quantitative questions of Sections~\ref{sec:model} and~\ref{sec:calibration}.

\section{The Capital Wall}
\label{sec:capital}

If the value lies in the real economy, the obvious move would be to enter it directly: build drug-manufacturing plants, materials foundries or defense-production lines. This section argues that the move is not available, because the laboratories' capital is already committed to computation.

\subsection{Compute absorbs the balance sheet}

OpenAI's own planning shows the constraint. Its projections put compute and infrastructure spending at about \usd{856}\,bn between 2026 and 2030, against cumulative revenue of about \usd{840}\,bn over the same period~\citep{gvwire_openai_278b,reuters_openai_600b}. In other words, every dollar the company expects to earn in the next five years is already allocated to data centres, before any other expense. The record \usd{122}\,bn round closed in March~2026~\citep{siliconangle_openai_122b} would, according to the internal deck, be exhausted by 2028~\citep{gvwire_openai_278b}. Anthropic's at least \usd{518}\,bn of commitments run for about a decade, and some 80\% of them cannot be cancelled~\citep{implicator_anthropic_518}. Neither company has balance-sheet capacity left for factories, clinical-trial infrastructure or physical supply chains.

\subsection{The suppliers' balance sheets are stretched too}

Their partners cannot carry the load for them either. In the second quarter of 2026, capital expenditure exceeded operating cash flow at several of the largest cloud providers:
\begin{itemize}[nosep]
  \item Alphabet's free cash flow was $-$\usd{5.9}\,bn for the quarter~\citep{alphabet_q2_2026};
  \item Meta's fell to \usd{0.8}\,bn~\citep{meta_q2_2026};
  \item Amazon's was $-$\usd{7.6}\,bn over twelve months~\citep{amazon_q2_2026};
  \item Oracle's was $-$\usd{23.7}\,bn over its 2026 fiscal year~\citep{oracle_q1fy27}.
\end{itemize}
Alphabet and Meta suspended share buybacks. Financing has shifted to bonds, equity issuance, off-balance-sheet joint ventures and long leases~\citep{alphabet_q2_2026,meta_10q_2026,bloomberg_ai_debt}. Specialist cloud providers already pay a quarter of their revenue in interest: CoreWeave paid \usd{640}\,m against \usd{2.58}\,bn of revenue in the second quarter of 2026~\citep{coreweave_q2_2026}. Credit markets have started to price the risk, with Oracle's five-year credit-default swap reaching a record 261 basis points on 8~October~2026~\citep{bloomberg_ai_debt}. The Bank of England warned that roughly half of more than \usd{5}\,tn of expected AI infrastructure spending would be financed externally, largely through debt~\citep{boe_fpc_oct2025}.

\subsection{The asset-light imperative}

The constraint is binding in both directions. The laboratories cannot finance physical production. Their lenders and suppliers are themselves leveraged against the laboratories' future revenue: on 8~October~2026, a single report that OpenAI's run-rate was \usd{20}\,bn lower than believed moved CoreWeave, Oracle and Nvidia shares the same day~\citep{cnbc_openai_oct8}.

A route to $R^\ast$ that the laboratories can finance is therefore likely to be \emph{asset-light}. Others own the plants, the regulatory approvals and the distribution, while the laboratory keeps a claim on the value produced. That is the structure proposed in the next section. Proposition~\ref{prop:make} states the exact condition under which it beats integration.

\section{Patent-as-a-Service}
\label{sec:paas}

\subsection{Definition}

We call \emph{Patent-as-a-Service} (PaaS) a contractual model with five features:
\begin{enumerate}[nosep]
  \item A frontier laboratory applies its most capable models and agent systems, including models it does not sell on the open market, to the research problems of an incumbent firm in a production-heavy sector.
  \item The laboratory generates inventions---molecules, materials, processes, designs---that are filed as patents.
  \item The laboratory's researchers are named as \emph{co-inventors} alongside the partner firm's own researchers.
  \item The partner industrialises the invention: it runs the plants, obtains the regulatory approvals, distributes the product and bears the physical capital.
  \item In exchange, the laboratory receives \textbf{a share of the operating profit generated by the production derived from the new patents}, over the life of the patents. The share is at most one half, which is the bargaining outcome between two parties that are each essential to the other (Proposition~\ref{prop:half}).
\end{enumerate}
The laboratory sells neither tokens nor seats on this line of business. It sells inventions, and it is paid in a share of what those inventions produce. The line adds to, and does not replace, the sale of tokens: Section~\ref{sec:calibration} shows that it cannot carry the laboratories' investor requirement alone.

The base of the share matters. A share of \emph{revenue} leaves the partner with all production costs; it is viable only on lines whose operating margin exceeds the share (Lemma~\ref{lem:contract}), so a revenue share of one half would make most industrial lines loss-making for the partner. A share of \emph{operating profit} is always viable, and it is the base of the fifty-fifty alliances that serve as precedents. In revenue terms, a profit share of one half equals a royalty of $m/2$, or 15\% of sales on a line with a 30\% operating margin; a profit share of one quarter equals 7.5\%.

\subsection{Division of labour}

Table~\ref{tab:division} sets out what each party brings. The laboratory contributes frontier models, compute, and engineers who know how to point both at a problem. The partner contributes what the laboratory cannot finance: plants, approvals, distribution and the balance sheet to carry them.

\begin{table}[ht]
\centering
\small
\caption{Division of labour under Patent-as-a-Service.}
\label{tab:division}
\begin{tabularx}{\textwidth}{L L}
\toprule
\textbf{Frontier laboratory contributes} & \textbf{Partner firm contributes} \\
\midrule
Frontier and internal (unreleased) models & Domain data, assays, test facilities \\
Large-scale compute and agent swarms & Plants, production lines, supply chains \\
Forward-deployed engineers embedded in the partner & Regulatory approvals and liability \\
Co-inventors named on the patents & Co-inventors named on the patents \\
Its own discovery costs; in a co-funded venture, a share of development costs & Distribution, customers, sales force; all production costs \\
\midrule
\textbf{Receives:} a share $\alpha_\pi\le\tfrac12$ of the operating profit of the patent-derived production, or an equivalent royalty on net sales & \textbf{Receives:} its production costs and the share $1-\alpha_\pi$ of that operating profit \\
\bottomrule
\end{tabularx}
\end{table}

\subsection{Why patents: from a lead of months to an exclusivity of years}

In the token business, a capability lead over open-weight competitors lasts four to seven months. A patent converts a discovery made during that window into a legal exclusivity of up to twenty years from filing. An open-weight model released the following year may be just as capable. It cannot use the patented molecule, material or process.

Patent-as-a-Service therefore changes what the laboratory's revenue is indexed to:
\begin{itemize}[nosep]
  \item from the \emph{cost of computation}, which falls by an order of magnitude per year, to the \emph{profit of physical production}, which does not deflate with computation;
  \item from a \emph{technological} lead, which competitors erode, to a \emph{legal} exclusivity, which they erode more slowly.
\end{itemize}
The second point needs the qualification that Section~\ref{sec:model} makes precise. Cheap invention also makes design-around cheap, so legal exclusivity protects a declining share of a product class unless physical entry costs are high (Proposition~\ref{prop:appropriability}). Whether this makes patents more profitable than tokens, per dollar of value added, is a conditional question that Theorem~\ref{thm:rentratio} states and Section~\ref{sec:calibration} measures.

\subsection{Co-inventorship}
\label{sec:coinvention}

No major patent system accepts a machine as an inventor. The United States Court of Appeals for the Federal Circuit held that ``the Patent Act requires that inventors must be natural persons; that is, human beings''~\citep{thaler_vidal}. The UK Supreme Court~\citep{uksc_dabus}, the Legal Board of Appeal of the European Patent Office~\citep{epo_j820} and the German Federal Court of Justice~\citep{bgh_dabus} reached the same conclusion.

This rule does not block Patent-as-a-Service; it shapes it. In November~2025 the U.S.\ Patent and Trademark Office rescinded its 2024 guidance on AI-assisted inventions ``in its entirety''~\citep{uspto_2025}. The revised guidance states that AI systems ``are instruments used by human inventors. They are analogous to laboratory equipment, computer software, research databases, or any other tool that assists in the inventive process,'' and that ``the same legal standard for determining inventorship applies to all inventions, regardless of whether AI systems were used''~\citep{uspto_2025}. The inventors are the people who conceive the claims with the model.

Under Patent-as-a-Service those people come from both parties: on the laboratory side, the researchers who frame the problem and direct the agent swarms; on the partner side, the scientists who define the target, supply the data and select among candidates. U.S.\ law allows joint inventors who ``did not physically work together or at the same time'' and whose contributions differ in type and amount~\citep{usc_116}. Rights vest in the inventors and pass to their employers by written assignment~\citep{usc_261,stanford_roche}. The result is a patent jointly owned by the laboratory and the partner.

A further legal risk concerns validity rather than inventorship. Patentability requires non-obviousness to a person having ordinary skill in the art~\citep{ksr_2007}. If that person is deemed to have access to the same AI tools, inventions that such tools make routine may be obvious, and the U.S.\ Patent and Trademark Office has asked how AI should change the assessment of prior art and of ordinary skill~\citep{uspto_rfc_2024}. For Patent-as-a-Service this is the deeper threat: it does not merely allow competitors to design around a patent, it may deny the patent. The model represents it as a reduction of effective exclusivity (Section~\ref{sec:model}), and the calibration treats it as a scenario.

Two further limits apply. Default co-ownership rules do not divide profit: in the United States, each joint owner may exploit the patent ``without the consent of and without accounting to the other owners''~\citep{usc_262}, and the United Kingdom, Japan and France have their own regimes~\citep{uk_pa_s36,japan_pa_73,cpi_l613_29}. And not every invention is patentable: financial and business methods are largely excluded in the United States~\citep{alice_2014,bilski_2010}, and mathematical methods in Europe~\citep{epc_52}. The profit share is therefore set by contract, on patentable subject matter, which also requires bespoke agreements that supersede standard terms assigning model outputs to the customer~\citep{anthropic_commercial_terms}.

\subsection{Contract form: verifiability}
\label{sec:verifiability}

A share of operating profit is only as good as the measurement of operating profit. The profit of a single line depends on cost allocation and transfer prices that the partner controls. Lemma~\ref{lem:contract}(iv) shows that a partner who can shift costs into the line at low private cost will do so whenever the laboratory's share exceeds that cost. This is the incomplete-contracting problem of Hart and Moore~\citep{hart_moore_1990}, and it explains why arm's-length licences use royalties on net sales, which are verifiable from invoices, rather than profit shares. Patent-as-a-Service contracts will accordingly take one of two forms:
\begin{itemize}[nosep]
  \item a \emph{co-funded venture} with audited accounts, in which the laboratory shares development costs and holds audit rights, as in the fifty-fifty alliances of Table~\ref{tab:precedents}; this raises the laboratory's cost share $\varepsilon_I$;
  \item a \emph{royalty on net sales} at a rate $\rho=\alpha_\pi m$ set to deliver the intended profit share at the expected margin.
\end{itemize}
The model is written in terms of $\alpha_\pi$ for comparability across contract forms, and Section~\ref{sec:calibration} calibrates $\alpha_\pi$ from observed royalty rates.

\subsection{The share: precedents, observed terms and the contested half}
\label{sec:share}

Fifty-fifty is a familiar figure in industries where invention is expensive and production capital-intensive. Table~\ref{tab:precedents} lists pharmaceutical alliances in which the partners share profits equally, and aerospace and defense joint ventures owned in equal halves. Bristol Myers Squibb reports for Eliquis that ``profits and losses are shared equally on a global basis''~\citep{bms_10k}. Biogen reports for Leqembi that ``all costs \ldots\ are shared equally between us and Eisai. We also share profits and losses equally''~\citep{biogen_10k}. In every pharmaceutical case the base is profit, and in most the partners also share development costs. None splits revenue, and none involves a party that contributes discovery alone.

\begin{table}[ht]
\centering
\small
\caption{Precedents for an equal split, with the accounting base of the split.}
\label{tab:precedents}
\begin{tabularx}{\textwidth}{l l L}
\toprule
\textbf{Product / venture} & \textbf{Partners} & \textbf{Split and base} \\
\midrule
Eliquis & BMS -- Pfizer & Profits and losses shared equally worldwide~\citep{bms_10k} \\
Leqembi & Eisai -- Biogen & Costs, profits and losses shared equally~\citep{biogen_10k} \\
Dupixent & Sanofi -- Regeneron & Profits 50/50 in the U.S.; 65/35 to 55/45 elsewhere~\citep{regeneron_10k} \\
Lynparza & AstraZeneca -- Merck & Gross profits shared equally; \usd{1.6}\,bn upfront~\citep{az_merck_2017} \\
DXd antibody--drug conjugates & Daiichi Sankyo -- Merck & Costs and profits shared equally (ex-Japan); \usd{4}\,bn upfront~\citep{daiichi_merck_2023} \\
Comirnaty & BioNTech -- Pfizer & Gross profits shared evenly~\citep{biontech_20f} \\
CFM International & GE -- Safran & 50/50 equity joint venture since 1974~\citep{wiki_cfm} \\
United Launch Alliance & Boeing -- Lockheed Martin & 50/50 equity joint venture since 2006~\citep{wiki_ula} \\
\bottomrule
\end{tabularx}
\end{table}

Deals in which an AI company supplies discovery capacity are written on a revenue base: upfront payments, milestones and royalties on net sales.
\begin{itemize}[nosep]
  \item Isomorphic Labs' 2024 agreement with Eli Lilly carried \usd{45}\,m upfront, up to \usd{1.7}\,bn in milestones and ``tiered royalties of up to low double digits on net sales''~\citep{isomorphic_lilly}.
  \item Exscientia's 2022 agreement with Sanofi reached at most 21\% royalties, with clinical co-investment~\citep{exscientia_sanofi}.
  \item Insilico's 2026 agreement with Lilly paid \usd{115}\,m upfront~\citep{insilico_lilly}.
  \item Royalties on pharmaceutical and biotechnology licences have historically averaged about 7\% of sales~\citep{goldscheider_2002}.
\end{itemize}
Converted to a profit base with Lemma~\ref{lem:contract}, these terms are larger than they look (Table~\ref{tab:royaltyconv}): at operating margins of 20--40\%, a 7\% royalty equals 18--35\% of operating profit, and a ``low double digit'' royalty equals 25--75\%. We use these conversions to calibrate the laboratory's share at 0.25, with one half as the upper end of the range.

\begin{table}[ht]
\centering
\small
\caption{Royalty rates on sales expressed as shares of operating profit ($\rho/m$, Lemma~\ref{lem:contract}).}
\label{tab:royaltyconv}
\begin{tabular}{lccc}
\toprule
\textbf{Royalty on sales} & \textbf{Margin 20\%} & \textbf{Margin 30\%} & \textbf{Margin 40\%} \\
\midrule
5\% & 25\% & 17\% & 12\% \\
7\% (pharma average) & 35\% & 23\% & 18\% \\
15\% (``low double digits'', upper) & 75\% & 50\% & 38\% \\
21\% (Exscientia--Sanofi maximum) & 105\% & 70\% & 52\% \\
\bottomrule
\end{tabular}
\end{table}

Proposition~\ref{prop:half} explains why the observed terms lie below one half. The share is $\tfrac12+(\lambda_L-\omega)/2$, where $\omega$ is the share of the surplus the partner can obtain from a rival laboratory or from in-house discovery with open-weight models, and $\lambda_L$ the share the laboratory can obtain with a rival incumbent. One half requires symmetric outside options. With several frontier laboratories competing for each partner, and with open-weight models reaching frontier capability within months, partners hold the stronger outside option, and the observed band implies $\omega-\lambda_L$ of about 0.3 to 0.6. The share would rise towards one half only where a laboratory's internal models are durably ahead of both rivals and open weights, or where the laboratory can choose among many incumbents.

Three facts set the stakes of the profit pool:
\begin{itemize}[nosep]
  \item bringing one new molecule to approval costs about \usd{2.56}\,bn in capitalised R\&D, including failures~\citep{dimasi_2016};
  \item the value of a drug is concentrated in its effective market exclusivity of 12.5 to 13.6 years~\citep{grabowski_2016};
  \item once six generic competitors enter, prices fall by more than 95\%~\citep{fda_generics_2019}.
\end{itemize}
OpenAI's chief financial officer has described a revenue-based version of the contract: ``Let's say in drug discovery, if we licensed our technology, you have a breakthrough. The drug takes off, and we get a licensed portion of all its sales''~\citep{bi_friar_podcast}.

\subsection{Profit arithmetic}
\label{sec:arith}

Let $V\!A_s$ be the value added of patentable sector $s$, $\psi_s$ the share of it attributable to a co-invented patent, $p_s$ the share produced on such patents, $\pi_{V\!A}$ the profit share of value added, and $A$ the appropriability factor. The laboratory's PaaS profit is
\begin{equation}
  \Pi_{\text{PaaS}}=\alpha_\pi\,(1-\varepsilon_I)\,A\,\pi_{V\!A}\sum_s p_s\,\psi_s\,V\!A_s .
  \label{eq:paas}
\end{equation}
Section~\ref{sec:calibration} evaluates this on an apportioned pool of patentable operating profit of about \usd{1.5}\,tn and finds that, at plausible penetration, the IP line contributes a tenth to a fifth of the investor requirement.

\section{A Formal Model of Token Rents and Patent Rents}
\label{sec:model}

This section develops a model in which a frontier laboratory can earn a return on its models in three ways:
\begin{itemize}[nosep]
  \item selling the \emph{execution} of frontier-only tasks by the token, while its capability lead lasts;
  \item selling the execution of \emph{commodity} tasks at cost plus a markup, as a utility;
  \item supplying the \emph{inventions} on which physical production rests, against a share of the operating profit that production generates.
\end{itemize}
The model isolates the share of value captured, the duration of capture and the deflation of compute costs. It keeps a strict accounting distinction between revenue, value added, royalties and profits (Section~\ref{sec:accounting}). Three features distinguish it from a simple comparison of tokens and patents:
\begin{itemize}[nosep]
  \item both sides face competition: open weights on the token side, rival laboratories and in-house discovery on the patent side;
  \item the value that customers pay for AI execution rises with model capability, and the appropriability of inventions falls as invention becomes cheaper;
  \item results are stated per dollar of value added (intensity) and in total (scale), because the two bases differ.
\end{itemize}
The central result is conditional, and it is a sufficient condition. All proofs are in Appendix~\ref{app:proofs}.

\subsection{Environment}

Time $t\ge0$ is continuous and measured in years.

\paragraph{Tasks.} The economy contains a continuum of tasks with aggregate annual value $W(t)$, measured at the cost of the labour and capital that perform them today, a value-added concept. Each task requires a capability $k\ge0$. $G_t(k)$ is the share of $W(t)$ held by tasks requiring capability at most $k$. In the benchmark case the set of tasks is fixed, $W(t)=W$ and $G_t=G$. Section~\ref{sec:taskcreation} allows new tasks to appear.

\paragraph{Capability.} The capability frontier of closed laboratories is $K(t)$, non-decreasing with $K(t)\to\infty$. Open-weight models reach the same capability with a lag $L>0$: $K_o(t)=K(t-L)$. A task is \emph{frontier-only} at $t$ if $K_o(t)<k\le K(t)$, and \emph{commodity} if $k\le K_o(t)$. We write $t_k=\inf\{t:K(t)\ge k\}$.

\paragraph{Cost of AI execution.} $c(k,t)$ is the compute cost of performing a task of capability $k$ at $t$, per dollar of its value.

\begin{assumption}[Deflation]\label{ass:deflation}
For every $k$ and $t\ge t_k$, $c(k,t)=c(k,t_k)e^{-\lambda(t-t_k)}$, with $\lambda>0$ and $c(k,t_k)\le\bar c$.
\end{assumption}

\paragraph{Token prices.} The laboratory's price per dollar of task value is $p(k,t)$, its \emph{revenue} per dollar of value added performed by AI.

\begin{assumption}[Competitive fringe]\label{ass:fringe}
For commodity tasks, $p(k,t)\le(1+\mu_c)\,c(k,t)$, where $\mu_c\ge0$ is the markup over cost that brand, trust and integration sustain against open-weight substitutes.
\end{assumption}

\begin{assumption}[Value cap]\label{ass:cap}
For frontier-only tasks, $p(k,t)\le\bar\kappa_F(t)<1$, the share of a task's value that AI execution saves the customer at date $t$.
\end{assumption}

Token \emph{profit} is revenue times the gross margin on inference: $g_F$ on frontier tokens, before training costs.

\paragraph{Patent-derived production.} Invention $i$ is patented at $t_i$. After a development lag $D$, it supports a line of production for $T$ years of effective exclusivity. Each year that line generates revenue $Q_i$, value added $V\!A_i$ and operating profit $\Pi_i=\pi_{V\!A}V\!A_i=mQ_i$, where $\pi_{V\!A}$ is the profit share of value added and $m$ the operating margin on sales. Only a share $\psi\in(0,1]$ of the line's value added is attributable to the co-invented patent (Section~\ref{sec:apportionment}).

\paragraph{Contracts.} The laboratory's claim can be written as a revenue share $\alpha_R$ (a royalty at rate $\rho$ on net sales is the usual form), a value-added share $\alpha_{V\!A}$, or a profit share $\alpha_\pi$. Patent-as-a-Service is defined on the profit base. The laboratory bears its own discovery costs, a share $\varepsilon_I$ of its PaaS revenue, and none of the physical costs.

\begin{assumption}[Non-deflation of physical value]\label{ass:physical}
$Q_i$, $V\!A_i$ and $\Pi_i$ are priced in markets for physical goods and services and do not decline with the cost of computation.
\end{assumption}

\begin{assumption}[Invention-cost deflation]\label{ass:invcost}
The compute cost of generating an invention of given expected value declines at rate $\delta_I>0$: $c_I(t)=c_{I,0}e^{-\delta_It}$. The same holds for the compute cost of designing around an existing invention.
\end{assumption}

The second sentence of Assumption~\ref{ass:invcost} is new relative to a naive model. Cheap invention cuts both ways.

\subsection{Contract bases, feasibility and verifiability}

\begin{lemma}[Contract equivalence, feasibility and verifiability]\label{lem:contract}
\begin{enumerate}[nosep,label=(\roman*)]
  \item A profit share $\alpha_\pi$ yields the same laboratory revenue as a revenue share $\alpha_R=\alpha_\pi m$ or a value-added share $\alpha_{V\!A}=\alpha_\pi\pi_{V\!A}$.
  \item A royalty at rate $\rho$ on sales equals a profit share $\alpha_\pi=\rho/m$.
  \item If the partner bears all production costs, a revenue share is feasible only if $\alpha_R\le m$. A profit share $\alpha_\pi\in[0,1]$ is always feasible.
  \item If the partner can shift costs into the line at private cost $\chi$ per dollar shifted, a profit-share contract with $\alpha_\pi>\chi$ induces cost-shifting and the laboratory receives less than $\alpha_\pi\Pi$. A royalty on verifiable net sales at rate $\rho=\alpha_\pi m$ delivers the intended transfer whenever sales are verifiable and the margin $m$ is contractible ex ante.
\end{enumerate}
\end{lemma}

Part (iv) explains the contracts observed in practice. Operating profit of a single line is not verifiable without audit rights over cost allocation and transfer prices. The equal profit splits of Table~\ref{tab:precedents} are co-funded alliances in which both parties share and audit costs. Arm's-length licences use royalties on net sales, which are verifiable, with the rate calibrated to the expected margin. Patent-as-a-Service therefore takes one of two forms:
\begin{itemize}[nosep]
  \item a co-funded joint venture with audited profit, which raises the laboratory's cost share $\varepsilon_I$;
  \item a royalty on net sales at rate $\rho=\alpha_\pi m$, whose profit-equivalent is $\alpha_\pi$.
\end{itemize}
The model is written in $\alpha_\pi$ for comparability. Section~\ref{sec:calibration} calibrates $\alpha_\pi$ from observed royalty rates, not from a theoretical half.

\subsection{The decay of token rents}

\begin{lemma}[Frontier squeeze]\label{lem:squeeze}
With a fixed task set, let $f(t)=G(K(t))-G(K(t-L))$ be the share of task value that is frontier-only at $t$. Then $\lim_{t\to\infty}f(t)=0$ and $\int_0^\infty f(t)\,dt\le L$.
\end{lemma}

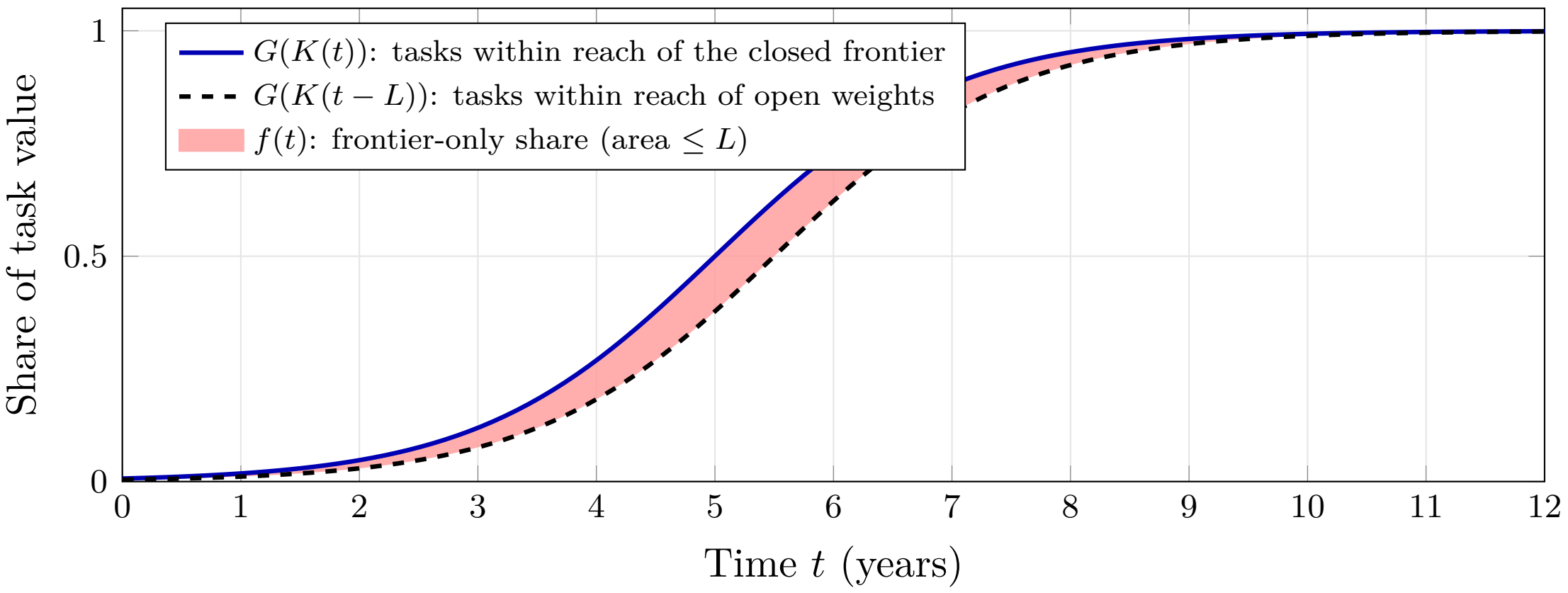
\begin{figure}[ht]
\centering
\begin{tikzpicture}
\begin{axis}[
  width=0.9\textwidth, height=6cm,
  xlabel={Time $t$ (years)}, ylabel={Share of task value},
  xmin=0, xmax=12, ymin=0, ymax=1.05,
  legend pos=north west, legend cell align=left, legend style={font=\scriptsize},
  tick label style={font=\footnotesize}, grid=major, grid style={gray!20}]
\addplot[very thick, blue!70!black, domain=0:12, samples=120]{1/(1+exp(-(x-5)))};
\addlegendentry{$G(K(t))$: tasks within reach of the closed frontier}
\addplot[very thick, dashed, black, domain=0:12, samples=120]{1/(1+exp(-(x-5-0.5)))};
\addlegendentry{$G(K(t-L))$: tasks within reach of open weights}
\addplot[name path=a, draw=none, domain=0:12, samples=120, forget plot]{1/(1+exp(-(x-5)))};
\addplot[name path=b, draw=none, domain=0:12, samples=120, forget plot]{1/(1+exp(-(x-5-0.5)))};
\addplot[red!40, opacity=0.8] fill between[of=a and b];
\addlegendentry{$f(t)$: frontier-only share (area $\le L$)}
\end{axis}
\end{tikzpicture}
\caption{Illustration of Lemma~\ref{lem:squeeze} with a logistic path of $G(K(t))$ and $L=0.5$ years. The shaded band is the only region where a closed laboratory can price above the competitive fringe.}
\label{fig:squeeze}
\end{figure}

\subsubsection{Task creation}
\label{sec:taskcreation}

Lemma~\ref{lem:squeeze} assumes a fixed set of tasks, so that each task crosses the frontier window once. Acemoglu and Restrepo~\citep{acemoglu_restrepo_2018} emphasise that automation also creates new tasks. If the new tasks require frontier capability when they appear, the frontier window never empties.

\begin{proposition}[Frontier share with task creation]\label{prop:taskcreation}
Suppose new tasks arrive at rate $g_W>0$ as a share of $W(t)$, each requiring the frontier capability of its arrival date, so that $W(t)=W_0e^{g_Wt}$. Then the frontier-only share converges to
\begin{equation}
f_\infty=1-e^{-g_WL}\approx g_WL,
\end{equation}
and frontier token profit converges to a flow $\bar\kappa_Fg_F(1-e^{-g_WL})W(t)$ that grows with the economy. Its integral over time is unbounded. The frontier share remains small whenever $g_WL\ll1$.
\end{proposition}

With $g_W$ of a few per cent per year and $L$ below one year, the steady-state frontier share is one to a few per cent of the economy. The lifetime bound of the next proposition therefore holds for the existing stock of tasks, while new tasks add a permanent but thin frontier flow.

\subsection{The value cap rises with capability}
\label{sec:valuecaplaw}

The value cap $\bar\kappa_F$ is not a constant. Section~\ref{sec:calibration} measures it from OpenAI's GDPval benchmark, which records, for each model, the probability $w$ that its output is judged at least as good as an expert's, and the cost of a workflow in which an expert reviews the output and redoes the task when it fails~\citep{gdpval}.

\begin{proposition}[Value-cap decomposition]\label{prop:valuecap}
Let $H$ be the expert's cost per task, $R$ the expert's cost of reviewing a model output, $M$ the model's API cost, and $w$ the model's win rate. In a one-attempt-with-review workflow, the share of the task's cost that AI saves is
\begin{equation}
\bar\kappa_F(w)=w-\frac{R+M}{H}.
\label{eq:valuecap}
\end{equation}
It rises one-for-one with the win rate and tends to $1-R/H$ as $w\to1$.
\end{proposition}

Equation~\eqref{eq:valuecap} is an accounting identity for the workflow that GDPval itself uses to compute its cost improvements, not an independent empirical law; Section~\ref{sec:calibration} makes this explicit. Its content lies in the decomposition: the value cap is the win rate net of the review burden, so it is bounded above by $1-R/H$ and rises with capability. Since $K(t)\to\infty$, $w\to1$, and the value cap rises from its 2025 value of about 15\% towards a limit of about 76\% on GDPval's cost structure. The token side of every comparison below therefore strengthens over time. We report results as a function of $w$ and in two regimes:
\begin{itemize}[nosep]
  \item the \emph{current regime}, at the value cap measured in 2025;
  \item the \emph{mature regime}, at the limit of Equation~\eqref{eq:valuecap}.
\end{itemize}

\subsection{Bounds on the token business}

\begin{proposition}[Lifetime frontier token bound]\label{prop:lifetime}
With a fixed task set, cumulative frontier token revenue over all time is at most $\bar\kappa_FLW$, and cumulative frontier token profit before training costs is at most $\bar\kappa_Fg_FLW$, where $\bar\kappa_F$ is the maximum value cap over the period.
\end{proposition}

\begin{proposition}[Commodity decay and cost-plus convergence]\label{prop:costplus}
\begin{enumerate}[nosep,label=(\roman*)]
  \item For any fixed portfolio of commodity tasks, $R^C_{\text{tok}}(t)\le(1+\mu_c)\bar cWe^{-\lambda(t-\tau)}$, where $\tau$ is the date by which all tasks of the portfolio are commodity.
  \item On commodity tasks, revenue per dollar of execution cost is at most $1+\mu_c$, and profit per dollar of value added is at most $\mu_cc(k,t)\to0$.
\end{enumerate}
\end{proposition}

\begin{corollary}[Vanishing token share]\label{cor:vanish}
With a fixed task set, $\lim_{t\to\infty}R_{\text{tok}}(t)/W=0$.
\end{corollary}

\begin{proposition}[Utility route]\label{prop:utility}
Commodity profit per dollar of value added vanishes, but commodity profit in total does not. If the compute cost base of commodity serving is $C_c(t)$, commodity profit is at most $\mu_cC_c(t)$. It is earned by whoever owns or leases the compute at cost and sells its output at the markup, and it scales with the compute base rather than with the value of the tasks performed.
\end{proposition}

Proposition~\ref{prop:utility} is the formal content of the observation that a cost-plus utility is not a condemnation. Cloud computing earns operating margins of 35--39\% on hundreds of billions of dollars of cost. Two qualifications matter for what follows. First, the markup is earned by whoever owns the compute; the laboratories are, on current contracts, its tenants. Second, under Assumption~\ref{ass:fringe} the markup covers at most differentiation and the return on the capital that serves commodity tasks. A utility that earns the competitive return on its capital has a net present value of zero: it supports debt and cash, not equity value above the capital invested. We use the term \emph{rent} for profit in excess of the competitive return on capital. Commodity serving earns a return; it does not, in the limit, earn a rent.

\subsection{Patent rents and the conditional dominance theorem}

\begin{proposition}[Lifetime patent rent]\label{prop:patentrent}
Per dollar of annual value added of patent-derived production attributable to the patent, the laboratory's profit is $\alpha_\pi\pi_{V\!A}A(1-\varepsilon_I)$ per year for $T$ years after the lag $D$, where $A\in(0,1]$ is the appropriability factor of Proposition~\ref{prop:appropriability}. Its present value at rate $r$ is
\begin{equation}
\Theta_{\text{pat}}=\alpha_\pi\,\pi_{V\!A}\,A\,(1-\varepsilon_I)\,e^{-rD}\,\frac{1-e^{-rT}}{r}.
\end{equation}
Per dollar of annual value added performed by AI, the present value of frontier token profit is at most $\Theta_{\text{tok}}=\bar\kappa_Fg_F(1-e^{-rL})/r$.
\end{proposition}

\begin{theorem}[Rent dominance: sufficient condition and exact characterisation]\label{thm:rentratio}
Define the Rent Ratio
\begin{equation}
\boxed{\;\Lambda_r=\frac{\Theta_{\text{pat}}}{\Theta_{\text{tok}}}=\frac{\alpha_\pi\,\pi_{V\!A}\,A\,(1-\varepsilon_I)\,e^{-rD}\,(1-e^{-rT})}{\bar\kappa_F\,g_F\,(1-e^{-rL})}\;}
\label{eq:law}
\end{equation}
and its undiscounted limit $\Lambda=\alpha_\pi\pi_{V\!A}A(1-\varepsilon_I)T/(\bar\kappa_Fg_FL)$. For a given token strategy, let $\theta\in[0,1]$ be the share of the bound $\Theta_{\text{tok}}$ that it attains. Then:
\begin{enumerate}[nosep,label=(\roman*)]
  \item \emph{Sufficient condition.} If $\Lambda_r>1$, patent capture yields a higher lifetime profit per dollar of value added than every token strategy consistent with Assumptions~\ref{ass:fringe} and~\ref{ass:cap}.
  \item \emph{Exact characterisation.} Patent capture yields a higher lifetime profit than a given token strategy if and only if $\Lambda_r>\theta$.
  \item \emph{Equivalence at the bound.} $\Lambda_r>1$ is necessary and sufficient only against a strategy that attains the bound ($\theta=1$). If $\Lambda_r\le1$, the comparison is undetermined without $\theta$.
\end{enumerate}
\end{theorem}

Because $\bar\kappa_F$ rises with capability (Proposition~\ref{prop:valuecap}), $\Lambda_r$ falls over time for given patent-side parameters. The theorem compares \emph{intensities}, rents per dollar of value added. It says nothing about scale, which Proposition~\ref{prop:scale} addresses.

\begin{proposition}[Domination frontiers]\label{prop:frontiers}
Holding the other parameters fixed, $\Lambda_r>1$ if and only if
\begin{enumerate}[nosep,label=(\roman*)]
  \item the profit share exceeds $\alpha_\pi^\ast=\bar\kappa_Fg_F(1-e^{-rL})/[\pi_{V\!A}A(1-\varepsilon_I)e^{-rD}(1-e^{-rT})]$;
  \item the lead of closed models is shorter than $L^\ast=-r^{-1}\ln(1-X)$, $X=\alpha_\pi\pi_{V\!A}A(1-\varepsilon_I)e^{-rD}(1-e^{-rT})/(\bar\kappa_Fg_F)$, with $L^\ast=\infty$ when $X\ge1$;
  \item the development lag is shorter than $D^\ast=r^{-1}\ln[\alpha_\pi\pi_{V\!A}A(1-\varepsilon_I)(1-e^{-rT})/(\bar\kappa_Fg_F(1-e^{-rL}))]$;
  \item the effective exclusivity exceeds $T^\ast=-r^{-1}\ln(1-Z)$, $Z=\bar\kappa_Fg_F(1-e^{-rL})/[\alpha_\pi\pi_{V\!A}A(1-\varepsilon_I)e^{-rD}]$, with no finite $T^\ast$ when $Z\ge1$.
\end{enumerate}
Replacing $1$ by $\theta$ gives the frontiers against a strategy attaining the share $\theta$ of its bound.
\end{proposition}

\begin{proposition}[Comparative statics]\label{prop:statics}
The elasticities of $\Lambda_r$ are $+1$ with respect to $\alpha_\pi$, $\pi_{V\!A}$, $A$ and $1-\varepsilon_I$; $-1$ with respect to $\bar\kappa_F$ and $g_F$; $\partial\ln\Lambda_r/\partial D=-r$; $\partial\ln\Lambda_r/\partial T=re^{-rT}/(1-e^{-rT})>0$; $\partial\ln\Lambda_r/\partial L=-re^{-rL}/(1-e^{-rL})<0$. The effect of $r$ is negative whenever $T\ge L$.
\end{proposition}

\subsection{Intensity versus scale}

\begin{proposition}[Three routes to the investor requirement]\label{prop:scale}
Let $\Pi^\ast$ be the annual profit investors require. The laboratory's annual profit is the sum of three flows:
\begin{align}
\Pi_F(t)&\le\bar\kappa_F(t)\,g_F\,f(t)\,W(t) &&\text{(frontier tokens)},\\
\Pi_U(t)&\le\mu_c\,C_c(t) &&\text{(commodity utility)},\\
\Pi_P(t)&=\alpha_\pi(1-\varepsilon_I)\,\pi_{V\!A}\,A\,p(t)\,\psi\,V\!A_{\text{pat}} &&\text{(IP line)},
\end{align}
where $p(t)$ is the share of patentable-sector value added $V\!A_{\text{pat}}$ produced on co-invented patents and $\psi$ the apportionment factor. Over a transition of duration $H$ with a fixed task set, average annual frontier profit is at most $\bar\kappa_Fg_FLW/H$. The investor requirement is met if and only if $\Pi_F+\Pi_U+\Pi_P\ge\Pi^\ast$. A high Rent Ratio does not imply $\Pi_P\ge\Pi^\ast$, because $\Pi_P$ is proportional to the apportioned patentable base and to penetration, while $\Pi_F$ is proportional to the whole economy.
\end{proposition}

Proposition~\ref{prop:scale} is the reason the paper's near-term claim is that an IP line \emph{adds} to tokens. Per dollar of value added, patents can be an order of magnitude more profitable than frontier tokens and still contribute less in total, because their base is narrower. The calibration in Section~\ref{sec:calibration} evaluates all three flows.

\subsection{The terminal state: patents as the residual rent}
\label{sec:terminal}

The three flows behave differently as capability matures. The commodity flow is a return on capital. The frontier flow depends on the window $L$ and, with task creation, on the arrival rate of new tasks. The patent flow depends on the stock of co-invented production. The following proposition characterises the limit.

\begin{proposition}[Terminal state]\label{prop:terminal}
Let $t\to\infty$ with $w\to1$, task creation at rate $g_W\ge0$, and commodity serving earning the competitive return on its capital. Define rent as profit in excess of that return. Then, per unit of the economy:
\begin{enumerate}[nosep,label=(\roman*)]
  \item commodity rents vanish;
  \item frontier rents converge to the flow $\bar\kappa_F^\infty g_F(1-e^{-g_WL})W(t)$, with $\bar\kappa_F^\infty=1-R/H$, a share of order $g_WL$ of the economy;
  \item patent rents converge to $\alpha_\pi(1-\varepsilon_I)\pi_{V\!A}A_\infty\,p\,\psi\,V\!A_{\text{pat}}(t)$, with $A_\infty=\min\{1,e\}$.
\end{enumerate}
The patent share of total rents exceeds one half if and only if the penetration of co-invented production exceeds
\begin{equation}
p^\ast=\frac{\bar\kappa_F^\infty g_F(1-e^{-g_WL})\,W}{\alpha_\pi(1-\varepsilon_I)\pi_{V\!A}A_\infty\,\psi\,V\!A_{\text{pat}}}.
\label{eq:pstar}
\end{equation}
Without task creation ($g_W=0$), frontier rents vanish and patents are the only rent.
\end{proposition}

Proposition~\ref{prop:terminal} is the long-run form of the paper's thesis. In the terminal state, execution is a utility earning the cost of capital, the frontier is a thin band renewed only by new tasks, and the durable rent is the patent. Whether patents are then the \emph{dominant} rent depends on how much of patentable production AI co-invents, relative to the threshold~\eqref{eq:pstar}, which Section~\ref{sec:calibration} evaluates. The statement concerns rents, which is what equity value above invested capital rests on; it does not say that patents provide most of the laboratories' cash, which the utility route and frontier tokens can still do.

\subsection{Deflation as a double-edged force}

\begin{proposition}[Divergence of returns on compute]\label{prop:divergence}
Let $\rho_{\text{tok}}\le1+\mu_c$ be marginal revenue per dollar of compute in commodity serving, $V_\Pi$ the present value of operating profit of a successful patent-derived product, $s$ the probability that a discovery becomes one, and $\rho_{\text{pat}}(t)=\alpha_\pi sAV_\Pi/c_I(t)$ the expected PaaS revenue per dollar of discovery compute. Then $\rho_{\text{pat}}(t)/\rho_{\text{tok}}\ge\alpha_\pi sAV_\Pi e^{\delta_It}/[(1+\mu_c)c_{I,0}]\to\infty$.
\end{proposition}

\begin{proposition}[Appropriability under cheap design-around]\label{prop:appropriability}
Let a product class generate operating profit $\Pi_{\text{class}}$, shared equally among the original product and $\nu$ non-infringing substitutes. A substitute requires a design-around at compute cost $c_I(t)$ and a physical entry cost $F_{da}$ (plants, trials, approvals). Under free entry,
\begin{equation}
\nu(t)=\max\Big\{0,\ \frac{\Pi_{\text{class}}}{F_{da}+c_I(t)}-1\Big\},\qquad
A(t)=\frac{1}{1+\nu(t)}=\min\Big\{1,\ e+\frac{c_I(t)}{\Pi_{\text{class}}}\Big\},\quad e=\frac{F_{da}}{\Pi_{\text{class}}}.
\end{equation}
As $c_I\to0$, appropriability converges to $e$, the ratio of physical entry cost to class profit. It is one where physical entry costs exceed class profit, and zero where entry requires no physical investment.
\end{proposition}

A second channel of erosion runs through patent validity rather than design-around. If the person having ordinary skill in the art is deemed to have AI tools, the non-obviousness bar rises~\citep{ksr_2007,uspto_rfc_2024}, and inventions that AI makes routine may fail it. We represent this as a probability $v$ that a co-invented patent is invalidated or narrowed, which reduces effective exclusivity to $T_{\text{eff}}=(1-v)T$. It enters the Rent Ratio through $T$, and the calibration treats it as a scenario (Table~\ref{tab:scenarios}). Unlike design-around, this channel has no floor in physical entry costs: it is bounded only by patent doctrine.

Proposition~\ref{prop:appropriability} resolves the asymmetry between Assumption~\ref{ass:invcost} and the patent side for the design-around channel. Cheap invention erodes appropriability, but only down to a floor set by the physical cost of entering the market. That floor is high in pharmaceuticals, where each entrant must fund its own trials and approval, and low in software and finance, where entry requires no plant. The same deflation that makes discovery cheap therefore concentrates durable patent rents in the sectors with factories, which are the sectors the laboratories cannot enter alone.

\subsection{The patent stock}

\begin{proposition}[Patent stock law]\label{prop:stock}
Let $n(t)$ be the flow of successful co-invented products, each yielding annual operating profit $\pi_y$ for $T$ years after the lag $D$. With a constant flow $n$, the stock in force is $S^\ast=nT$ and the laboratory's PaaS profit is $\alpha_\pi(1-\varepsilon_I)A\pi_ynT$. A required annual profit $\Pi_P^\ast$ needs $n^\ast=\Pi_P^\ast/[\alpha_\pi(1-\varepsilon_I)A\pi_yT]$ successful products and $N^\ast=n^\ast/s$ discoveries per year, at a compute cost $N^\ast c_I(t)$.
\end{proposition}

\subsection{Allocation, bargaining and integration}

\begin{proposition}[Optimal allocation and revenue mix]\label{prop:mix}
Let discovery produce $N(t)=A_0e^{\delta_It}C_I^\beta$ successful products ($0<\beta<1$) and let PaaS profit be bounded by the apportioned patentable base. The optimal discovery compute is $C_I^\ast(t)=[\alpha_\pi sAV_\Pi\beta A_0/(1+\mu_c)]^{1/(1-\beta)}e^{\delta_It/(1-\beta)}$ until the bound binds. With a fixed task set, the patent share of revenue tends to one; with task creation or a growing utility base, it tends to an interior share.
\end{proposition}

\begin{proposition}[The contested half]\label{prop:half}
Let $S$ be the operating surplus from industrialising an invention. Let the partner's outside option be $d_P=\omega S$, where $\omega\in[0,1)$ is the share of the surplus it can obtain from a rival laboratory or from in-house discovery with open-weight models, and the laboratory's outside option $d_L=\lambda_LS$, where $\lambda_L\in[0,1)$ is the share it can obtain with a rival incumbent. The Nash bargaining solution and the Shapley value both give the laboratory
\begin{equation}
\alpha_\pi=\frac12+\frac{\lambda_L-\omega}{2}.
\label{eq:half}
\end{equation}
The share is one half only under symmetric outside options ($\omega=\lambda_L$), of which bilateral essentiality ($\omega=\lambda_L=0$) is a special case. With $n\ge2$ undifferentiated laboratories competing for the partner, the laboratory's share converges to its discovery cost as a fraction of the surplus, $\alpha_\pi\to c_L/S$: discovery becomes cost-plus, like commodity tokens. The open-weight lag $L$ bounds $\omega$ from below, because the partner can always wait $L$ and discover with open weights: $\omega\ge q\,e^{-rL}(1-h)$, where $q$ is the relative quality of open-weight discovery and $h$ the probability that a rival files first during the wait.
\end{proposition}

Proposition~\ref{prop:half} replaces a ``law of the half'' with a bargaining outcome that depends on the relative scarcity of discovery capacity and industrial capacity. One half is a ceiling attained under symmetric outside options. The observed royalty band of AI-discovery deals, equivalent to profit shares of 18--35\% (Table~\ref{tab:royaltyconv}), implies $\omega-\lambda_L\approx0.3$--$0.6$: partners currently hold the stronger outside option. The model's own open-weight lag is one reason. Section~\ref{sec:calibration} calibrates $\alpha_\pi$ at 0.25, with one half as the upper end of the range.

\begin{proposition}[Partnership versus integration]\label{prop:make}
The laboratory prefers Patent-as-a-Service to integrating into production, which requires capital $K$ at cost $r_L$ and a fixed cost $F$, if and only if $(1-\alpha_\pi)S\le r_LK+F$.
\end{proposition}

\subsection{Main result}

\begin{theorem}[Conditional Patent-as-a-Service result]\label{thm:paas}
Under Assumptions~\ref{ass:deflation}--\ref{ass:invcost}:
\begin{enumerate}[nosep,label=(\roman*)]
  \item \emph{(unconditional)} with a fixed task set, token revenue as a share of value tends to zero, cumulative frontier token profit is at most $\bar\kappa_Fg_FLW$, and the API converges to a cost-plus utility whose total profit scales with the compute base (Propositions~\ref{prop:lifetime}--\ref{prop:utility}); with task creation, a frontier flow of order $g_WL$ of the economy persists (Proposition~\ref{prop:taskcreation});
  \item \emph{(unconditional in the long run)} the return on discovery compute overtakes and diverges from the return on token serving at rate $\delta_I$, while appropriability converges to the physical entry-cost ratio $e$ (Propositions~\ref{prop:divergence} and~\ref{prop:appropriability});
  \item \emph{(conditional, intensity)} per dollar of value added, patent capture dominates every admissible token strategy whenever $\Lambda_r>1$, and a strategy attaining a share $\theta$ of its bound if and only if $\Lambda_r>\theta$; because $\bar\kappa_F$ rises with capability, the region in which this holds shrinks over time unless $\alpha_\pi$, $A$ or $T$ rise;
  \item \emph{(conditional, scale)} the investor requirement is met if and only if the sum of frontier, utility and IP-line profits reaches $\Pi^\ast$; the IP line's contribution is bounded by the apportioned patentable base (Proposition~\ref{prop:scale});
  \item \emph{(conditional, contract)} the laboratory's profit share is $\tfrac12+(\lambda_L-\omega)/2$, equal to one half only under symmetric outside options, and partnership is preferred to integration when $(1-\alpha_\pi)S\le r_LK+F$;
  \item \emph{(terminal state)} as $w\to1$, commodity rents vanish, frontier rents shrink to a flow of order $g_WL$ of the economy, and patents are the residual durable rent; they are the dominant rent if and only if co-invented production exceeds the penetration $p^\ast$ of Equation~\eqref{eq:pstar} (Proposition~\ref{prop:terminal}).
\end{enumerate}
\end{theorem}

The theorem separates what the model proves from what the data must decide, and it separates intensity from scale. Parts (i) and (ii) follow from deflation and competition on both sides. Parts (iii) to (v) define regions of parameter space. Part (vi) is the long-run statement: it holds under the same assumptions, and its empirical content is the threshold $p^\ast$. Section~\ref{sec:calibration} measures where the industry stands in each part, in the current regime and in the mature one. The model's components are standard: a task-based economy, Nash bargaining with outside options, free entry, present-value comparison. Its contribution is their assembly into a calibrated and conditional version of Teece's~\citep{teece_1986} argument for frontier AI.

\section{Calibration and Sensitivity Analysis}
\label{sec:calibration}

This section takes the model to the data in six steps:
\begin{enumerate}[nosep]
  \item it records the accounting basis of every input and corrects the valuation of a discovery;
  \item it fits the value-cap law on GDPval and extrapolates the token side over time;
  \item it calibrates the patent side from observed contracts and physical entry costs, not from a theoretical half;
  \item it evaluates the Rent Ratio in the current and the mature regime, with full sensitivity analysis;
  \item it compares the three routes of Proposition~\ref{prop:scale} on an apportioned patentable base, against the world market for intellectual property;
  \item it addresses the timing of cash.
\end{enumerate}

\subsection{Parameters and their accounting basis}

Table~\ref{tab:params} lists every parameter with its baseline, range, accounting basis and source. The inputs that drive the model are mostly of grade \textsc{A}: GDPval's cost structure, pharmaceutical R\&D cost and exclusivity, sector sizes from the World Bank, IQVIA and SIPRI, cloud margins from SEC filings, and royalty rates from the licensing literature~\citep{goldscheider_2002}. Two token-side inputs rest on leaked documents reported by the press (grade \textsc{B}): the laboratories' gross margins ($g_F$) and their revenue per dollar of compute ($\rho_{\text{tok}}$); both enter the sensitivity analysis over wide ranges. The investor requirement rests on valuations announced by the companies (grade \textsc{A}). Several figures in the narrative sections are accessed through secondary outlets because the primary pages were not machine-readable at collection; the bibliography names the primary outlet in each case. Four quantities are assumptions with no direct measurement, and the analysis reports results over their ranges: the laboratory's cost share $\varepsilon_I$, the apportionment factor $\psi$, the physical entry-cost ratio $e$ and the arrival rate of new tasks $g_W$.

\begin{table}[p]
\centering
\scriptsize
\setlength{\tabcolsep}{3pt}
\caption{Calibration. Basis: Rev = revenue; VA = value added; Profit = operating profit; Cost = cost; Rate = dimensionless rate or share.}
\label{tab:params}
\begin{tabularx}{\textwidth}{>{\raggedright\arraybackslash}p{1.15cm} L >{\raggedright\arraybackslash}p{1.7cm} >{\raggedright\arraybackslash}p{1.3cm} >{\raggedright\arraybackslash}p{1.6cm} >{\raggedright\arraybackslash}p{2.1cm}}
\toprule
\textbf{Symbol} & \textbf{Meaning} & \textbf{Basis} & \textbf{Baseline} & \textbf{Range} & \textbf{Source} \\
\midrule
$W$ & Annual value of addressable work & VA / labour value & \usd{30}\,tn & --- & \citep{reuters_anthropic_30t}\rel{b} \\
$w$ & Win rate of the frontier model against experts & Rate & 0.39 (2025) & 0.39 $\to$ 1 & \citep{gdpval}\rel{a} \\
$\bar\kappa_F$ & Value cap, $w-(R+M)/H$ & Rev per VA & 0.153 (current); 0.76 (mature) & 0.097--0.76 & Prop.~\ref{prop:valuecap}; \citep{gdpval}\rel{a} \\
$g_F$ & Gross margin on frontier tokens & Profit / Rev & 0.40 & 0.33--0.80 & \citep{biggo_margins,tokenpost_anthropic_margin}\rel{b/c} \\
$\mu_c$ & Commodity markup over cost, $g_c/(1-g_c)$ & Rate & 0.54--0.64 & 0.5--4 & AWS, Google Cloud margins\rel{a}; \citep{tokenpost_anthropic_margin}\rel{c} \\
$L$ & Open-weight lag (years) & Rate & 0.58 & 0.33--1.17 & \citep{epoch_open_lag,epoch_china_lag}\rel{c} \\
$g_W$ & Arrival rate of new frontier tasks (/yr) & Rate & 0.03 & 0--0.10 & assumption \\
$\lambda$, $\delta_I$ & Cost-per-task and invention-cost deflation (/yr) & Rate & 1.62; 2.30 & 0.9--5.8 & \citep{a16z_llmflation,epoch_price_trends,mr_navier}\rel{c} \\
$\alpha_\pi$ & Laboratory's share of operating profit & Profit share & 0.25 & 0.10--0.50 & observed royalties, Table~\ref{tab:royaltyconv}\rel{a}; Prop.~\ref{prop:half} \\
$\omega-\lambda_L$ & Net outside-option advantage of the partner & Rate & 0.5 & 0--0.8 & implied by $\alpha_\pi$ \\
$\pi_{V\!A}$ & Operating profit / value added of patented lines & Profit / VA & 0.40 & 0.20--0.60 & \citep{ilo_labour_share,nvidia_cfo_q2fy27}\rel{a/c} \\
$A$ & Appropriability under design-around, $\min\{1,e+c_I/\Pi_{\text{class}}\}$ & Rate & 0.60 & 0.30--1.00 & Prop.~\ref{prop:appropriability}; \citep{dimasi_2016}\rel{c} \\
$e$ & Physical entry cost / class profit & Rate & 0.4--0.6 (pharma) & 0--1 & \citep{dimasi_2016,deloitte_2026}\rel{c} \\
$\psi$ & Share of a line's VA attributable to the co-invented patent & Rate & 1 (pharma); 0.15 (other) & 0.1--0.3 (other) & \citep{laserdynamics}\rel{a}; assumption \\
$m$ & Operating margin on sales (royalty conversion) & Profit / Rev & 0.30 & 0.20--0.40 & assumption \\
$\varepsilon_I$ & Laboratory's own cost per dollar of PaaS revenue & Cost / Rev & 0.25 & 0.10--0.60 & assumption; Lemma~\ref{lem:contract}(iv) \\
$T$ & Effective exclusivity (years) & Rate & 12.5 & 8--20 & \citep{grabowski_2016}\rel{a} \\
$D$ & Development lag before production (years) & Rate & 7 (pharma); 2 (chips, materials) & 1--12 & \citep{phrma_rd,yahoo_jalapeno}\rel{a/c} \\
$r$ & Discount rate & Rate & 10\% & 6.8--15\% & \S\ref{sec:capital}\rel{a/c} \\
$V_\Pi$ & PV of operating profit per approved product & Profit (PV) & \usd{2.56}\,bn & 1.28--2.67\,bn & \citep{dimasi_2016,deloitte_2026}\rel{a/c} \\
$s$ & Probability a candidate reaches the market & Rate & 0.10 & --- & \citep{fortune_hassabis}\rel{c} \\
$c_{I,0}$ & Compute cost per discovery & Cost & --- & \usd{10.5}\,k--\usd{100}\,m & \citep{anthropic_enzyme,mr_navier}\rel{b/c} \\
$\Pi^\ast$ & Required annual net profit & Profit & --- & \usd{0.27}--\usd{0.50}\,tn & Eq.~\eqref{eq:rstar}\rel{c} \\
\bottomrule
\end{tabularx}
\end{table}

\subsection{The value of a discovery}

The capitalised cost of bringing a new drug to approval is \usd{2.558}\,bn (2013 dollars), including failed candidates~\citep{dimasi_2016}; Deloitte reports \usd{2.23}--\usd{2.67}\,bn per asset~\citep{deloitte_2026}. This is a cost, not revenue, value added or profit. Under free entry, the expected present value of the operating profit of an approved product equals the capitalised cost that produced it. Measured returns are close to that benchmark: an internal rate of return of 7.0\% in 2025, 2.9\% excluding GLP-1 drugs~\citep{deloitte_2026}. We set $V_\Pi\approx\usd{2.56}$\,bn, with a lower bound of half that value. At a 10.5\% discount rate over 12.5 years, this is an operating-profit flow of about \usd{0.37}\,bn per year per product. With $s=0.1$, the expected present value of operating profit per candidate is \usd{256}\,m; the laboratory's share at $\alpha_\pi=0.25$ is \usd{64}\,m, and at the ceiling of one half, \usd{128}\,m.

\subsection{The token side: the value-cap law and its path}
\label{sec:valuecapcal}

\paragraph{Decomposition, not validation.} GDPval reports, for the gold subset, an expert cost of $H=\usd{361}$ per task, a review cost of $R=\usd{86}$, and for each model its win rate $w$ and the cost improvement of a one-attempt-with-review workflow~\citep{gdpval}. The cost improvement GDPval reports is itself computed as $H/[M+R+(1-w)H]$, so Equation~\eqref{eq:valuecap} is the same accounting applied to the same data, and Table~\ref{tab:valuecapfit} is a consistency check, not a validation. What the decomposition adds is a reading of the token side that the raw improvements do not give: the value cap equals the win rate minus a review burden of 24\% of the task, so it rises one-for-one with capability and is bounded at 76\% on this cost structure. The review burden is itself a parameter: if review becomes cheaper as models improve, the bound rises towards one; if catastrophic-error costs, which GDPval excludes, are added, it falls.

\begin{table}[ht]
\centering
\small
\caption{The value-cap decomposition applied to GDPval (one attempt with expert review)~\citep{gdpval}. The two cost-improvement columns use the same formula and differ only by rounding.}
\label{tab:valuecapfit}
\begin{tabular}{lcccc}
\toprule
\textbf{Model} & \textbf{Win rate $w$} & \textbf{Cost improvement, Eq.~\eqref{eq:valuecap}} & \textbf{As reported} & $\bar\kappa_F(w)$ \\
\midrule
GPT-4o & 12.5\% & 0.897 & 0.90 & 0 \\
o4-mini & 29.1\% & 1.053 & 1.06 & 5.1\% \\
o3 & 35.2\% & 1.126 & 1.13 & 11.2\% \\
GPT-5 & 39.0\% & 1.176 & 1.18 & 15.0\% \\
\midrule
Limit ($w\to1$) & 100\% & 4.16 & --- & 76\% \\
\bottomrule
\end{tabular}
\end{table}

\paragraph{Regimes.} The win rate rose from 12.5\% (GPT-4o) to 39\% (GPT-5) in about fifteen months. We do not extrapolate a date from this; we report results as a function of $w$ (Figure~\ref{fig:valuecap}) and in two regimes:
\begin{itemize}[nosep]
  \item \emph{current regime}: $\bar\kappa_F=0.153$, the 2025 measurement at $w=0.39$;
  \item \emph{mature regime}: $\bar\kappa_F=0.76$, the limit at $w=1$.
\end{itemize}
An independent market bound, the ratio of the leading closed model's cost per task to the best open model's ($\varphi=46$, giving $\varphi\kappa_0=9.7\%$)~\citep{artificialanalysis_2026}, is the lower end of the current range. OpenAI's own ``outcome-based pricing''~\citep{friar_blog} is evidence that the laboratories intend to price at the value cap as it rises. The same statement is therefore evidence for the token side as much as for the IP line.

\paragraph{Margins and markups.} Token revenue is not profit. OpenAI's adjusted gross margins of 33--40\%~\citep{biggo_margins} and estimates above 80\% for Anthropic's API~\citep{tokenpost_anthropic_margin} bound $g_F$. For the commodity markup $\mu_c=g_c/(1-g_c)$, cloud computing is the reference: AWS and Google Cloud earn operating margins of 39\% and 35.6\%~\citep{amazon_q2_2026,alphabet_q2_2026}, so $\mu_c\approx0.54$--$0.64$.

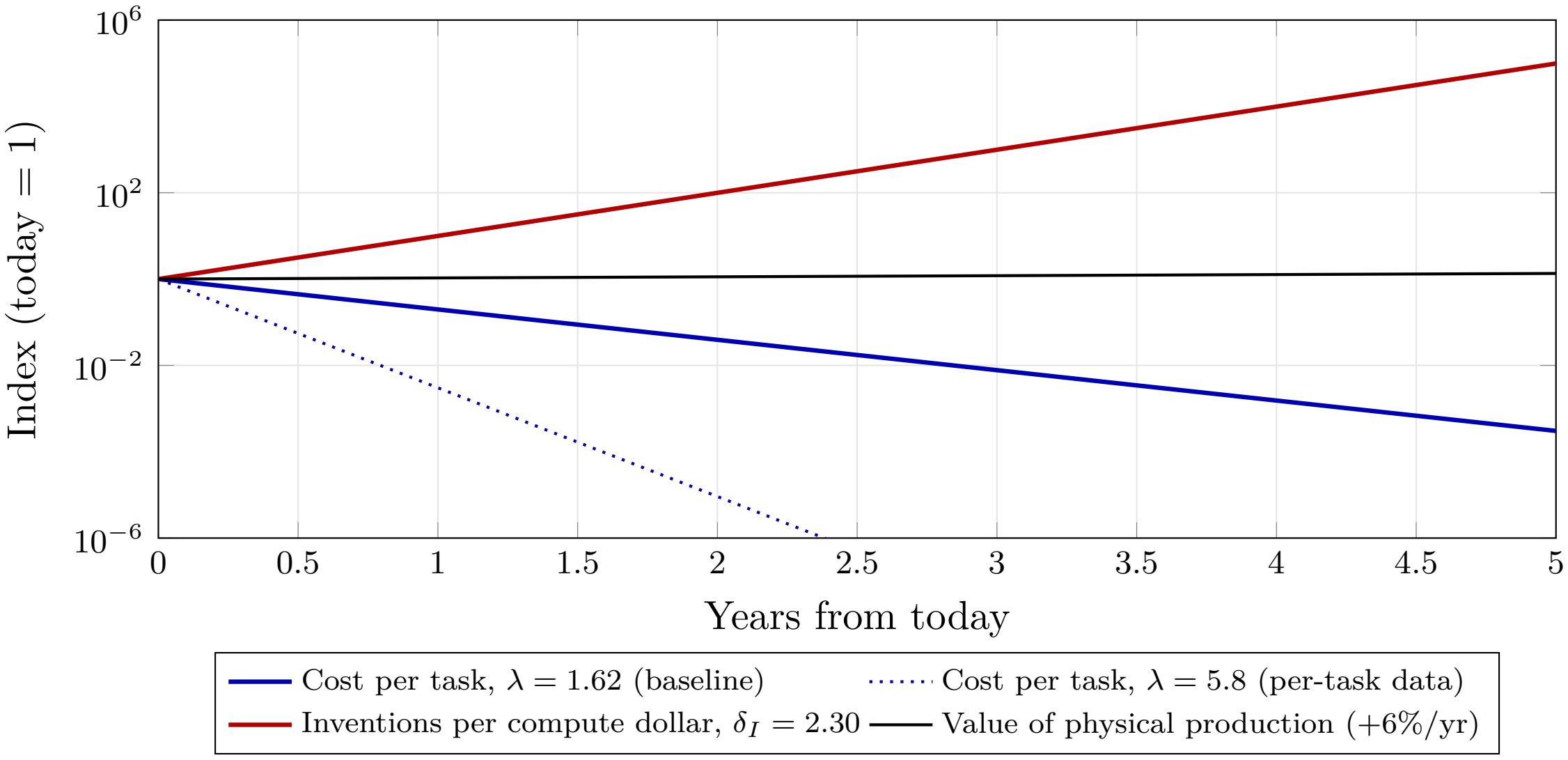
\begin{figure}[ht]
\centering
\begin{tikzpicture}
\begin{semilogyaxis}[
  width=0.9\textwidth, height=6.5cm,
  xlabel={Years from today}, ylabel={Index (today $=1$)},
  xmin=0, xmax=5, ymin=1e-6, ymax=1e6,
  legend cell align=left, legend columns=2,
  legend style={font=\scriptsize, at={(0.5,-0.22)}, anchor=north},
  tick label style={font=\footnotesize}, grid=major, grid style={gray!20}]
\addplot[very thick, blue!70!black, domain=0:5, samples=60]{exp(-1.62*x)};
\addlegendentry{Cost per task, $\lambda=1.62$ (baseline)}
\addplot[thick, dotted, blue!70!black, domain=0:5, samples=60]{exp(-5.8*x)};
\addlegendentry{Cost per task, $\lambda=5.8$ (per-task data)}
\addplot[very thick, red!70!black, domain=0:5, samples=60]{exp(2.30*x)};
\addlegendentry{Inventions per compute dollar, $\delta_I=2.30$}
\addplot[thick, black, domain=0:5, samples=20]{exp(0.06*x)};
\addlegendentry{Value of physical production ($+6\%$/yr)}
\end{semilogyaxis}
\end{tikzpicture}
\caption{The deflation paradox. The fall in the cost of computation shrinks commodity token revenue per task (blue) and multiplies inventions per compute dollar (red). Physical production does not deflate (black). The same deflation also lowers the cost of designing around a patent (Proposition~\ref{prop:appropriability}).}
\label{fig:paradox}
\end{figure}

\paragraph{Deflation.} Table~\ref{tab:deflation} gathers the measurements of $\lambda$ and $\delta_I$; Figure~\ref{fig:paradox} shows the two indices they drive.

\begin{table}[ht]
\centering
\small
\caption{Measurements of AI cost deflation.}
\label{tab:deflation}
\begin{tabularx}{\textwidth}{L l l l}
\toprule
\textbf{Measurement} & \textbf{Change} & \textbf{Rate (/yr)} & \textbf{Source} \\
\midrule
Token price, constant capability & $10\times$ per year & 2.30 & \citep{a16z_llmflation} \\
Token price, constant capability, by threshold & $9\times$--$900\times$ per year & 2.2--6.8 & \citep{epoch_price_trends} \\
Tokens per request (OpenRouter, 2024--2025) & $\approx3.9\times$ in two years & $+0.68$ & \citep{openrouter_state_2025} \\
Cost per task, constant capability (derived) & halves in $\approx$5 months & 1.62 & --- \\
Cost of a benchmark result, Dec.\ 2024 $\to$ Sep.\ 2026 & \usd{500{,}000} $\to$ \usd{20} & 5.8 & \citep{mr_navier} \\
\bottomrule
\end{tabularx}
\end{table}

\subsection{The patent side: contracts, appropriability and apportionment}
\label{sec:apportionment}

\paragraph{The profit share.} We do not assume one half. We calibrate $\alpha_\pi$ from observed AI-discovery contracts converted to a profit base (Table~\ref{tab:royaltyconv}): royalties of 7\% to ``low double digits'' at operating margins of 20--40\% correspond to profit shares of about 18--50\%, with a median around 25\%. Proposition~\ref{prop:half} interprets this as a net outside-option advantage of partners of about $\omega-\lambda_L\approx0.5$, consistent with several competing frontier laboratories and with the open-weight lag. The baseline is $\alpha_\pi=0.25$ and one half is the upper end of the range.

\paragraph{Appropriability.} In pharmaceuticals the physical entry cost of a design-around is the cost of the entrant's own trials and approval, of the order of \usd{1}--\usd{1.5}\,bn, against class profit of the order of $V_\Pi$: $e\approx0.4$--$0.6$. With today's discovery costs, Proposition~\ref{prop:appropriability} gives $A\approx0.6$--$0.8$; as $c_I\to0$, $A\to e$. We use $A=0.6$ with a range of 0.3--1.0 that spans materials and chips, where $e$ is lower, and biologics, where it is close to one.

\paragraph{Apportionment and the patentable base.} Not all value added of the target sectors is attributable to a co-invented patent, and not all of it is patentable.
\begin{itemize}[nosep]
  \item For a drug, the molecule patent carries the line: $\psi\approx1$.
  \item For a chip, a material or a manufactured good, value added rests on thousands of patents, on the plant, the brand and the distribution. U.S.\ courts reject the attribution of a product's whole value to one patent and require apportionment to the smallest salable unit~\citep{laserdynamics}. We use $\psi=0.15$ for manufacturing outside pharmaceuticals, with a range of 0.1--0.3.
  \item Financial methods and business methods are largely not patentable in the United States~\citep{alice_2014,bilski_2010}, and mathematical methods are excluded in Europe~\citep{epc_52}. Finance leaves the patentable base. It can support outcome-based contracts on co-designed models, which are not Patent-as-a-Service.
\end{itemize}
The resulting \emph{operating-profit pool} of patentable, apportioned production is: pharmaceutical operating profit of \usd{0.43}--\usd{0.52}\,tn (revenue of \usd{1.74}\,tn~\citep{iqvia_2025} at 25--30\% margins), plus a share $\psi$ of manufacturing value added at $\pi_{V\!A}=0.4$. At $\psi=0.15$ the pool is about \usd{1.5}\,tn, of which the manufacturing part is \usd{1.06}\,tn. The pool therefore depends mostly on $\psi$, which is an assumption, and Section~\ref{sec:routes} reports the IP line over a grid of $\psi$ and penetration rather than at a point. This pool, and not the value added of Table~\ref{tab:tam}, which sizes the laboratories' stated market, is the base of the IP line.

\subsection{The Rent Ratio in two regimes}

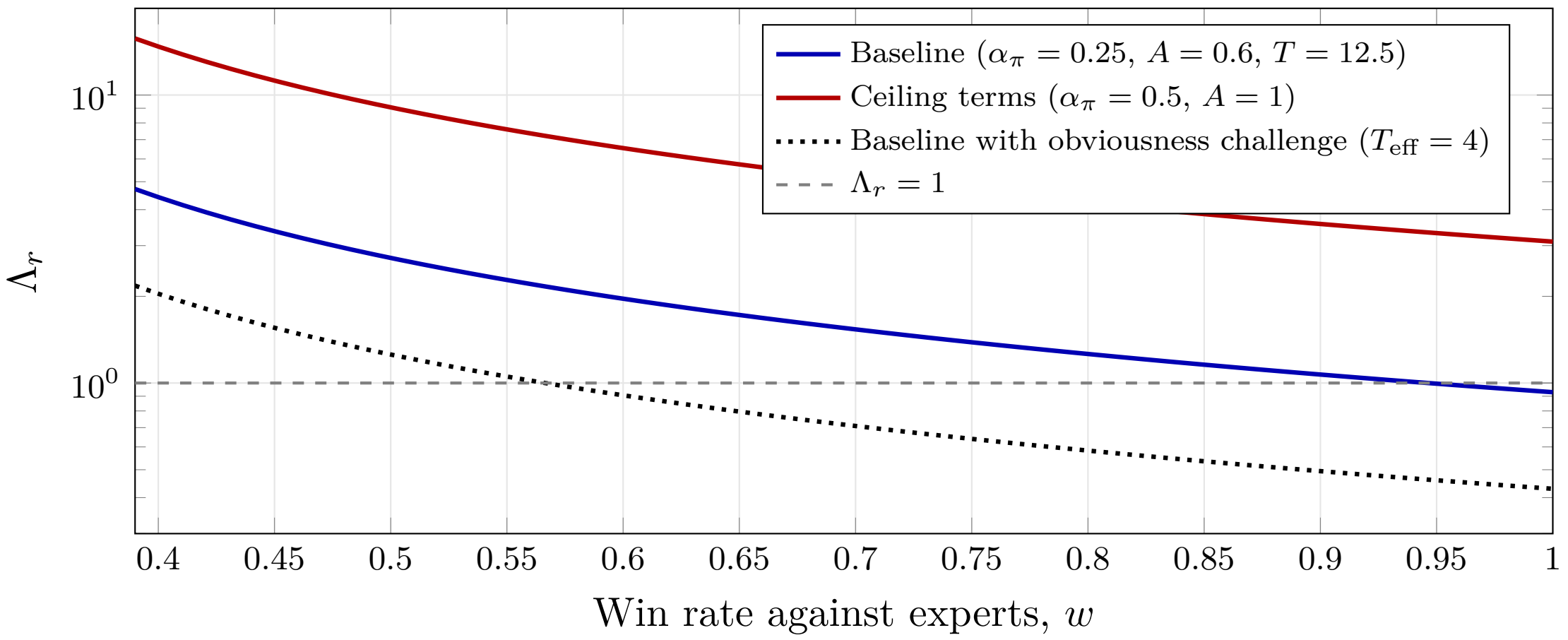
\begin{figure}[ht]
\centering
\begin{tikzpicture}
\begin{semilogyaxis}[
  width=0.9\textwidth, height=6.5cm,
  xlabel={Win rate against experts, $w$}, ylabel={$\Lambda_r$},
  xmin=0.39, xmax=1, ymin=0.3, ymax=20,
  legend pos=north east, legend cell align=left, legend style={font=\scriptsize},
  tick label style={font=\footnotesize}, grid=major, grid style={gray!20}]
\addplot[very thick, blue!70!black, domain=0.39:1, samples=60]{0.25*0.4*0.6*0.75*exp(-0.7)*(1-exp(-1.25))/((x-0.2403)*0.4*(1-exp(-0.1*7/12)))};
\addlegendentry{Baseline ($\alpha_\pi=0.25$, $A=0.6$, $T=12.5$)}
\addplot[very thick, red!70!black, domain=0.39:1, samples=60]{0.5*0.4*1.0*0.75*exp(-0.7)*(1-exp(-1.25))/((x-0.2403)*0.4*(1-exp(-0.1*7/12)))};
\addlegendentry{Ceiling terms ($\alpha_\pi=0.5$, $A=1$)}
\addplot[very thick, dotted, black, domain=0.39:1, samples=60]{0.25*0.4*0.6*0.75*exp(-0.7)*(1-exp(-0.4))/((x-0.2403)*0.4*(1-exp(-0.1*7/12)))};
\addlegendentry{Baseline with obviousness challenge ($T_{\text{eff}}=4$)}
\addplot[thick, dashed, gray, domain=0.39:1, samples=2]{1};
\addlegendentry{$\Lambda_r=1$}
\end{semilogyaxis}
\end{tikzpicture}
\caption{Rent Ratio as a function of the win rate, with $\bar\kappa_F(w)=w-0.24$ (Proposition~\ref{prop:valuecap}) and other parameters at baseline. The left edge is the 2025 measurement ($w=0.39$); the right edge is the mature regime.}
\label{fig:valuecap}
\end{figure}

\paragraph{Baseline.} In the current regime ($\bar\kappa_F=0.153$) the Rent Ratio is $\Lambda_r=4.6$. In the mature regime ($\bar\kappa_F=0.76$) it is $0.93$. Table~\ref{tab:regimes} shows the two regimes under alternative patent-side configurations. Figure~\ref{fig:valuecap} traces the ratio as a function of the win rate between the two.

\begin{table}[ht]
\centering
\small
\caption{Rent Ratio $\Lambda_r$ in the current and mature regimes.}
\label{tab:regimes}
\begin{tabular}{lcc}
\toprule
\textbf{Patent-side configuration} & \textbf{Current} ($\bar\kappa_F=0.153$) & \textbf{Mature} ($\bar\kappa_F=0.76$) \\
\midrule
Baseline ($\alpha_\pi=0.25$, $A=0.6$, $D=7$) & 4.6 & 0.93 \\
Bilateral essentiality ($\alpha_\pi=0.5$) & 9.2 & 1.85 \\
High physical entry cost ($A=1$) & 7.7 & 1.54 \\
Short development lag ($D=2$: chips, materials) & 7.6 & 1.53 \\
$\alpha_\pi=0.5$ and $A=1$ & 15.3 & 3.09 \\
$\alpha_\pi=0.5$, $A=1$, $D=2$ & 25.3 & 5.09 \\
High token margin ($g_F=0.8$) & 2.3 & 0.46 \\
Pure contestability ($\alpha_\pi=0.05$) & 0.92 & 0.19 \\
\bottomrule
\end{tabular}
\end{table}

\paragraph{Thresholds.} At the current-regime baseline, $\alpha_\pi^\ast=5.4\%$, $D^\ast=22$ years and $L^\ast=3.0$ years. In the mature regime, $\alpha_\pi^\ast=27\%$, $D^\ast=6$ years and $L^\ast=6.5$ months, which is the observed lead: at baseline terms the mature regime sits on the frontier. With $g_F=0.8$ no development lag satisfies the condition.

\subsection{One-at-a-time sensitivity}

\begin{figure}[ht]
\centering
\begin{tikzpicture}
\begin{semilogxaxis}[
  width=0.62\textwidth, height=8.5cm,
  xlabel={$\Lambda_r$ (log scale)}, xmin=1, xmax=12, xtick={1,2,3,5,8,12}, xticklabels={1,2,3,5,8,12},
  ymin=0.3, ymax=10.7, ytick={1,...,10},
  yticklabels={{Exclusivity $T$: 8--20 y},{Lab cost share $\varepsilon_I$: 0.60--0.10},{Discount rate $r$: 15\%--6.8\%},{Development lag $D$: 12--1 y},{Token margin $g_F$: 0.80--0.33},{Profit/VA $\pi_{V\!A}$: 0.20--0.60},{Appropriability $A$: 0.30--1.00},{Open-weight lag $L$: 14--4 m},{Value cap $\bar\kappa_F$: 38.7\%--9.7\%},{Profit share $\alpha_\pi$: 0.10--0.50}},
  y tick label style={font=\scriptsize},
  tick label style={font=\footnotesize}, grid=major, grid style={gray!20}]
\draw[line width=7pt, blue!60] (axis cs:1.84,10) -- (axis cs:9.20,10);
\draw[line width=7pt, blue!60] (axis cs:1.82,9) -- (axis cs:7.25,9);
\draw[line width=7pt, blue!60] (axis cs:2.37,8) -- (axis cs:7.95,8);
\draw[line width=7pt, blue!60] (axis cs:2.30,7) -- (axis cs:7.66,7);
\draw[line width=7pt, blue!60] (axis cs:2.30,6) -- (axis cs:6.90,6);
\draw[line width=7pt, blue!60] (axis cs:2.30,5) -- (axis cs:5.57,5);
\draw[line width=7pt, blue!60] (axis cs:2.79,4) -- (axis cs:8.38,4);
\draw[line width=7pt, blue!60] (axis cs:2.60,3) -- (axis cs:6.73,3);
\draw[line width=7pt, blue!60] (axis cs:2.45,2) -- (axis cs:5.52,2);
\draw[line width=7pt, blue!60] (axis cs:3.55,1) -- (axis cs:5.57,1);
\draw[thick, dashed, red!70!black] (axis cs:4.6,0.3) -- (axis cs:4.6,10.7);
\end{semilogxaxis}
\end{tikzpicture}
\caption{One-at-a-time sensitivity of $\Lambda_r$ in the current regime. The dashed line is the baseline (4.6).}
\label{fig:tornado}
\end{figure}
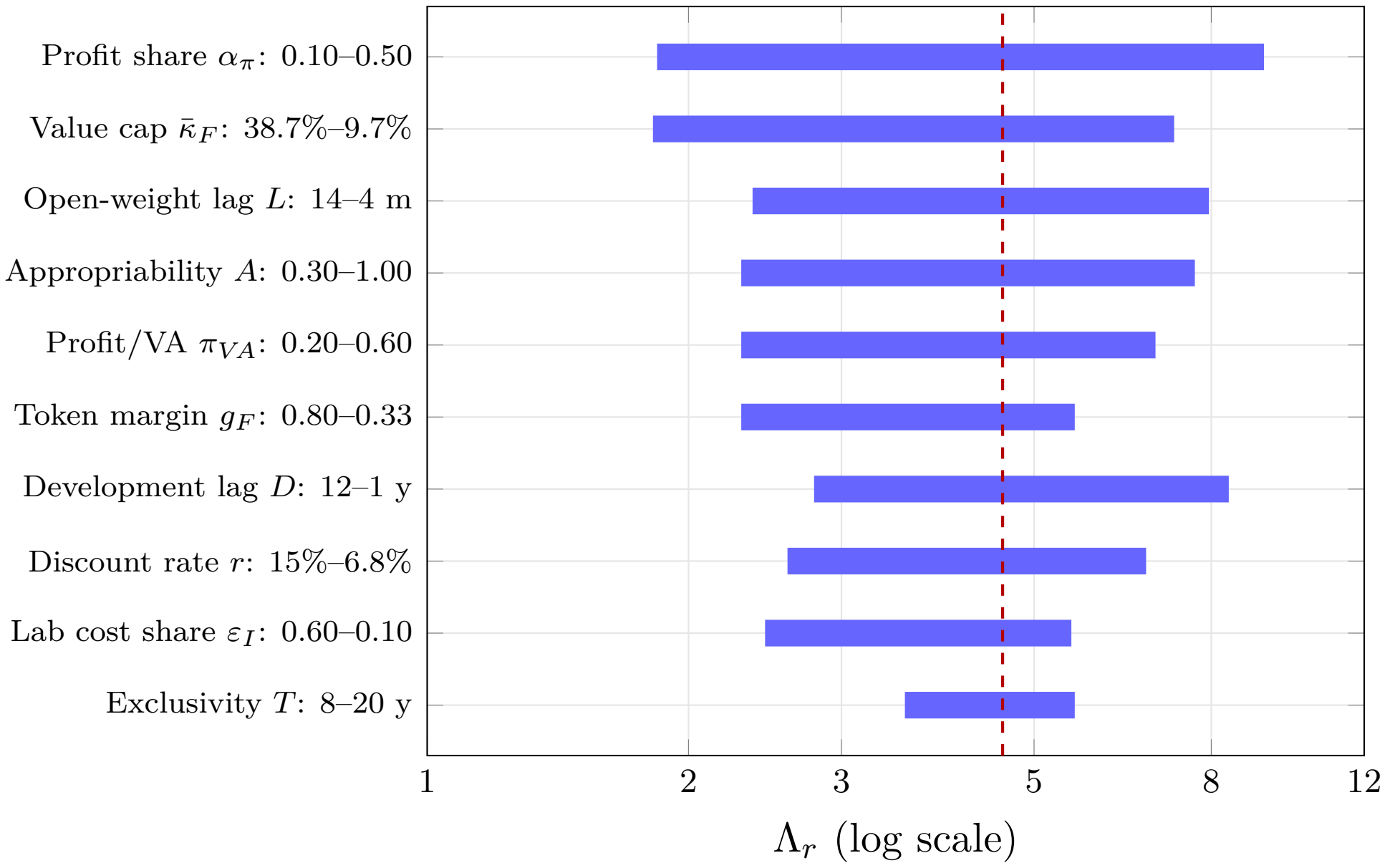

Figure~\ref{fig:tornado} moves each parameter across its range in the current regime. The value cap, the profit share and the appropriability factor have the largest influence. The adverse end of a single range brings $\Lambda_r$ to 1.8 at the lowest; none alone brings it below one.

\subsection{Domination frontiers}

\begin{figure}[ht]
\centering
\begin{tikzpicture}
\begin{axis}[
  width=0.9\textwidth, height=6.5cm,
  xlabel={Lead of closed models over open weights, $L$ (years)}, ylabel={Break-even profit share $\alpha_\pi^\ast$},
  xmin=0, xmax=4, ymin=0, ymax=1,
  legend cell align=left, legend columns=2, legend style={font=\scriptsize, at={(0.5,-0.2)}, anchor=north},
  tick label style={font=\footnotesize}, grid=major, grid style={gray!20}]
\addplot[very thick, blue!70!black, domain=0:4, samples=80]{0.153*0.4*(1-exp(-0.1*x))/(0.4*0.6*0.75*exp(-0.7)*(1-exp(-1.25)))};
\addlegendentry{Current regime, baseline}
\addplot[very thick, dashed, red!70!black, domain=0:4, samples=80]{0.76*0.4*(1-exp(-0.1*x))/(0.4*0.6*0.75*exp(-0.7)*(1-exp(-1.25)))};
\addlegendentry{Mature regime, baseline}
\addplot[very thick, dotted, red!70!black, domain=0:4, samples=80]{0.76*0.8*(1-exp(-0.1*x))/(0.4*0.6*0.75*exp(-0.7)*(1-exp(-1.25)))};
\addlegendentry{Mature regime, $g_F=0.8$}
\addplot[very thick, dashdotted, black, domain=0:4, samples=80]{0.76*0.4*(1-exp(-0.1*x))/(0.4*1.0*0.75*exp(-0.2)*(1-exp(-1.25)))};
\addlegendentry{Mature regime, $A=1$, $D=2$}
\addplot[thin, gray, domain=0:4, samples=2]{0.5};
\addlegendentry{$\alpha_\pi=0.5$ (ceiling)}
\addplot[thin, dashed, gray, domain=0:4, samples=2]{0.25};
\addlegendentry{$\alpha_\pi=0.25$ (observed band)}
\addplot[thin, gray!60, fill=gray!15, opacity=0.5] coordinates {(0.333,0) (0.583,0) (0.583,1) (0.333,1)} \closedcycle;
\addlegendentry{Observed lead (4--7 months)}
\end{axis}
\end{tikzpicture}
\caption{Domination frontiers $\alpha_\pi^\ast(L)$ (Proposition~\ref{prop:frontiers}), $r=10\%$, $T=12.5$. The sufficient condition $\Lambda_r>1$ holds above each curve.}
\label{fig:alphastar}
\end{figure}
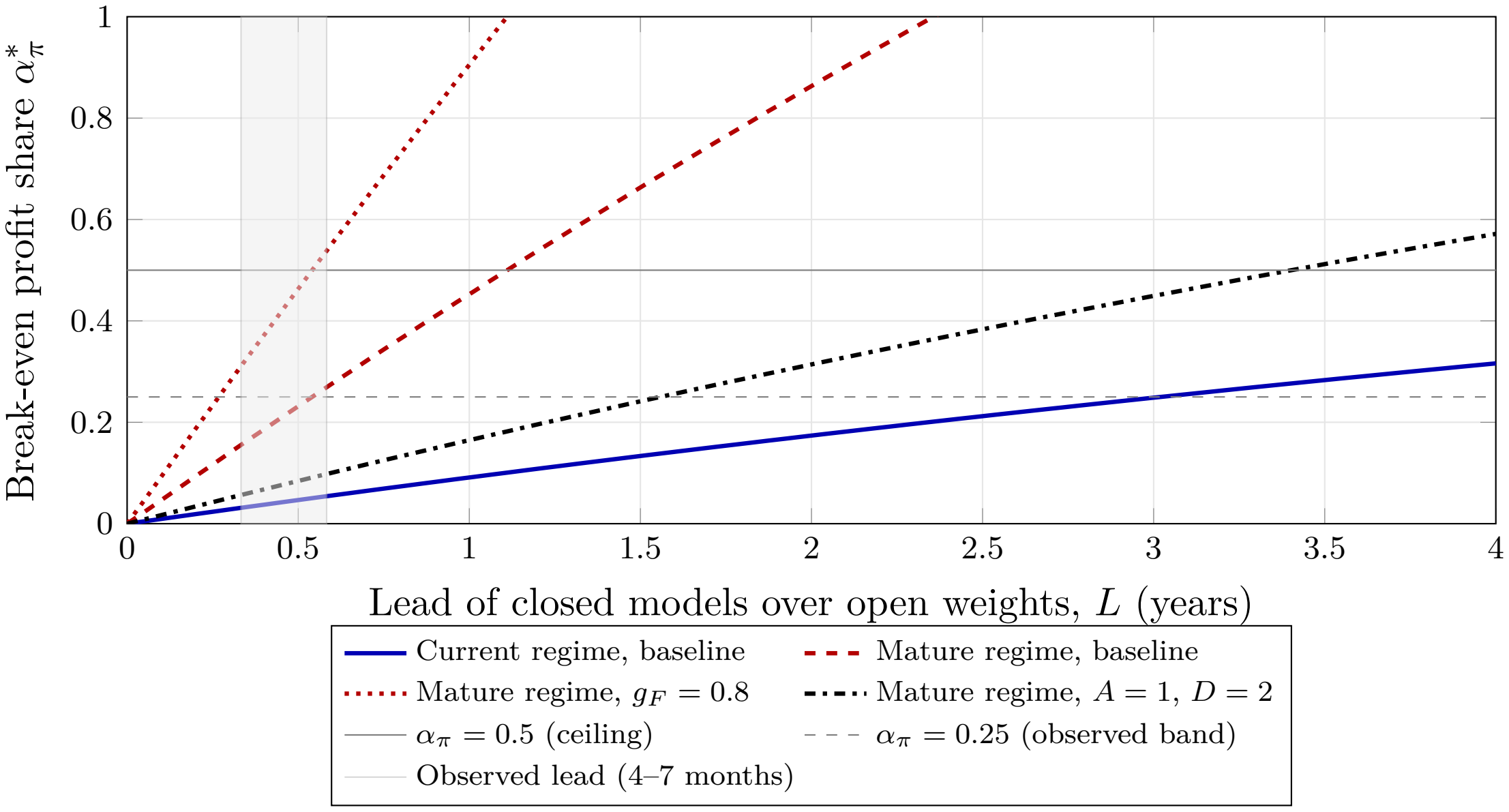

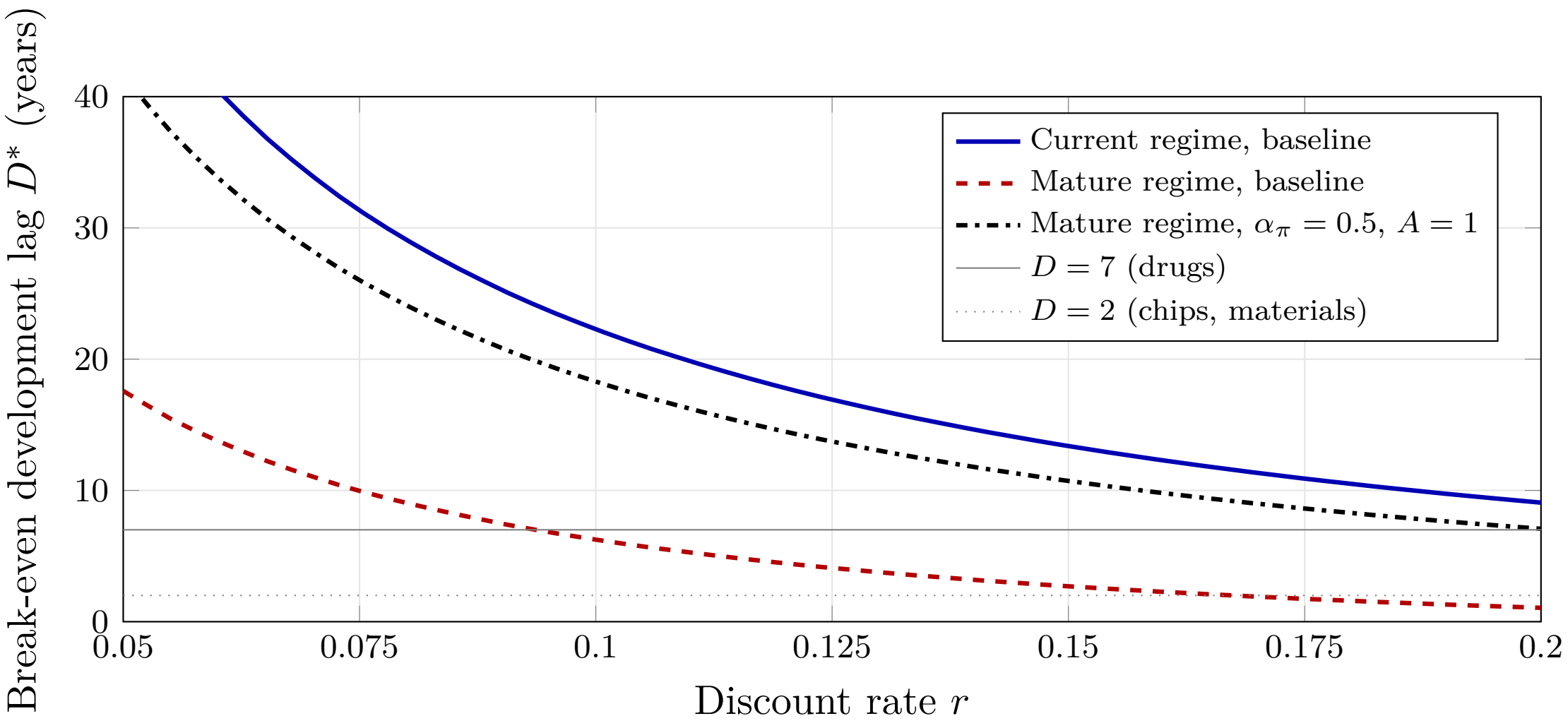
\begin{figure}[ht]
\centering
\begin{tikzpicture}
\begin{axis}[
  width=0.9\textwidth, height=6.5cm,
  xlabel={Discount rate $r$}, ylabel={Break-even development lag $D^\ast$ (years)},
  xmin=0.05, xmax=0.2, ymin=0, ymax=40, xtick={0.05,0.075,0.1,0.125,0.15,0.175,0.2}, xticklabel style={/pgf/number format/fixed, /pgf/number format/precision=3},
  legend pos=north east, legend cell align=left, legend style={font=\scriptsize},
  tick label style={font=\footnotesize}, grid=major, grid style={gray!20},
  restrict y to domain=-10:200]
\addplot[very thick, blue!70!black, domain=0.05:0.2, samples=60]{ln(0.25*0.4*0.6*0.75*(1-exp(-x*12.5))/(0.153*0.4*(1-exp(-x*7/12))))/x};
\addlegendentry{Current regime, baseline}
\addplot[very thick, dashed, red!70!black, domain=0.05:0.2, samples=60]{ln(0.25*0.4*0.6*0.75*(1-exp(-x*12.5))/(0.76*0.4*(1-exp(-x*7/12))))/x};
\addlegendentry{Mature regime, baseline}
\addplot[very thick, dashdotted, black, domain=0.05:0.2, samples=60]{ln(0.5*0.4*1.0*0.75*(1-exp(-x*12.5))/(0.76*0.4*(1-exp(-x*7/12))))/x};
\addlegendentry{Mature regime, $\alpha_\pi=0.5$, $A=1$}
\addplot[thin, gray, domain=0.05:0.2, samples=2]{7};
\addlegendentry{$D=7$ (drugs)}
\addplot[thin, dotted, gray, domain=0.05:0.2, samples=2]{2};
\addlegendentry{$D=2$ (chips, materials)}
\end{axis}
\end{tikzpicture}
\caption{Development-lag frontier $D^\ast(r)$ (Proposition~\ref{prop:frontiers}), $L=7$ months, $T=12.5$. The sufficient condition holds for lags below each curve. In the mature regime with $g_F=0.8$ the frontier is negative at every rate and is not drawn.}
\label{fig:dstar}
\end{figure}

Figure~\ref{fig:alphastar} plots the profit-share frontier $\alpha_\pi^\ast(L)$ of Proposition~\ref{prop:frontiers}, and Figure~\ref{fig:dstar} the development-lag frontier $D^\ast(r)$. The sufficient condition holds above the first set of curves and below the second.
\begin{itemize}[nosep]
  \item In the current regime, a profit share above 5\% suffices at the observed lead, and the admissible development lag exceeds twenty years.
  \item In the mature regime, the required share at the observed lead is 27\%, above the observed royalty band; it exceeds one half beyond a lead of about 1.1 years. The admissible lag falls to about six years: chips and materials remain inside the region, drugs with $D=7$ fall just outside it at baseline terms.
  \item In the mature regime with $g_F=0.8$, no share up to one half satisfies the condition at the observed lead, and no non-negative lag does.
\end{itemize}

\subsection{Monte Carlo analysis}

\paragraph{Design.} We draw the ten parameters of Equation~\eqref{eq:law} 200{,}000 times by inverse-transform sampling under three sets of priors (Table~\ref{tab:priors}): the current regime, the mature regime, and stress priors that extend every range into regions the evidence does not support. Bounds come from Table~\ref{tab:params}; shares and rates with narrow ranges are uniform; scale parameters spanning a factor of 3.5 or more are log-uniform. Parameters are drawn independently in the main runs, and Appendix~\ref{app:mc} relaxes independence with an adverse copula and justifies each choice. Seeds are fixed (20261014, 20261015, 20261016) and the script is distributed as \texttt{anc/calibration\_sensitivity.py}.

\begin{table}[ht]
\centering
\small
\caption{Priors (U = uniform, LU = log-uniform).}
\label{tab:priors}
\begin{tabular}{llll}
\toprule
\textbf{Parameter} & \textbf{Current regime} & \textbf{Mature regime} & \textbf{Stress} \\
\midrule
$\alpha_\pi$ & U[0.10, 0.50] & same & U[0.05, 0.50] \\
$\pi_{V\!A}$ & U[0.20, 0.60] & same & U[0.10, 0.60] \\
$A$ & U[0.30, 1.00] & same & U[0.10, 1.00] \\
$\varepsilon_I$ & LU[0.10, 0.60] & same & LU[0.10, 0.80] \\
$T$ (years) & U[8, 20] & same & U[2, 20] \\
$\bar\kappa_F$ & LU[0.097, 0.387] & LU[0.30, 0.76] & LU[0.097, 0.80] \\
$g_F$ & U[0.33, 0.80] & same & U[0.33, 0.80] \\
$L$ (years) & LU[0.33, 1.17] & same & LU[0.33, 5.0] \\
$r$ & U[0.068, 0.15] & same & U[0.05, 0.20] \\
$D$ (years) & U[1, 12] & same & U[1, 15] \\
\bottomrule
\end{tabular}
\end{table}

\begin{figure}[ht]
\centering
\begin{tikzpicture}
\begin{axis}[
  width=0.9\textwidth, height=6.5cm,
  xlabel={$\log_{10}\Lambda_r$}, ylabel={Share of draws},
  xmin=-3.5, xmax=2, ymin=0, ymax=0.25,
  legend pos=north west, legend cell align=left, legend style={font=\scriptsize},
  tick label style={font=\footnotesize}, grid=major, grid style={gray!20}]
\addplot[const plot, very thick, blue!70!black] coordinates {
(-1.5,0.0001) (-1.25,0.0006) (-1.0,0.0042) (-0.75,0.0173) (-0.5,0.0509) (-0.25,0.1121) (0,0.1807) (0.25,0.2217) (0.5,0.2015) (0.75,0.1316) (1.0,0.0590) (1.25,0.0172) (1.5,0.0028) (1.75,0.0002) (2.0,0.0002)};
\addlegendentry{Current regime ($P(\Lambda_r>1)=81.5\%$)}
\addplot[const plot, very thick, dashed, red!70!black] coordinates {
(-2.0,0) (-1.75,0.0001) (-1.5,0.0015) (-1.25,0.0077) (-1.0,0.0296) (-0.75,0.0786) (-0.5,0.1538) (-0.25,0.2191) (0,0.2264) (0.25,0.1690) (0.5,0.0827) (0.75,0.0266) (1.0,0.0044) (1.25,0.0003) (1.5,0.0003)};
\addlegendentry{Mature regime ($51.0\%$)}
\addplot[const plot, thick, dotted, black] coordinates {
(-3.5,0.0001) (-3.25,0.0004) (-3.0,0.0012) (-2.75,0.0031) (-2.5,0.0072) (-2.25,0.0156) (-2.0,0.0296) (-1.75,0.0505) (-1.5,0.0766) (-1.25,0.1037) (-1.0,0.1278) (-0.75,0.1369) (-0.5,0.1343) (-0.25,0.1144) (0,0.0875) (0.25,0.0570) (0.5,0.0324) (0.75,0.0143) (1.0,0.0056) (1.25,0.0015) (1.5,0.0002) (1.75,0.0002)};
\addlegendentry{Stress priors ($19.9\%$)}
\addplot[thick, black, dashed] coordinates {(0,0) (0,0.25)};
\addlegendentry{$\Lambda_r=1$}
\end{axis}
\end{tikzpicture}
\caption{Monte Carlo distribution of the Rent Ratio (200{,}000 independent draws per prior set, fixed seeds, bins of a quarter of a decade). The sufficient condition holds to the right of the dashed line.}
\label{fig:mc}
\end{figure}
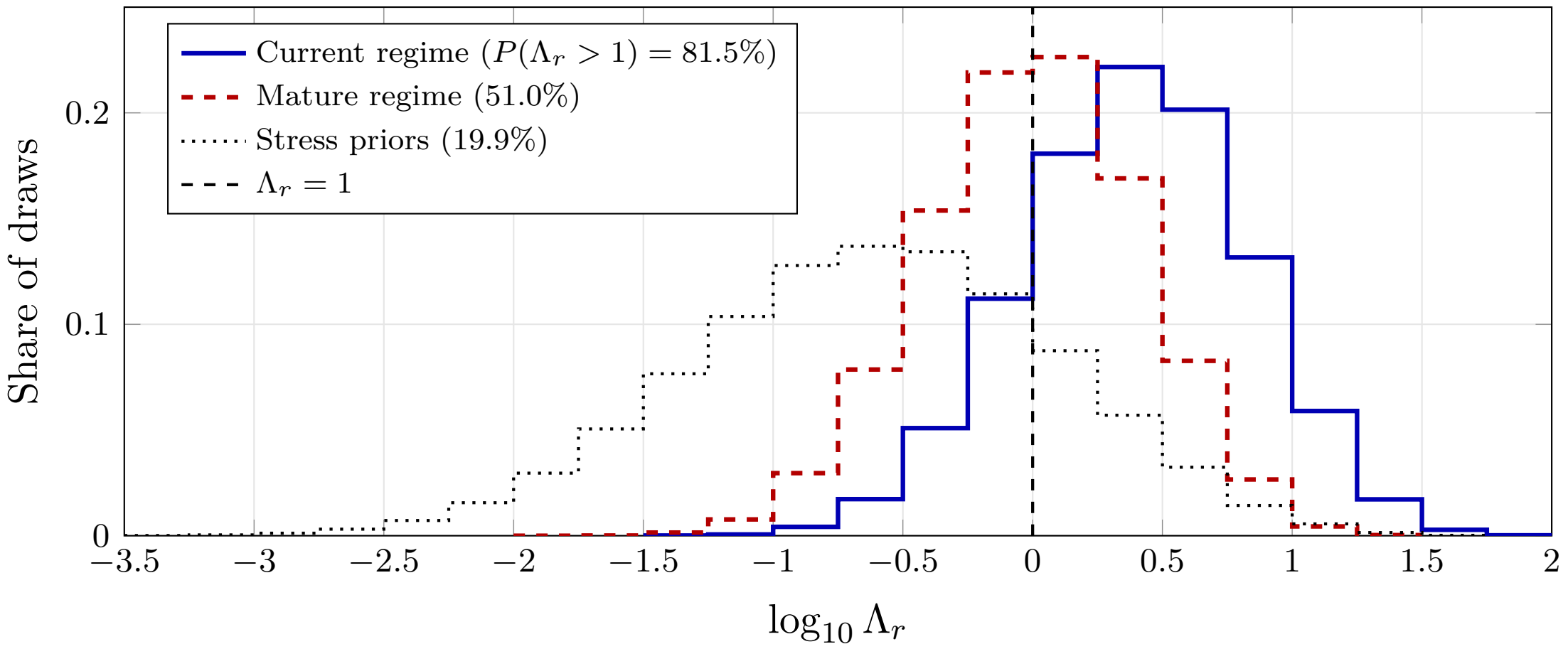

\paragraph{Results.} The sufficient condition $\Lambda_r>1$ holds in:
\begin{itemize}[nosep]
  \item 81.5\% of draws in the current regime (median 2.5; 5th--95th percentiles 0.46--12.4);
  \item 51.0\% of draws in the mature regime (median 1.02; 0.20--4.7);
  \item 19.9\% of draws under the stress priors (median 0.25).
\end{itemize}
Against token strategies attaining at most half their bound ($\Lambda_r>\tfrac12$), the shares are 94.1\%, 76.6\% and 33.9\%. Figure~\ref{fig:mc} shows the three distributions. Under an adverse copula with correlation 0.5, the current-regime share falls to 65.4\% and the mature-regime share is 52.1\% (Appendix~\ref{app:mc}).

These shares measure the fraction of a parameter box, whose edges come from the evidence base, in which the sufficient condition holds. They are not probabilities over states of the world, and their decimals carry no information beyond sampling error. Their value lies in the comparison across boxes: about four fifths in the current regime, about half in the mature regime, about a fifth under stress, and a drop of about a sixth when parameters co-move adversely. The frontiers of Figures~\ref{fig:alphastar} and~\ref{fig:dstar} carry the same information without the appearance of precision.

\paragraph{Interpretation.} In the current regime, patents are more profitable than frontier tokens per dollar of value added over most of the plausible parameter space, but not over all of it. In the mature regime, the two are balanced: the median ratio is one. The intensity advantage of patents is a feature of the present, when the value cap is low. It persists in the mature regime only where the laboratory secures a share near one half, where physical entry costs protect the invention, or where development lags are short.

\subsection{Scenarios}

Table~\ref{tab:scenarios} lists named scenarios. The condition fails in the mature regime at baseline terms, under pure contestability of discovery, under a durable three-year frontier, and in every combination of the mature regime with a high token margin or with royalty-band shares. It survives the mature regime only with bilateral essentiality and full appropriability. The configurations where it fails are those in which a laboratory would rationally remain a seller of tokens and agents, with at most a small IP line.

\begin{table}[ht]
\centering
\small
\caption{Named scenarios (changes from the current-regime baseline). Values below one are in bold.}
\label{tab:scenarios}
\begin{tabularx}{\textwidth}{L r}
\toprule
\textbf{Scenario} & $\Lambda_r$ \\
\midrule
Baseline, current regime & 4.60 \\
Mature regime ($\bar\kappa_F=0.76$) & \textbf{0.93} \\
Bilateral essentiality ($\alpha_\pi=0.5$) & 9.20 \\
Pure contestability of discovery ($\alpha_\pi=0.05$) & \textbf{0.92} \\
High physical entry cost ($A=1$) & 7.66 \\
Low physical entry cost ($A=0.2$) & 1.53 \\
Durable frontier ($L=3$ years) & 1.01 \\
Short lag ($D=2$: chips, materials) & 7.58 \\
Long lag ($D=12$) & 2.79 \\
High token margin ($g_F=0.8$) & 2.30 \\
Mature regime and $g_F=0.8$ & \textbf{0.46} \\
Mature regime, $\alpha_\pi=0.5$, $A=1$ & 3.09 \\
Mature regime, $\alpha_\pi=0.5$, $A=1$, $D=2$ & 5.09 \\
Mature regime and $\alpha_\pi=0.05$ & \textbf{0.19} \\
Obviousness challenge: $T_{\text{eff}}=4$ ($v\approx0.7$) & 2.13 \\
Mature regime and obviousness challenge & \textbf{0.43} \\
All adverse ends of the calibrated ranges & \textbf{0.00} \\
All favourable ends of the calibrated ranges & 261 \\
\bottomrule
\end{tabularx}
\end{table}

\subsection{Three routes to the investor requirement}
\label{sec:routes}

Proposition~\ref{prop:scale} turns the comparison from intensity to scale. Table~\ref{tab:routes} evaluates the three profit flows against $\Pi^\ast=\usd{0.27}$--\usd{0.50}\,tn.

\paragraph{Frontier tokens.} With a fixed task set, lifetime frontier profit is at most $\bar\kappa_Fg_FLW$: \usd{1.1}\,tn in the current regime and \usd{5.3}--\usd{10.6}\,tn in the mature regime, depending on $g_F$. Spread over a ten-year transition, that is \usd{0.11}\,tn per year now and \usd{0.53}--\usd{1.06}\,tn per year at maturity. With task creation at $g_W=3\%$, a steady-state frontier flow of about \usd{0.16}\,tn per year persists in the mature regime (Proposition~\ref{prop:taskcreation}).

\paragraph{Utility.} At cloud-computing margins of 35--39\% on a commodity compute base of \usd{300}--\usd{500}\,bn, the utility route yields \usd{105}--\usd{195}\,bn per year (Proposition~\ref{prop:utility}). Who earns it depends on who owns the compute. The laboratories' commitments are long leases: OpenAI's own plan spends \usd{856}\,bn on compute against \usd{840}\,bn of revenue over 2026--2030, a margin over compute of $-2\%$~\citep{gvwire_openai_278b,reuters_openai_600b}. On current contracts the laboratories are tenants of the utility; the markup accrues to Nvidia, whose gross margin is 75\%~\citep{nvidia_cfo_q2fy27}, and to the cloud providers. Capturing the utility margin requires owning capacity, which the \usd{1.9}\,tn of commitments begin to do. This is the revealed preference of the laboratories: their commitments are consistent with a belief in a high value cap and a large commodity base, the mature regime in which patents do not dominate per dollar.

\paragraph{IP line.} The IP line depends on two quantities that are not measured: the apportionment factor $\psi$ and the penetration $p$. Table~\ref{tab:ipgrid} reports it over a grid of both rather than at a point. At $\psi=0.15$ (a pool of \usd{1.5}\,tn) and $p=0.1$, the laboratory earns \usd{17}\,bn per year at baseline terms ($\alpha_\pi=0.25$, $A=0.6$) and \usd{57}\,bn at the ceiling ($\alpha_\pi=0.5$, $A=1$). The requirement $\Pi^\ast$ is reached only in the upper right of the grid: high apportionment and high penetration at ceiling terms. In the near term, with penetration of a few per cent to a tenth, the IP line contributes a tenth to a fifth of the requirement. In the long run, with penetration of a third or more, it can contribute most of it at ceiling terms.

\begin{table}[ht]
\centering
\small
\caption{Laboratory IP-line profit (US\$ bn per year) by apportionment factor $\psi$ and penetration $p$: baseline terms / ceiling terms. Pool $=0.47+0.4\times17.6\,\psi$ tn.}
\label{tab:ipgrid}
\begin{tabular}{lccccc}
\toprule
$\psi$ (pool, tn) & $p=0.05$ & $p=0.10$ & $p=0.30$ & $p=0.50$ & $p=1.00$ \\
\midrule
0.05 (0.82) & 5 / 15 & 9 / 31 & 28 / 92 & 46 / 154 & 92 / 308 \\
0.10 (1.17) & 7 / 22 & 13 / 44 & 40 / 132 & 66 / 220 & 132 / 440 \\
0.15 (1.53), baseline & 9 / 29 & 17 / 57 & 52 / 172 & 86 / 286 & 172 / 572 \\
0.20 (1.88) & 11 / 35 & 21 / 70 & 63 / 211 & 106 / 352 & 211 / 704 \\
0.30 (2.58) & 15 / 48 & 29 / 97 & 87 / 290 & 145 / 484 & 290 / 968 \\
0.50 (3.99) & 22 / 75 & 45 / 150 & 135 / 449 & 224 / 748 & 449 / 1{,}496 \\
\midrule
\multicolumn{6}{l}{Investor requirement $\Pi^\ast$: 270--500} \\
\bottomrule
\end{tabular}
\par\smallskip\footnotesize Baseline terms: $\alpha_\pi=0.25$, $A=0.6$, $\varepsilon_I=0.25$. Ceiling: $\alpha_\pi=0.5$, $A=1$. The pharmaceutical component (0.47\,tn) is included in every row.
\end{table}

\begin{table}[ht]
\centering
\small
\caption{Annual profit by route (US\$ bn per year) against the investor requirement.}
\label{tab:routes}
\begin{tabularx}{\textwidth}{L r r}
\toprule
\textbf{Route and configuration} & \textbf{Current regime} & \textbf{Mature regime} \\
\midrule
Frontier tokens, lifetime bound averaged over 10 years ($g_F=0.4$) & 107 & 532 \\
Frontier tokens, same with $g_F=0.8$ & 214 & 1{,}064 \\
Frontier tokens, steady-state flow from task creation ($g_W=3\%$) & 31 & 157 \\
Utility, 35--39\% margin on \usd{300}--\usd{500}\,bn of commodity compute (if the laboratory owns it) & 105--195 & 105--195 \\
IP line, 10\% of the \usd{1.5}\,tn pool, baseline terms & 17 & 17 \\
IP line, 10\% of the pool, ceiling terms ($\alpha_\pi=0.5$, $A=1$) & 56 & 56 \\
IP line, 30\% of the pool, ceiling terms & 169 & 169 \\
\midrule
\textbf{Investor requirement} $\Pi^\ast$ & \multicolumn{2}{c}{\textbf{270--500}} \\
\bottomrule
\end{tabularx}
\end{table}

\paragraph{The benchmark of world IP receipts.} World receipts for the use of intellectual property were \usd{629}\,bn in 2025~\citep{worldbank_ip}. The IP-line revenues above, gross of the laboratory's costs, are \usd{22}--\usd{75}\,bn at 10\% penetration, or 3--12\% of world IP receipts for two or three laboratories. That is large but of the same order as the licensing income of a major pharmaceutical group. An IP line of several hundred billion dollars, which the earlier framing implied, would exceed the entire current world market for licences and is not supported by the apportioned base.

\paragraph{Conclusion on scale.} No single route meets $\Pi^\ast$ in the current regime. In the mature regime, frontier tokens and the utility route can approach it in cash if the laboratories own their compute; the IP line adds a tenth to a fifth at near-term penetration. The paper's near-term claim is therefore that an IP line \emph{adds} to tokens. It is the most profitable use of a dollar of value added in the current regime, and a complement whose size is set by bargaining power, physical entry costs and apportionment in the mature one. The long-run claim is different, and the next subsection states it.

\subsection{The terminal state}
\label{sec:terminalcal}

Proposition~\ref{prop:terminal} distinguishes cash from rent. The utility route, if the laboratories own their compute, yields \usd{105}--\usd{195}\,bn on commitments of about \usd{1.9}\,tn, a return of 5.5--10.3\% on the capital. That is at or below the cost of capital of 9--15\% that Section~\ref{sec:capital} documents for AI exposures. The utility route therefore pays for the compute; it does not create equity value above it. Frontier tokens in the mature regime yield a rent, but only on the band of new tasks: at $g_W=3\%$ and $L=7$ months, about \usd{160}\,bn per year at $g_F=0.4$ and \usd{320}\,bn at $g_F=0.8$, on the whole economy.

Patents are the remaining rent. The threshold of Equation~\eqref{eq:pstar}, the penetration of patentable production at which patent rents exceed frontier rents, is:
\begin{itemize}[nosep]
  \item 28\% at ceiling terms and $g_F=0.4$, 56\% at $g_F=0.8$;
  \item 94\% at baseline terms and $g_F=0.4$, and unreachable at $g_F=0.8$.
\end{itemize}
The long-run form of the thesis is therefore conditional on terms and on the share of patentable production that AI comes to co-invent. If the laboratories secure terms near the ceiling, which requires internal models durably ahead of rivals and open weights, patents become the dominant rent once AI co-invents about a quarter to a half of patentable production. If terms stay in the observed royalty band, patents remain a complement unless AI co-invents nearly all of it. In either case, equity value above the capital invested in compute rests, in the terminal state, on patents and on the thin frontier flow, not on the utility.

\subsection{Timing of cash}

The investor gap of Section~\ref{sec:gap} is also a liquidity problem: operating losses above \usd{100}\,m per day and a projected negative free cash flow of \usd{278}\,bn over 2026--2030. The IP line does not address it. A cohort of co-invented patents signed today yields nothing for $D$ years, seven in pharmaceuticals, and its expected value is then realised over $T$. It supports a valuation, as the present value of a pipeline, not near-term cash. Observed contracts partly solve this with upfront payments and milestones, which bring cash forward: Isomorphic's agreement with Lilly carried \usd{45}\,m upfront against \usd{1.7}\,bn of milestones, about 3\% of the total~\citep{isomorphic_lilly}. The bridge to the mature regime must therefore come from token revenue, from the utility route and from capital markets. This is consistent with the sequence documented in Section~\ref{sec:phases}: a Phase~I that generates revenue now, and a Phase~II whose cash arrives later.

\subsection{Returns on compute}

The token business returns 0.98 to 1.79 dollars of revenue per dollar of compute~\citep{gvwire_openai_278b,techcrunch_anthropic_profit}. With $\alpha_\pi=0.25$, $A=0.6$ and the corrected value of a discovery, the expected PaaS revenue per candidate is \usd{38}\,m, and $\rho_{\text{pat},0}$ lies between about 3{,}700 at \usd{10.5}\,k per candidate~\citep{anthropic_enzyme} and 0.4 at \usd{100}\,m per candidate. In the last case the ratio overtakes the token business after about seven months at $\delta_I=2.30$ (Proposition~\ref{prop:divergence}). The compute cost of a drug candidate remains the most uncertain input of the paper, because observed discovery runs are not drug candidates.

\subsection{Summary}

\begin{quote}
\emph{Conditional statement.} At constant capability, the cost of performing a task with AI halves every one and a half to nine months, while the share of a task's value that customers pay for AI execution rises with the win rate, from about 15\% today towards about 76\%. Per dollar of value added, supplying the patent behind physical production and taking a share of its operating profit yields more profit than any admissible token strategy whenever $\Lambda_r>1$. This holds in about four fifths of the calibrated parameter box in the current regime and about half in the mature regime. In total, near-term IP-line profit is bounded by an apportioned patentable profit pool of about \usd{1}--\usd{2.5}\,tn and contributes a tenth to a fifth of the investor requirement at near-term penetration: it adds to tokens and to the utility route. In the terminal state, the utility earns the cost of capital, the frontier rent shrinks to the band of new tasks, and patents are the residual durable rent; they become the dominant rent once AI co-invents about a quarter to a half of patentable production at ceiling terms.
\end{quote}

\section{A Two-Phase Trajectory}
\label{sec:phases}

Patent-as-a-Service does not appear fully formed. It follows two phases. The first is already industrialised. The second is visible in the laboratories' results, statements and hiring.

\subsection{Phase I: forward-deployed engineers}

The forward-deployed engineer (FDE) comes from Palantir. Its engineers call the role a ``Delta'', whose focus is ``one customer, many capabilities''~\citep{palantir_delta}. Between 2025 and 2026 both frontier laboratories adopted the model and scaled it.

\paragraph{OpenAI.}
\begin{itemize}[nosep]
  \item \emph{Consulting (mid-2025).} OpenAI began selling engagements priced at a minimum of \usd{10}\,m per client~\citep{decoder_openai_10m}.
  \item \emph{Frontier (February~2026).} The offering pairs ``OpenAI Forward Deployed Engineers (FDEs) with your teams''. It also gives customers ``a direct connection to OpenAI Research'', in ``a feedback loop, from your business problem to deployment to research and back''~\citep{openai_frontier}.
  \item \emph{The Deployment Company (May~2026).} OpenAI owns a majority of this vehicle, launched with more than \usd{4}\,bn to ``embed engineers specialized in frontier AI deployment \ldots\ into organizations working on complex problems''~\citep{openai_deployco}. It acquired Tomoro and its roughly 150 FDEs on day one~\citep{tnw_deployco}.
  \item \emph{Thrive Holdings.} OpenAI took an ownership stake in a holding company, in whose businesses it embeds ``research, product, and engineering teams''~\citep{openai_thrive}.
  \item \emph{Government.} OpenAI's classified-network agreement with the U.S.\ Department of Defense places ``cleared OpenAI personnel \ldots\ in the loop''~\citep{openai_dow}.
\end{itemize}

\paragraph{Anthropic.}
\begin{itemize}[nosep]
  \item \emph{Applied AI.} Anthropic planned to multiply its applied-AI team by five in 2025~\citep{reuters_anthropic_intl}.
  \item \emph{Embedded engineers.} Its engineers have worked inside Goldman Sachs teams since early 2026~\citep{ainews_goldman}.
  \item \emph{Services firm (May~2026).} Anthropic launched an enterprise AI services firm with Blackstone, Hellman \& Friedman and Goldman Sachs, presented as ``democratizing access to forward-deployed engineers''~\citep{anthropic_services}.
  \item \emph{Training (October~2026).} Anthropic committed \usd{100}\,m to train 10{,}000 such engineers by the end of 2027~\citep{anthropic_academy}.
\end{itemize}

\paragraph{The market.} Postings for forward-deployed engineers rose by more than 800\% in 2025~\citep{kdnuggets_fde}.

\paragraph{The function of Phase I.} Phase~I is usually read as a sales channel. Its function in Patent-as-a-Service is different. Embedded engineers give the laboratory access to four things it cannot obtain from outside:
\begin{itemize}[nosep]
  \item the partner's actual research problems;
  \item its proprietary data;
  \item its trust;
  \item a map of where an invention would be worth the most.
\end{itemize}
OpenAI's September~2026 posting for a life-sciences deployment lead describes the role as ``partnering with pharmaceutical companies \ldots\ to deploy next-generation AI capabilities across their drug discovery, development, and operations''~\citep{openai_jobs}. Phase~I places the laboratory inside the partner's R\&D. Phase~II turns that position into inventions.

\subsection{Phase II: patents on the fly}

\paragraph{Inventive capacity at industrial scale.} The frontier laboratories' most capable systems already produce new results faster than the institutions that used to produce them.
\begin{itemize}[nosep]
  \item \emph{Mathematical olympiad (July~2025).} An unreleased ``experimental reasoning model'' from OpenAI reached gold-medal level at the International Mathematical Olympiad~\citep{willison_imo}.
  \item \emph{Erd\H{o}s conjecture (May~2026).} An ``internal OpenAI model'' disproved Erd\H{o}s' 1946 unit-distance conjecture~\citep{humanprogress_unitdist}.
  \item \emph{Navier--Stokes (September~2026).} OpenAI reported that an internal model group ``arrived at the Navier--Stokes solution in 88 hours, using around 10,000 coordinating AI agents''~\citep{mr_navier}. Across all problems attempted, the agents ``sent 4.9 million messages and used about 300 billion output tokens''~\citep{willison_navier}. Three qualifications apply: the result concerns the forced version of the equations, not the unforced Millennium Prize problem, and OpenAI stated that it would not claim the prize~\citep{mr_navier}; a preprint disputes the correspondence between the formal and natural-language proofs~\citep{bastounis_2026}; and an attribution dispute with mathematicians whose earlier sessions may have entered training data remains unresolved~\citep{oecd_incident}. We cite the episode as evidence of the scale of compute the laboratories direct at single problems, not as an established theorem.
  \item \emph{Hundreds of manuscripts (October~2026).} OpenAI released 722 mathematical manuscripts produced by an internal model from about 4{,}000 problems~\citep{lds_722,github_openai_math}.
  \item \emph{Biology (September~2026).} Anthropic reported that ``roughly 950 agents using 210 million tokens'', searching for 21~hours, identified a new enzyme system with CRISPR-like repeats. Anthropic adds that ``for an expert scientist, this type of analysis can take weeks to months of work''~\citep{anthropic_enzyme}.
  \item \emph{Earlier systems.} Google's AI co-scientist reproduced in two days a hypothesis that a team at Imperial College London had needed about ten years of research to reach~\citep{telegraph_superbug}. A single run of the Kosmos system performed the equivalent of six months of a researcher's work~\citep{kosmos}.
  \item \emph{Autonomy.} The length of task that frontier models complete autonomously half of the time has risen from about one hour in early 2025 to at least sixteen hours in April~2026, doubling roughly every four months~\citep{metr_horizons}.
  \item \emph{Targets.} OpenAI states that it reached its goal of an ``automated research intern'' in September~2026~\citep{aiweekly_intern}. It targets ``a legitimate AI researcher'' by March~2028~\citep{techcrunch_researcher2028}.
\end{itemize}

\paragraph{The inventive engine is not for sale.} The systems that produce these results are not on the market.
\begin{itemize}[nosep]
  \item After the olympiad result, OpenAI said: ``We don't plan to release anything with this level of math capability for several months''~\citep{willison_imo}.
  \item Google gave its gold-level system to ``select mathematicians''. The version sold to subscribers reaches only bronze level~\citep{google_deepthink}.
  \item The Navier--Stokes model was described as ``significantly more capable than GPT-6 Astra'', OpenAI's best public model at the time~\citep{deepview_navier}.
  \item Running these models is expensive. An OpenAI researcher acknowledged: ``Yes, this result cost millions of dollars''~\citep{mr_navier}.
  \item OpenAI's Sébastien Bubeck described the method as ``pull together all of our compute and to put it all on that question'', and asked: ``What happens when we are able to spend that amount of compute on problems that really matter?''~\citep{deepview_navier}.
\end{itemize}
A system whose single run costs millions and can produce a result worth billions is poorly suited to retail sale by the token. Its output is most naturally monetised through the value of what it finds, which is what Patent-as-a-Service does.

\paragraph{The intention is stated.} These are signals of intent, not contracts. OpenAI's chief financial officer set out the commercial logic in January~2026~\citep{friar_blog}:
\begin{quote}
``As intelligence moves into scientific research, drug discovery, energy systems, and financial modeling, new economic models will emerge. Licensing, IP-based agreements, and outcome-based pricing will share in the value created. That is how the internet evolved. Intelligence will follow the same path.''
\end{quote}
The statement was followed by several others.
\begin{itemize}[nosep]
  \item \emph{The Information} reported that ``OpenAI plans to take a cut of customers' AI-aided discoveries''~\citep{newsquawk_cut}.
  \item OpenAI's chief executive said the company might back drug-discovery firms and ``get some royalty''. He added that ``the frontier of scientific discovery with AI will require so much capital that maybe we think of ourselves as an investor in some of those cases''~\citep{bgov_altman,outpost_altman}.
  \item OpenAI's head of science clarified that individual users would not be affected. He confirmed interest from ``large organizations in licensing or IP-based partnerships'', which would take the form of ``a bespoke agreement with a company''~\citep{weil_x}.
  \item In September~2026, OpenAI advertised for a deal lead to ``structure and negotiate complex partnerships, including revenue sharing, royalties, outcome-based pricing''~\citep{openai_jobs}.
  \item Anthropic advertised for life-sciences counsel experienced in ``complex IP allocation issues in multi-party research arrangements, including ownership of inventions and improvements''~\citep{anthropic_jobs}.
\end{itemize}

\paragraph{Design by the laboratory, manufacture by a partner.} The division of labour has appeared outside biology, though not yet the contract. OpenAI's in-house accelerator, the ``Jalapeño'' chip, was ``designed from end to end in nine months with help from the company's AI models'' and is manufactured by TSMC~\citep{yahoo_jalapeno,wiki_openai}. This is the ordinary fabless arrangement, in which the designer pays the foundry, not a profit share on a co-invented patent. It shows that the laboratories can design for industrial production and that development lags in chips are short; it does not show the IP line.

\subsection{Mathematics as the proving ground}

Mathematics is where the laboratories demonstrate inventive capacity in public, and it is not itself the product. The European Patent Convention excludes ``discoveries, scientific theories and mathematical methods'' from patentable inventions~\citep{epc_52}. Mathematical results show investors and partners that a laboratory's systems can produce knowledge no human has produced. The same statement cuts the other way: the ``outcome-based pricing'' that the chief financial officer announces is as much a plan to price tokens and agents at the value of the labour they replace as a plan for an IP line (Section~\ref{sec:valuecapcal}). The patents will be filed where inventive capacity is applied: molecules, materials, processes and designs. Appendix~\ref{sec:academia} documents the effect of this demonstration on academic mathematics.

\section{The Target Sectors}
\label{sec:sectors}

Patent-as-a-Service targets sectors with three properties: production is capital-intensive, invention is the bottleneck, and the value of an invention can be protected by patent. The third property restricts the base more than the first two. Table~\ref{tab:sectors} summarises where the laboratories already stand in each sector and which part of each sector the IP line can reach.

\begin{table}[ht]
\centering
\footnotesize
\caption{Frontier laboratories in the target sectors, 2024--2026, and the reach of the IP line.}
\label{tab:sectors}
\begin{tabularx}{\textwidth}{>{\raggedright\arraybackslash}p{2.6cm} >{\raggedright\arraybackslash}p{2.4cm} L >{\raggedright\arraybackslash}p{3.0cm}}
\toprule
\textbf{Sector} & \textbf{Size} & \textbf{Frontier-laboratory presence} & \textbf{Reach of the IP line} \\
\midrule
Pharmaceuticals & \usd{1.74}\,tn revenue (2024)~\citep{iqvia_2025} & Isomorphic Labs with Lilly, Novartis, J\&J; OpenAI with Novo Nordisk, Moderna, Amgen, Lilly; Anthropic's Claude Science and in-house drug-discovery programme & Full: the molecule patent carries the line ($\psi\approx1$); high physical entry cost ($e\approx0.4$--$0.6$) \\
Manufacturing, materials, chips & \usd{17.6}\,tn value added (2025)~\citep{worldbank_mva} & Jalapeño chip (OpenAI, TSMC); Foxconn; DeepMind with Boston Dynamics and Commonwealth Fusion; GNoME; Periodic Labs; Lila Sciences & Apportioned: one patent among many ($\psi\approx0.1$--$0.3$); entry costs vary \\
Defense & \usd{2.89}\,tn spending (2025)~\citep{sipri_2026} & Pentagon frontier-AI contracts (OpenAI, Anthropic, Google, xAI); OpenAI on classified networks; national laboratories; Genesis Mission & Through arms manufacturing (included above); state as customer and arbiter \\
Finance & value added, 5--9\% of world GDP~\citep{eurostat_finance,bea_finance} & Engineers embedded at Goldman Sachs; BBVA, JPMorgan, NBIM, AIG, Bridgewater deployments & Outside the IP line: financial methods largely not patentable~\citep{alice_2014,bilski_2010}; outcome-based contracts instead \\
\bottomrule
\end{tabularx}
\end{table}

\subsection{Pharmaceuticals}

Pharmaceuticals is the sector where the IP line is most advanced, where appropriability is highest, and where the stakes are clearest.
\begin{itemize}[nosep]
  \item \emph{The bottleneck.} Bringing a new medicine to market takes 10 to 15~years~\citep{phrma_rd} and about \usd{2.56}\,bn~\citep{dimasi_2016}.
  \item \emph{The labs' stated ambitions.} Anthropic's chief executive writes that AI could ``compress the progress that human biologists would have achieved over the next 50--100 years into 5--10 years''~\citep{amodei_mlg}. Google DeepMind's chief executive expects to cut drug design ``from years to maybe months or maybe even weeks''~\citep{cbs_hassabis}, and to build ``a system, a process, and all the technology to do maybe dozens of drugs each year''~\citep{fortune_hassabis}.
  \item \emph{Discovery is already faster.} Insilico Medicine took about 18~months from target discovery to preclinical candidate for rentosertib~\citep{natbiotech_insilico}. The drug entered Phase~III in July~2026~\citep{geneonline_rentosertib}. Discovery is compressed; trials and approval are not, which is why the development lag $D$ remains about seven years.
\end{itemize}

The division of labour this paper describes is already written into contracts. In Isomorphic Labs' 2026 collaboration with Johnson \& Johnson, ``Isomorphic Labs will be responsible for in silico predictions and design'', while Johnson \& Johnson ``will conduct experimental assays and assume responsibility for advancing programs through development''~\citep{goodwin_iso_jnj}. The chief executive of Lila Sciences states the same principle: ``We aren't going to bring molecules into clinical trials ourselves, or scale up new energy breakthroughs''~\citep{reuters_lila}. The terms of these contracts are royalties and milestones, not profit shares.

Both U.S.\ frontier laboratories have entered the sector directly. OpenAI launched GPT-Rosalind for life sciences with Amgen, Moderna and Thermo Fisher~\citep{heise_rosalind} and partnered with Novo Nordisk in April~2026~\citep{dowjones_novo}. Anthropic launched Claude for Life Sciences~\citep{anthropic_lifesciences} and Claude Science, which comes with an internal drug-discovery programme~\citep{pharmtech_claudescience}; its hiring states the goal of speeding up ``progress in drug development by an order of magnitude''~\citep{anthropic_jobs}.

\subsection{Manufacturing, materials and chips}

Manufacturing is the largest sector, at \usd{17.6}\,tn of value added~\citep{worldbank_mva}, but the IP line reaches only an apportioned part of it. A chip, a material or a machine embodies thousands of patents, a plant, a brand and a distribution network. U.S.\ courts require damages and, by extension, the value attributable to one patent to be apportioned to the smallest salable unit that practises it~\citep{laserdynamics}. We use an apportionment factor of 0.15, with a range of 0.1--0.3.

Materials discovery is the most direct route into the sector. Google DeepMind's GNoME proposed 2.2~million new crystal structures~\citep{deepmind_gnome}; an autonomous laboratory synthesised 41 new compounds out of 58 targets in 17~days~\citep{nature_alab}; Microsoft's discovery platform found a prototype coolant ``in about 200 hours''~\citep{microsoft_discovery}; Periodic Labs and Lila Sciences raised \usd{300}\,m and \usd{550}\,m~\citep{maginative_periodic,reuters_lila}.

Industrial partners already produce what the laboratories design:
\begin{itemize}[nosep]
  \item TSMC manufactures OpenAI's AI-designed Jalapeño chip~\citep{yahoo_jalapeno}, and Foxconn builds data-centre hardware co-designed with OpenAI~\citep{dck_foxconn};
  \item Google DeepMind supplies the models for Boston Dynamics' Atlas humanoid~\citep{techcrunch_bostondynamics}, and works with Commonwealth Fusion Systems, in which Google holds equity~\citep{axios_deepmind_cfs};
  \item Anthropic's hardware standard for laboratory and factory equipment launched with Genentech, Danaher, Universal Robots and Doosan Robotics~\citep{fortune_anthropic_mhs}.
\end{itemize}
These are design-and-manufacture relationships, the ordinary fabless model, not profit-sharing on co-invented patents. They show that the laboratories design for industrial partners; they do not yet show the IP line.

\subsection{Defense}

Defense enters the IP line through arms manufacturing, which is part of manufacturing value added, and is distinctive in that the state is both customer and arbiter. In July~2025 the Pentagon awarded frontier-AI agreements with ceilings of up to \usd{200}\,m each to OpenAI, Anthropic, Google and xAI~\citep{techrepublic_cdao}; OpenAI placed a model on the Venado supercomputer shared by three national laboratories~\citep{nbc_openai_natlabs}; Anthropic extended Claude to Lawrence Livermore~\citep{anthropic_llnl}; the Department of Energy signed 24 collaboration agreements under the Genesis Mission~\citep{doe_genesis_24}. The 2026 dispute between Anthropic and the Department of Defense, which ended in Anthropic's designation as a ``supply chain risk''~\citep{bgov_supplychain,tnw_appeal,capitalfm_bbc} and OpenAI's agreement for classified networks the same week~\citep{decoder_openai_pentagon}, shows that the state sets the terms. Appendix~\ref{sec:politics} documents the policy context.

\subsection{Finance: outside the IP line}

Finance is where Phase~I is deepest: Anthropic engineers are embedded with Goldman Sachs teams~\citep{ainews_goldman}; BBVA extended ChatGPT Enterprise to 120{,}000 employees~\citep{fstech_bbva}; JPMorgan's LLM Suite reaches about 250{,}000 staff~\citep{cefpro_jpm}; Norway's sovereign wealth fund reports productivity gains of about 20\%~\citep{anthropic_finserv}. But financial and business methods are largely not patentable in the United States~\citep{alice_2014,bilski_2010}, and mathematical methods are excluded in Europe~\citep{epc_52}. The value a laboratory can capture in finance is therefore not a patent rent. It is an outcome-based or revenue-sharing contract on co-designed models, of the kind OpenAI's chief financial officer lists under ``financial modeling''~\citep{friar_blog}. Such contracts belong to the token and utility routes of Proposition~\ref{prop:scale}, with the appropriability of a trade secret rather than a patent. Finance is accordingly removed from the base of the IP line.

\subsection{The apportioned patentable base}

Table~\ref{tab:sectordecomp} replaces the earlier decomposition on total value added with an apportioned pool of patentable operating profit, using Equation~\eqref{eq:paas}. The pool is about \usd{1.5}\,tn, with a range of \usd{1.0}--\usd{2.5}\,tn. At 10\% penetration, the laboratory's IP-line profit is \usd{17}\,bn at observed terms and \usd{56}\,bn at the ceiling. Development lags order the entry: chips and materials first, drugs last.

\begin{table}[ht]
\centering
\footnotesize
\caption{Apportioned pool of patentable operating profit and laboratory IP-line profit at 10\% penetration (US\$ bn per year).}
\label{tab:sectordecomp}
\begin{tabularx}{\textwidth}{L >{\raggedright\arraybackslash}p{1.9cm} >{\raggedright\arraybackslash}p{3.0cm} >{\raggedright\arraybackslash}p{1.9cm} >{\raggedright\arraybackslash}p{1.7cm}}
\toprule
\textbf{Sector} & \textbf{Base} & \textbf{Apportioned operating-profit pool} & \textbf{Lab profit, observed terms} & \textbf{Lab profit, ceiling} \\
\midrule
Pharmaceuticals ($\psi=1$, margin 25--30\%)~\citep{iqvia_2025} & 1{,}740 revenue & 430--520 & 5--6 & 16--20 \\
Other manufacturing ($\psi=0.15$, $\pi_{V\!A}=0.4$)~\citep{worldbank_mva} & 17{,}600 VA & 1{,}056 & 12 & 40 \\
\midrule
\textbf{Total} & & \textbf{$\approx$1{,}500} ($\psi\in[0.1,0.3]$: 1{,}000--2{,}500) & \textbf{$\approx$17} & \textbf{$\approx$56} \\
\midrule
\emph{Memo:} finance (not patentable) & 5{,}900--10{,}700 VA & --- & --- & --- \\
\emph{Memo:} world IP receipts~\citep{worldbank_ip} & 629 & & & \\
\bottomrule
\end{tabularx}
\par\smallskip\footnotesize Laboratory profit $=\alpha_\pi(1-\varepsilon_I)A\,p\,(\text{pool})$ with $p=0.1$; observed terms $\alpha_\pi=0.25$, $A=0.6$, $\varepsilon_I=0.25$; ceiling $\alpha_\pi=0.5$, $A=1$. Rows rounded; the total is computed on the pool.
\end{table}

\section{Implications}
\label{sec:implications}

Where the sufficient condition of Theorem~\ref{thm:rentratio} holds, and within the scale that Proposition~\ref{prop:scale} allows, several practices built for the token era need revising. This section draws the implications for four groups: investors, partner firms, patent and competition authorities, and the academic community.

\subsection{For investors: value the pipeline, not the run-rate}

Valuations of frontier laboratories are quoted as multiples of annualised token revenue. Proposition~\ref{prop:lifetime} implies that, for the existing stock of tasks, this metric measures a rent with a bounded lifetime integral: between about \usd{1}\,tn and \usd{11}\,tn of profit for all laboratories over all time, depending on the value cap and the margin, plus a thin permanent flow from new tasks. The episode of October~2026 shows how fragile the metric is: a restatement of OpenAI's run-rate from about \usd{70}\,bn to about \usd{50}\,bn moved the shares of its suppliers on the same day~\citep{cnbc_openai_oct8}. Run-rate metrics depend on accounting conventions (gross or net), on the month chosen, and on a price that falls tenfold per year at constant capability.

The model suggests metrics of a different kind:
\begin{itemize}[nosep]
  \item the win rate of the laboratory's models against experts, which sets the value cap on frontier tokens;
  \item whether the laboratory owns or leases its compute, which decides who earns the utility margin;
  \item the number of co-invention contracts signed and the profit share $\alpha_\pi$, or royalty rate, they carry;
  \item the number of patent applications naming the laboratory's researchers, by sector;
  \item the production base to which those patents apply, and its development lag $D$;
  \item the compute cost per discovery $c_I(t)$ and its rate of decline $\delta_I$.
\end{itemize}
Proposition~\ref{prop:stock} links these metrics to revenue. The prospectuses that the laboratories will file as public companies will show whether they choose to report them.

\subsection{For partner firms: bargain over the half}

Proposition~\ref{prop:half} gives partners a precise lever. The share of operating profit they cede, $\alpha_\pi=\tfrac12+(d_L-d_P)/(2S)$, falls as their own stand-alone discovery capacity $d_P$ rises. Lemma~\ref{lem:contract} adds a second lever: insisting on a profit base rather than a revenue base keeps low-margin lines viable. Three practical implications follow.
\begin{itemize}[nosep]
  \item \emph{Discovery capacity is bargaining power.} Partners that maintain in-house discovery capacity raise $d_P$ and negotiate below one half. This capacity can come from their own scientists, access to open-weight models, or rival laboratories.
  \item \emph{Timing.} Contracts signed before the invention exists, which is the essentiality condition, converge to an equal split. Contracts signed after a discovery reflect the co-ownership rules, under which a co-owner may exploit without accounting in the United States~\citep{usc_262}.
  \item \emph{Contract design.} Because default co-ownership rules differ across the United States, the United Kingdom, Japan and France~\citep{usc_262,uk_pa_s36,japan_pa_73,cpi_l613_29}, the allocation of licensing rights, territories and exploitation must be written into the contract. Anthropic's hiring of counsel for ``ownership of inventions and improvements''~\citep{anthropic_jobs} shows the laboratories preparing for this negotiation.
\end{itemize}

\subsection{For patent and competition authorities}

Patent offices will face a volume of applications on inventions generated by agent swarms. The world already files about 3.7~million applications a year~\citep{wipo_2025}. A single laboratory released 722 mathematical manuscripts in one day~\citep{github_openai_math}. Two consequences follow:
\begin{itemize}[nosep]
  \item the U.S.\ guidance treating AI as ``laboratory equipment''~\citep{uspto_2025} will make the identification of human inventors the central question of examination and litigation;
  \item the Genesis Mission's call for rules on ``innovations arising from AI-directed experiments''~\citep{eo_14363} will set a precedent that private contracts are likely to follow.
\end{itemize}
Competition authorities differ by jurisdiction. In the United States they are oriented towards promoting AI innovation (Appendix~\ref{sec:politics}). The European Commission and the European Patent Office apply their own rules on patentable subject matter~\citep{epc_52} and on technology-transfer agreements, so an IP line signed with a European incumbent faces a different regime. A global model of co-invented patents will be shaped by the stricter of the regimes it touches.

\subsection{For the academic community}

Appendix~\ref{sec:academia} documents the displacement of academic mathematics and the move of several of its leading researchers to the laboratories. Proposition~\ref{prop:appropriability} suggests where the incentive to recruit is strongest: in the disciplines whose results are patentable and whose products have high physical entry costs, chemistry, biology and materials science. The Leiden Declaration's call for research laboratories ``administratively and financially independent from industry''~\citep{leiden_declaration} is a response to this incentive.

\subsection{For the pricing of the API itself}

Finally, the model predicts how the API will be priced:
\begin{itemize}[nosep]
  \item commodity capability is priced close to cost, as a utility, with the markup accruing to whoever owns the compute;
  \item frontier capability is priced at the value cap, which rises with the win rate, and briefly, as the observed rise of frontier list prices in 2026 already shows (Table~\ref{tab:prices});
  \item the most capable systems are reserved for internal discovery and for partners.
\end{itemize}
Google's announced doubling of the price of its top model from December~2026~\citep{google_pricing} and the 2026 frontier prices of \usd{10} and \usd{50} per million tokens~\citep{anthropic_pricing,openrouter_gpt6} are consistent with this structure.

\section{Testable Predictions}
\label{sec:indicators}

The model yields predictions that future disclosures can confirm or refute. Table~\ref{tab:indicators} lists the qualitative predictions. The quantitative predictions and the observations that would place the industry outside the region where the IP line is worth adding follow.

\begin{table}[ht]
\centering
\small
\caption{Qualitative predictions.}
\label{tab:indicators}
\begin{tabularx}{\textwidth}{p{0.5cm} L p{4.2cm}}
\toprule
\textbf{\#} & \textbf{Prediction} & \textbf{Where to observe it} \\
\midrule
1 & A frontier laboratory signs a public agreement with an incumbent in pharmaceuticals, materials or chips in which it co-owns the resulting patents and receives a profit share or a royalty calibrated to one, with upfront payments and milestones for near-term cash. & Press releases; partners' 8-K and 10-K filings \\
2 & Patent applications naming frontier-laboratory employees as inventors, assigned wholly or jointly to the laboratories, rise, concentrated in pharmaceuticals, chemistry and materials. & USPTO, EPO and WIPO registers, by assignee and class \\
3 & Licensing, royalty and outcome-based revenue becomes a separately reported line in the laboratories' accounts, small relative to token revenue. & Prospectuses and annual reports \\
4 & Contracts for AI-originated inventions stay below an equal profit split while several laboratories compete, and move towards it only where a laboratory's internal models are durably ahead. & Partners' filings; deal databases \\
5 & The gap between internal and public models persists. & Laboratory announcements; benchmark disclosures \\
6 & Enterprise contracts add bespoke clauses on the ownership of inventions. & Commercial terms; hiring for IP-allocation roles \\
7 & The laboratories acquire no manufacturing plants; they acquire or lease compute capacity. & Acquisition announcements; capital-expenditure disclosures \\
8 & In finance, laboratories sign outcome-based contracts on co-designed models, not patent-based ones. & Contract announcements \\
\bottomrule
\end{tabularx}
\end{table}

\subsection*{Quantitative predictions}

\begin{enumerate}[nosep,label=Q\arabic*.]
  \item \emph{Value cap.} The cost saving of AI execution with expert review tracks the win rate minus the review-cost ratio (Proposition~\ref{prop:valuecap}). Future GDPval releases, or comparable benchmarks, will show savings rising towards about 76\% as win rates approach one.
  \item \emph{Cost-plus ceiling.} Revenue per dollar of compute in the token business, training included, stays in the 2026 range (0.98--1.79) unless the laboratories own their compute, in which case it converges to cloud-computing margins (Propositions~\ref{prop:costplus} and~\ref{prop:utility}).
  \item \emph{Per-task deflation.} The cost of a fixed benchmark task keeps halving at least every nine months.
  \item \emph{Share by outside option.} Observed profit-equivalent shares stay near one quarter while $\omega-\lambda_L\approx0.5$; they rise towards one half only for laboratories whose internal models lead both rivals and open weights (Proposition~\ref{prop:half}).
  \item \emph{Appropriability by entry cost.} Within-class substitution erodes the profit of AI-originated products faster in materials and chips than in drugs and biologics (Proposition~\ref{prop:appropriability}).
  \item \emph{Entry by lag.} IP-line revenue appears first in chips and materials, where development lags are short, and later in drugs (Figure~\ref{fig:dstar}).
  \item \emph{Scale.} IP-line revenue of the laboratories stays within a few per cent to about a tenth of world intellectual-property receipts in the near term.
  \item \emph{Terminal state.} As win rates approach one, the laboratories' margin on commodity execution converges to cloud-computing margins, and the share of their profit above the cost of capital that comes from patents and licences rises; the share of patentable production co-invented with AI, observable from patent registers, is the variable that decides whether it passes one half (Proposition~\ref{prop:terminal}).
\end{enumerate}

\subsection*{Observations that would place the industry outside the region}

\begin{enumerate}[nosep,label=F\arabic*.]
  \item \emph{Value cap at its limit with high margins.} Laboratories sell agents at 60--80\% of the labour cost they replace with gross margins of 80\%: the mature regime with $g_F=0.8$, in which the sufficient condition fails for every profit share below one half.
  \item \emph{Pure contestability.} Partners obtain discovery from several laboratories at terms equivalent to profit shares below 10\%.
  \item \emph{Weak appropriability.} Within-class substitutes appear within a few years of AI-originated products in the target sectors, or AI-assisted patents are invalidated or designed around at scale.
  \item \emph{Durable frontier.} The lead of closed models over open weights lengthens to several years.
  \item \emph{Token rents near the bound.} Audited accounts show frontier token profit per dollar of value added close to $\bar\kappa_Fg_F$ over the full lead $L$.
\end{enumerate}
F1 and F2 are each sufficient to bring $\Lambda_r$ below one in the mature regime. In that case the model predicts that frontier laboratories remain sellers of tokens and agents, own their compute to capture the utility margin, and keep at most a small IP line in the sectors with the highest physical entry costs.

\section{Conclusion}
\label{sec:conclusion}

This paper asked under what conditions a frontier AI laboratory should add an intellectual-property line to the sale of tokens, and what that line becomes in the long run. The answer distinguishes intensity from scale, cash from rent, and the present from the terminal state.

\paragraph{Intensity.} Per dollar of value added, supplying the patent behind physical production and taking a share of its operating profit is more profitable than any admissible token strategy whenever the Rent Ratio exceeds one. At the value cap measured in 2025 the ratio is 4.6, and the condition holds over about four fifths of the calibrated parameter box. As models' win rates against experts rise, the share of a task's value that customers pay for execution rises towards about three quarters, and the ratio converges to about one. The intensity advantage of patents is a feature of the present. It persists at maturity where the laboratory secures a profit share near one half, where physical entry costs protect the invention, or where development lags are short; it fails where terms stay in the royalty band or where AI-assisted patents fail the obviousness bar.

\paragraph{Scale.} The patentable base is narrower than the economy: finance is unpatentable, and in manufacturing only an apportioned share of a line's value rests on the patent at stake. On a pool of \usd{1}--\usd{2.5}\,tn of patentable operating profit, the IP line at near-term penetration contributes a tenth to a fifth of the profit investors require, and claims a few per cent of the world market for licences. Frontier tokens and a cost-plus utility must carry the rest of the cash in the medium term, and the laboratories' compute commitments show that they expect them to.

\paragraph{The terminal state.} Cash and rent diverge at maturity. The utility route returns 5--10\% on \usd{1.9}\,tn of compute commitments, at or below the cost of capital: it pays for the compute and creates no equity value above it. The frontier rent shrinks to the band of newly created tasks, a few per cent of the economy. Patents are the residual durable rent. They become the dominant rent once AI co-invents about a quarter to a half of patentable production at terms near the ceiling, or nearly all of it at observed terms.

This is the sense in which, in the end, patents will do the work for frontier laboratories. Not because they will provide most of the cash, which tokens and the utility can do, but because they are the only source of durable profit above the cost of capital once execution has become a commodity. The laboratories target a thirty-trillion-dollar market. Their equity value above the capital they have invested in computation will rest, in the terminal state of this model, on the share of the world's patentable production that they co-invent, on the terms they obtain for it, and on the survival of patent protection for inventions that AI makes cheap. Over time, the laboratories that reach that state will be co-creators of drugs, materials and the other products of the real economy, while leaving the factories to their partners.

\paragraph{Contracts.} The share of one half is a ceiling, reached only when laboratory and partner are each essential to the other. With several frontier laboratories, open weights months behind, and partners able to discover in-house, observed terms sit near one quarter. Profit shares require audited co-funded ventures; arm's-length deals will use royalties on verifiable sales calibrated to the intended share.

\paragraph{What the evidence shows today.} The first phase of the transition, forward-deployed engineers inside companies, is documented. The second, patents generated on the fly, is beginning: unreleased models produce results, executives describe licensing and outcome-based contracts, and hiring targets royalty negotiations. These are signals of intent, and the cash of any contract signed now arrives years later.

\paragraph{What will decide it.} Five observable quantities determine where the industry lands: the win rate of frontier models against experts, which sets the value cap; the lead of closed models over open weights; the profit shares, or royalty rates, that laboratories negotiate; whether patent offices and courts hold AI-assisted inventions to a higher obviousness bar; and whether the laboratories own, or only lease, the compute on which the utility route depends. All five will be observable as the laboratories report as public companies.

\bibliographystyle{plainnat}
\bibliography{references,references_thesis,references_theory}

\appendix
\section{Proofs}
\label{app:proofs}

\subsection*{Proof of Lemma~\ref{lem:contract} (Contract equivalence, feasibility and verifiability)}

(i) The laboratory's revenue under a profit share is $\alpha_\pi\Pi=\alpha_\pi mQ=\alpha_\pi\pi_{V\!A}V\!A$. This equals $\alpha_RQ$ if and only if $\alpha_R=\alpha_\pi m$, and $\alpha_{V\!A}V\!A$ if and only if $\alpha_{V\!A}=\alpha_\pi\pi_{V\!A}$.

(ii) A royalty $\rho$ on sales is a revenue share $\alpha_R=\rho$; by (i), $\alpha_\pi=\rho/m$.

(iii) If the partner bears all production costs $Q-\Pi$, its profit under a revenue share is $(m-\alpha_R)Q$, non-negative if and only if $\alpha_R\le m$. Under a profit share its profit is $(1-\alpha_\pi)\Pi\ge0$ for every $\alpha_\pi\in[0,1]$.

(iv) Suppose the partner shifts $x$ dollars of cost into the line at private cost $\chi x$. Its payoff is $(1-\alpha_\pi)(\Pi-x)+x-\chi x$, with derivative $\alpha_\pi-\chi$ in $x$. If $\alpha_\pi>\chi$ it shifts as much as it can, and the laboratory receives $\alpha_\pi(\Pi-x)<\alpha_\pi\Pi$. A royalty $\rho Q$ does not depend on cost allocation; with $\rho=\alpha_\pi m$ and $m$ the realised margin, it equals $\alpha_\pi\Pi$. \hfill$\square$

\subsection*{Proof of Lemma~\ref{lem:squeeze} (Frontier squeeze)}

Let $H(t)=G(K(t))$ for $t\ge-L$; $H$ is non-decreasing and $H(t)\to1$. Then $f(t)=H(t)-H(t-L)\to0$, and for any $\mathcal T>L$, $\int_0^{\mathcal T}f\,dt=\int_{\mathcal T-L}^{\mathcal T}H\,dt-\int_{-L}^0H\,ds\le L$. Since $f\ge0$, $\int_0^\infty f\,dt\le L$. \hfill$\square$

\subsection*{Proof of Proposition~\ref{prop:taskcreation} (Frontier share with task creation)}

A task arriving at date $u$ with capability $K(u)$ is frontier-only until $u+L$, when $K_o(u+L)=K(u)$. New tasks arriving in $(t-L,t]$ have value $\int_{t-L}^tg_WW_0e^{g_Wu}\,du=W_0(e^{g_Wt}-e^{g_W(t-L)})=W(t)(1-e^{-g_WL})$. Tasks of the initial stock contribute a frontier-only share that tends to zero by Lemma~\ref{lem:squeeze} applied to the stock. Hence $f(t)\to1-e^{-g_WL}$. Frontier profit is at most $\bar\kappa_Fg_Ff(t)W(t)$, whose integral diverges because $W(t)$ grows exponentially. \hfill$\square$

\subsection*{Proof of Proposition~\ref{prop:valuecap} (Value-cap law)}

In a one-attempt-with-review workflow, the customer pays the API cost $M$, has an expert review the output at cost $R$, and, with probability $1-w$, has the expert redo the task at cost $H$. Expected cost is $M+R+(1-w)H$. The saving relative to $H$ is $1-[M+R+(1-w)H]/H=w-(R+M)/H$. As $w\to1$ it tends to $1-(R+M)/H$. \hfill$\square$

\subsection*{Proof of Proposition~\ref{prop:lifetime} (Lifetime frontier token bound)}

By Assumption~\ref{ass:cap} and $a\le1$, $R^F_{\text{tok}}(t)\le W\bar\kappa_Ff(t)$ with $\bar\kappa_F$ the maximum value cap. Integrating and applying Lemma~\ref{lem:squeeze} gives the revenue bound; multiplying by $g_F$ gives the profit bound. \hfill$\square$

\subsection*{Proof of Proposition~\ref{prop:costplus} (Commodity decay and cost-plus convergence)}

(i) For $k$ in the portfolio, $t_k\le\tau$, so for $t\ge\tau$, $p(k,t)\le(1+\mu_c)\bar ce^{-\lambda(t-\tau)}$. Integrating with $a\le1$ over a mass of at most $W$ gives the claim. (ii) Revenue per dollar of cost is at most $1+\mu_c$ by Assumption~\ref{ass:fringe}; profit per dollar of value added is at most $p-c\le\mu_cc(k,t)\to0$. \hfill$\square$

\subsection*{Proof of Corollary~\ref{cor:vanish} (Vanishing token share)}

$R^F_{\text{tok}}/W\le\bar\kappa_Ff(t)\to0$. For the commodity part, $R^C_{\text{tok}}/W\le(1+\mu_c)\int g_t\,dG$ with $g_t(k)=c(k,t_k)e^{-\lambda(t-t_k)}\mathbf1\{t\ge t_k\}\to0$ pointwise and $0\le g_t\le\bar c$; dominated convergence gives $\int g_t\,dG\to0$. \hfill$\square$

\subsection*{Proof of Proposition~\ref{prop:utility} (Utility route)}

By Proposition~\ref{prop:costplus}(ii), profit on a commodity task is at most $\mu_cc(k,t)$ per dollar of value added. Integrating over commodity tasks with adoption $a$ gives total commodity profit at most $\mu_cW\int ac\,dG=\mu_cC_c(t)$, where $C_c(t)$ is the compute cost of commodity serving. The markup is earned by the party that bears the cost $c$ and sells at $p$. \hfill$\square$

\subsection*{Proof of Proposition~\ref{prop:patentrent} (Lifetime patent rent)}

Per dollar of annual value added attributable to the patent, the laboratory receives $\alpha_\pi\pi_{V\!A}A$ (Lemma~\ref{lem:contract} and Proposition~\ref{prop:appropriability}) and retains $(1-\varepsilon_I)$ of it, from $D$ to $D+T$. Integrating $e^{-rs}$ over $[D,D+T]$ gives $\Theta_{\text{pat}}$. For tokens, a task is frontier-only for at most $L$ years, during which profit per dollar of value added is at most $\bar\kappa_Fg_F$; integrating over $[0,L]$ gives the bound. After the window the task earns at most a normal return by Proposition~\ref{prop:costplus}. \hfill$\square$

\subsection*{Proof of Theorem~\ref{thm:rentratio} (Rent dominance)}

Every admissible token strategy earns $\Theta^{\text{act}}_{\text{tok}}=\theta\Theta_{\text{tok}}$ with $\theta\in[0,1]$. (ii) Patent capture yields more if and only if $\Theta_{\text{pat}}>\theta\Theta_{\text{tok}}$, that is, $\Lambda_r>\theta$. (i) If $\Lambda_r>1\ge\theta$, (ii) gives dominance over every strategy. (iii) With $\theta=1$, (ii) reads $\Lambda_r>1$; the bound is attained only if every inequality in the proof of Proposition~\ref{prop:patentrent} binds. If $\Lambda_r\le1$, the outcome depends on whether $\theta$ is below or above $\Lambda_r$. The undiscounted limit follows from $(1-e^{-rT})/(1-e^{-rL})\to T/L$. \hfill$\square$

\subsection*{Proof of Proposition~\ref{prop:frontiers} (Domination frontiers)}

$\Lambda_r$ is strictly increasing in $\alpha_\pi$ and $T$ and strictly decreasing in $L$ and $D$ (Proposition~\ref{prop:statics}). Each frontier is the unique solution of $\Lambda_r=1$ in its variable. (i) is linear in $\alpha_\pi$. (ii) $\Lambda_r>1$ is equivalent to $1-e^{-rL}<X$, which holds for every $L$ if $X\ge1$ and otherwise if and only if $L<-\ln(1-X)/r$. (iii) follows by taking logarithms. (iv) $\Lambda_r>1$ is equivalent to $1-e^{-rT}>Z$, impossible if $Z\ge1$ and otherwise equivalent to $T>-\ln(1-Z)/r$. Replacing $1$ by $\theta$ gives the frontiers against a strategy attaining the share $\theta$. \hfill$\square$

\subsection*{Proof of Proposition~\ref{prop:statics} (Comparative statics)}

$\ln\Lambda_r=\ln\alpha_\pi+\ln\pi_{V\!A}+\ln A+\ln(1-\varepsilon_I)-\ln\bar\kappa_F-\ln g_F-rD+\ln(1-e^{-rT})-\ln(1-e^{-rL})$. Differentiating gives the elasticities and derivatives. For $r$, $\partial\ln\Lambda_r/\partial r=-D+h(T)-h(L)$ with $h(x)=x/(e^{rx}-1)$ strictly decreasing, so $T\ge L$ implies the derivative is at most $-D\le0$. \hfill$\square$

\subsection*{Proof of Proposition~\ref{prop:scale} (Three routes)}

Frontier profit at $t$ is at most $\bar\kappa_F(t)g_Ff(t)W(t)$ by Assumption~\ref{ass:cap}; averaged over $[0,H]$ with a fixed task set, $\frac1H\int_0^H\bar\kappa_Fg_FfW\,dt\le\bar\kappa_Fg_FLW/H$ by Lemma~\ref{lem:squeeze}. Utility profit is bounded by Proposition~\ref{prop:utility}. IP-line profit per dollar of attributable value added is $\alpha_\pi(1-\varepsilon_I)\pi_{V\!A}A$ by Proposition~\ref{prop:patentrent}, and attributable value added is $p\psi V\!A_{\text{pat}}$. The requirement is met if and only if the sum of the three flows reaches $\Pi^\ast$. The last claim follows because $\Pi_P$ is proportional to $p\psi V\!A_{\text{pat}}$ and $\Pi_F$ to $W$, which are unrelated quantities. \hfill$\square$

\subsection*{Proof of Proposition~\ref{prop:terminal} (Terminal state)}

(i) By Proposition~\ref{prop:costplus}(ii), commodity profit per dollar of value added is at most $\mu_cc(k,t)\to0$; by assumption the markup that remains is the competitive return on capital, which is not a rent. (ii) By Proposition~\ref{prop:taskcreation}, $f(t)\to1-e^{-g_WL}$; by Proposition~\ref{prop:valuecap}, $\bar\kappa_F(w)\to1-R/H$ as $w\to1$; frontier profit per unit of the economy therefore converges to $\bar\kappa_F^\infty g_F(1-e^{-g_WL})$. (iii) By Proposition~\ref{prop:appropriability}, $A(t)\to\min\{1,e\}$ as $c_I\to0$; the patent flow of Proposition~\ref{prop:scale} converges accordingly. The patent share of rents is $\Pi_P/(\Pi_P+\Pi_F)$, which exceeds one half if and only if $\Pi_P>\Pi_F$; solving for $p$ gives $p^\ast$. With $g_W=0$, $\Pi_F\to0$ and only patent rents remain. \hfill$\square$

\subsection*{Proof of Proposition~\ref{prop:divergence} (Divergence of returns on compute)}

A dollar of discovery compute buys $1/c_I(t)$ discoveries; each yields a successful product with probability $s$, whose appropriable operating profit has present value $AV_\Pi$, of which the laboratory receives $\alpha_\pi$. Hence $\rho_{\text{pat}}(t)=\alpha_\pi sAV_\Pi e^{\delta_It}/c_{I,0}$. Dividing by $\rho_{\text{tok}}\le1+\mu_c$ gives the bound, which diverges because $\delta_I>0$. \hfill$\square$

\subsection*{Proof of Proposition~\ref{prop:appropriability} (Appropriability under cheap design-around)}

With $\nu$ substitutes, each product earns $\Pi_{\text{class}}/(1+\nu)$. A substitute enters if its share covers its entry cost $F_{da}+c_I$. Treating $\nu$ as continuous, free entry stops when $\Pi_{\text{class}}/(1+\nu)=F_{da}+c_I$, that is, $\nu=\Pi_{\text{class}}/(F_{da}+c_I)-1$, truncated at zero. Then $A=1/(1+\nu)=(F_{da}+c_I)/\Pi_{\text{class}}=e+c_I/\Pi_{\text{class}}$ when $\nu>0$, and $A=1$ when $e+c_I/\Pi_{\text{class}}\ge1$. As $c_I\to0$, $A\to\min\{1,e\}$. \hfill$\square$

\subsection*{Proof of Proposition~\ref{prop:stock} (Patent stock law)}

A product from a discovery at $u$ is in force at $t$ if and only if $u\in[t-D-T,t-D]$; with constant $n$, $S=nT$. Annual appropriable operating profit is $A\pi_ynT$, of which the laboratory keeps $\alpha_\pi(1-\varepsilon_I)$. Equating to $\Pi^\ast_P$ gives $n^\ast$; dividing by $s$ gives $N^\ast$. \hfill$\square$

\subsection*{Proof of Proposition~\ref{prop:mix} (Optimal allocation and revenue mix)}

The laboratory maximises $\alpha_\pi sAV_\Pi A_0e^{\delta_It}C_I^\beta-(1+\mu_c)C_I$, strictly concave for $0<\beta<1$; the first-order condition gives $C_I^\ast$. Patent revenue grows at rate $\delta_I/(1-\beta)$ until the base binds. With a fixed task set, $R_{\text{tok}}/W\to0$ (Corollary~\ref{cor:vanish}) while patent revenue is bounded below, so the patent share tends to one. With task creation (Proposition~\ref{prop:taskcreation}) or a growing utility base (Proposition~\ref{prop:utility}), token revenue is bounded below by a growing flow, and the share converges to an interior value. \hfill$\square$

\subsection*{Proof of Proposition~\ref{prop:half} (The contested half)}

\emph{Nash.} With disagreement point $(\lambda_LS,\omega S)$ and transferable surplus $S$, the Nash solution gives $u_L=\lambda_LS+(S-\lambda_LS-\omega S)/2$, so $\alpha_\pi=u_L/S=\tfrac12+(\lambda_L-\omega)/2$. \emph{Shapley.} With $v(\{L\})=\lambda_LS$, $v(\{P\})=\omega S$, $v(\{L,P\})=S$, the Shapley value of $L$ is $\tfrac12\lambda_LS+\tfrac12(S-\omega S)$, the same share. \emph{Symmetry.} $\alpha_\pi=\tfrac12$ if and only if $\omega=\lambda_L$. \emph{Competition.} With $n\ge2$ undifferentiated laboratories, the partner can obtain from any rival the same surplus net of that rival's discovery cost $c_L$; the partner's outside option is therefore $S-c_L$, so $\omega=1-c_L/S$, and with $\lambda_L=0$, $\alpha_\pi=c_L/(2S)+\ldots$; iterating the argument across rivals (each laboratory's outside option is a deal with another incumbent at the same terms) drives the share to $c_L/S$, the standard Bertrand outcome. \emph{Lower bound from open weights.} The partner can wait $L$, discover with open weights of relative quality $q$, and succeed unless a rival files first, with probability $h$; this strategy is worth at least $q(1-h)e^{-rL}S$, so $\omega\ge q(1-h)e^{-rL}$. \hfill$\square$

\subsection*{Proof of Proposition~\ref{prop:make} (Partnership versus integration)}

Under integration the laboratory's payoff is $S-r_LK-F$; under Patent-as-a-Service it is $\alpha_\pi S$. Partnership is preferred if and only if $\alpha_\pi S\ge S-r_LK-F$. \hfill$\square$

\subsection*{Proof of Theorem~\ref{thm:paas} (Conditional result)}

Part (i) collects Corollary~\ref{cor:vanish}, Propositions~\ref{prop:lifetime}, \ref{prop:costplus}(ii), \ref{prop:utility} and~\ref{prop:taskcreation}. Part (ii) is Propositions~\ref{prop:divergence} and~\ref{prop:appropriability}. Part (iii) is Theorem~\ref{thm:rentratio} with Propositions~\ref{prop:frontiers}, \ref{prop:statics} and~\ref{prop:valuecap}, the last of which makes $\bar\kappa_F$ non-decreasing in $t$. Part (iv) is Proposition~\ref{prop:scale}. Part (v) combines Propositions~\ref{prop:half} and~\ref{prop:make}. Part (vi) is Proposition~\ref{prop:terminal}. \hfill$\square$

\section{Monte Carlo Design and Replication}
\label{app:mc}

\subsection{Replication package}

The ancillary file \texttt{anc/calibration\_sensitivity.py} reproduces every number of Section~\ref{sec:calibration}: the fit and path of the value-cap law, the contested-half and appropriability calculations, the baselines in both regimes, the one-at-a-time sensitivity (Figure~\ref{fig:tornado}), the named scenarios (Table~\ref{tab:scenarios}), the Monte Carlo distributions (Figure~\ref{fig:mc}) and the robustness checks of this appendix (Table~\ref{tab:mcrobust}), the three routes (Table~\ref{tab:routes}), the apportioned base, and the timing of cash. The script uses only the Python~3 standard library and runs in about a minute. Its output is distributed as \texttt{anc/replication\_output.txt}.

\paragraph{Seeds.} The main runs use the seeds 20261014 (current regime), 20261015 (mature regime) and 20261016 (stress priors). The seed-stability check uses the seeds 1 to 10. Every draw comes from a dedicated \texttt{random.Random(seed)} generator.

\paragraph{Sampling.} Each draw generates ten uniforms and sets each parameter by its inverse distribution function. The uniforms are oriented so that a high value is adverse to patents; the orientation is used only by the dependence check. The Monte Carlo standard error of a share $\hat P$ is $\sqrt{\hat P(1-\hat P)/N}$, at most 0.11 percentage points at $N=200{,}000$. This is the sampling error of the estimate for given priors; it says nothing about the uncertainty in the priors themselves. The shares reported in the paper are fractions of a chosen parameter box, not probabilities over states of the world. We report them to one decimal in the tables for reproducibility and round them in the text, because the comparison across boxes, regimes and copulas is the informative quantity.

\subsection{Choice of distributions}

\paragraph{Bounds.} The bounds are the ranges of Table~\ref{tab:params}, which come from the evidence base. The current and mature regimes differ only in the range of the value cap, which the value-cap law (Proposition~\ref{prop:valuecap}) ties to the win rate. The stress priors widen every range deliberately.

\paragraph{Shape.} Within the bounds the evidence does not favour an interior value, so we use the maximum-entropy distribution on the relevant scale: uniform for shares and rates with narrow ranges ($\alpha_\pi$, $\pi_{V\!A}$, $A$, $T$, $g_F$, $r$, $D$), and log-uniform for the three positive scale parameters whose range spans a factor of 3.5 or more ($\bar\kappa_F$, $L$, $\varepsilon_I$). A uniform prior on these three would place most of the mass near their upper bounds, which are adverse; Table~\ref{tab:mcrobust} shows it lowers the current-regime share from 81.5\% to 70.1\%. Triangular priors centred on the baseline raise it to 88.1\%; we do not use them in the main run, to avoid building the baseline into the result.

\paragraph{Independence and adverse dependence.} The ten parameters are measured in distinct markets: bargaining ($\alpha_\pi$), product markets ($\pi_{V\!A}$), entry costs ($A$), laboratory costs ($\varepsilon_I$), patent law ($T$), the market for AI services ($\bar\kappa_F$, $g_F$), the diffusion of open weights ($L$), capital markets ($r$) and research pipelines ($D$). No data identify their joint distribution, and plausible dependencies run both ways: a longer lead raises $\bar\kappa_F$ (adverse) but, through Proposition~\ref{prop:half}, also raises $\alpha_\pi$ (favourable). Independence is therefore the neutral assumption. To bound the effect of dependence we impose the least favourable structure, an equicorrelated Gaussian copula on the adverse orientation of all parameters, $z_i=\sqrt\rho f+\sqrt{1-\rho}e_i$, $u_i=\Phi(z_i)$. Under the current-regime priors the share falls from 81.5\% to 69.8\%, 65.4\% and 62.8\% for $\rho=0.25$, 0.5 and 0.75, with the median almost unchanged and both tails wider. Under the mature-regime priors, whose median is one, the share is unchanged at 52.1\% for $\rho=0.5$.

\begin{table}[ht]
\centering
\small
\caption{Robustness of the Monte Carlo analysis (200{,}000 draws per row).}
\label{tab:mcrobust}
\begin{tabular}{lccccc}
\toprule
\textbf{Design} & $P(\Lambda_r>1)$ & $P(\Lambda_r>\tfrac12)$ & p5 & median & p95 \\
\midrule
\multicolumn{6}{l}{\emph{Current regime}} \\
Main run (independent; U and LU as in Table~\ref{tab:priors}) & 81.5\% & 94.1\% & 0.46 & 2.53 & 12.4 \\
Seeds 1--10 (range of $P(\Lambda_r>1)$) & 81.3--81.7\% & --- & --- & --- & --- \\
All uniform & 70.1\% & 88.7\% & 0.32 & 1.71 & 8.4 \\
All log-uniform & 78.4\% & 92.9\% & 0.42 & 2.23 & 11.2 \\
Triangular, mode at baseline & 88.1\% & 98.3\% & 0.71 & 2.37 & 7.4 \\
Adverse copula, $\rho=0.25$ & 69.8\% & 81.4\% & 0.13 & 2.63 & 36.6 \\
Adverse copula, $\rho=0.50$ & 65.4\% & 74.7\% & 0.05 & 2.76 & 73.0 \\
Adverse copula, $\rho=0.75$ & 62.8\% & 70.5\% & 0.02 & 2.94 & 120.6 \\
\midrule
\multicolumn{6}{l}{\emph{Mature regime}} \\
Main run & 51.0\% & 76.6\% & 0.20 & 1.02 & 4.7 \\
Adverse copula, $\rho=0.50$ & 52.1\% & 62.8\% & 0.02 & 1.13 & 25.4 \\
\midrule
\multicolumn{6}{l}{\emph{Stress priors}} \\
Main run & 19.9\% & 33.9\% & 0.02 & 0.25 & 3.3 \\
\bottomrule
\end{tabular}
\end{table}

\subsection{Core code}

\begin{lstlisting}[language=Python]
def rent_ratio(a, pi, A, eps, T, k, g, L, r, D):
    """Discounted Rent Ratio with appropriability factor A."""
    num = a * pi * A * (1.0 - eps) * math.exp(-r * D) * (1.0 - math.exp(-r * T))
    den = k * g * (1.0 - math.exp(-r * L))
    return num / den

def value_cap(w, rc_hc=86.0/361.0, mc_hc=0.76/361.0):
    """Value-cap law: share of expert cost saved, one attempt with review."""
    return max(0.0, w - rc_hc - mc_hc)

DIRECTION = dict(a=+1, pi=+1, A=+1, eps=-1, T=+1, k=-1, g=-1, L=-1, r=-1, D=-1)
CAL_CURRENT = dict(
    a=('U', 0.10, 0.50), pi=('U', 0.20, 0.60), A=('U', 0.30, 1.00),
    eps=('LU', 0.10, 0.60), T=('U', 8.0, 20.0), k=('LU', 0.097, 0.387),
    g=('U', 0.33, 0.80), L=('LU', 4/12, 14/12), r=('U', 0.068, 0.15),
    D=('U', 1.0, 12.0))
CAL_MATURE = dict(CAL_CURRENT); CAL_MATURE['k'] = ('LU', 0.30, 0.76)

def monte_carlo(priors, n, seed, rho=0.0, family_override=None, base=CURRENT):
    rng = random.Random(seed)
    out = []
    sr, s1 = math.sqrt(rho), math.sqrt(1.0 - rho)
    for _ in range(n):
        f = rng.gauss(0.0, 1.0) if rho > 0 else 0.0
        p = {}
        for key, (fam, lo, hi) in priors.items():
            fam = family_override or fam
            u_adv = (phi(sr * f + s1 * rng.gauss(0.0, 1.0)) if rho > 0
                     else rng.random())
            u = 1.0 - u_adv if DIRECTION[key] > 0 else u_adv
            p[key] = quantile(fam, lo, hi, u, mode=min(hi, max(lo, base[key])))
        out.append(rent_ratio(**p))
    return sorted(out)
\end{lstlisting}

\section{Notation}
\label{app:notation}

\begin{table}[H]
\centering
\small
\caption{Notation.}
\label{tab:notation}
\begin{tabularx}{\textwidth}{l L}
\toprule
\textbf{Symbol} & \textbf{Meaning} \\
\midrule
$W(t)$, $g_W$ & Annual value of addressable work (value-added concept); arrival rate of new frontier tasks \\
$k$, $G(k)$ & Capability requirement of a task; share of $W$ requiring at most $k$ \\
$K(t)$, $K_o(t)$ & Closed frontier capability; open-weight capability $K(t-L)$ \\
$L$ & Lag of open-weight models behind the closed frontier \\
$f(t)$ & Share of $W$ that is frontier-only at $t$ \\
$c(k,t)$ & Compute cost of executing a task, per dollar of its value \\
$\delta$, $g_q$, $\lambda$ & Token-price deflation; growth of tokens per task; $\lambda=\delta-g_q$ \\
$\delta_I$ & Deflation of the compute cost of an invention and of a design-around \\
$w$, $H$, $R$, $M$ & Win rate against experts; expert cost per task; expert review cost; API cost \\
$\kappa$, $\bar\kappa_F(w)$ & Token revenue per dollar of task value; value cap, $w-(R+M)/H$ \\
$g_F$, $\mu_c$ & Gross margin on frontier tokens; commodity markup over cost \\
$\varphi$ & Ratio of the per-task price of the best closed model to the best open model \\
$Q$, $V\!A$, $\Pi$ & Revenue (sales), value added and operating profit of a patent-derived line \\
$m$, $\pi_{V\!A}$ & Operating margin $\Pi/Q$; profit share of value added $\Pi/V\!A$ \\
$\psi$ & Share of a line's value added attributable to the co-invented patent (apportionment) \\
$\alpha_\pi$, $\alpha_R$, $\alpha_{V\!A}$, $\rho$ & Laboratory's share of operating profit, of revenue, of value added; royalty rate on sales \\
$\omega$, $\lambda_L$ & Partner's and laboratory's outside options as shares of the surplus \\
$\varepsilon_I$, $c_L$ & Laboratory's own cost per dollar of PaaS revenue; discovery cost per deal \\
$A$, $e$, $\nu$, $F_{da}$ & Appropriability factor; physical entry cost / class profit; number of substitutes; physical entry cost \\
$T$, $D$ & Effective exclusivity; development lag before production \\
$r$ & Discount rate \\
$\Theta_{\text{tok}}$, $\Theta_{\text{pat}}$, $\theta$ & PV of lifetime profit per dollar of value added, tokens and patents; share of the token bound attained \\
$\Lambda$, $\Lambda_r$, $\Lambda^R$ & Undiscounted, discounted and revenue-basis Rent Ratios \\
$\alpha_\pi^\ast$, $L^\ast$, $D^\ast$, $T^\ast$ & Domination frontiers (Proposition~\ref{prop:frontiers}) \\
$\Pi_F$, $\Pi_U$, $\Pi_P$ & Annual profit from frontier tokens, the utility route and the IP line \\
$C_c(t)$, $p$, $V\!A_{\text{pat}}$ & Commodity compute base; penetration; patentable-sector value added \\
$\rho_{\text{tok}}$, $\rho_{\text{pat}}$ & Revenue per dollar of compute, token and patent businesses \\
$s$, $V_\Pi$, $\pi_y$, $c_I$ & Success probability; PV of operating profit and annual operating profit per successful product; compute cost per discovery \\
$V$, $M_{P/E}$, $\eta$ & Required equity value; price-to-earnings multiple; net margin \\
$\Pi^\ast$, $R^\ast$ & Required annual net profit; corresponding revenue at net margin $\eta$ \\
$S$, $d_L$, $d_P$ & Operating surplus from industrialising an invention; stand-alone values \\
\bottomrule
\end{tabularx}
\end{table}

\section{Data Tables}
\label{app:data}

\subsection{Frontier model prices, 2023--2026}

\begin{table}[H]
\centering
\small
\caption{List prices of selected models (US\$ per million input / output tokens).}
\label{tab:prices}
\begin{tabularx}{\textwidth}{L l l l}
\toprule
\textbf{Model} & \textbf{Date} & \textbf{Price} & \textbf{Source} \\
\midrule
GPT-4 (launch) & Mar.\ 2023 & 30 / 60 & \citep{sacra_openai} \\
GPT-5 (launch) & Aug.\ 2025 & 1.25 / 10 & \citep{wing_inference} \\
GPT-5.5 & 2026 & 5 / 30 & \citep{openrouter_gpt6} \\
GPT-6 Astra & Sep.\ 2026 & 10 / 50 & \citep{openrouter_gpt6} \\
Claude Opus 4 / 4.1 & 2025 & 15 / 75 & \citep{anthropic_pricing} \\
Claude Opus 5.5 & Oct.\ 2026 & 4 / 20 & \citep{anthropic_pricing} \\
Claude Fable 5 / Mythos 5 (top tier) & 2026 & 10 / 50 & \citep{anthropic_pricing} \\
Claude Haiku 5.5 & 2026 & 0.10 / 0.50 & \citep{anthropic_pricing} \\
Gemini 4 Argon & Oct.\ 2026 & 2 / 10, then 4 / 20 from Dec.\ 2026 & \citep{google_pricing} \\
DeepSeek V4-Pro (launch, output) & Apr.\ 2026 & --- / 3.48 & \citep{fortune_deepseek_v4} \\
DeepSeek V4-Pro (peak hours) & Oct.\ 2026 & 1.32 / 3.96 & \citep{deepseek_pricing} \\
\bottomrule
\end{tabularx}
\par\smallskip\footnotesize Frontier list prices fell from 2023 to 2025 and rose again in 2026, while prices at constant capability kept falling about tenfold per year. The rise is consistent with pricing at a value cap that increases with the win rate (Proposition~\ref{prop:valuecap}).
\end{table}

\subsection{Capability and cost per task, October 2026}

\begin{table}[H]
\centering
\small
\caption{Artificial Analysis Intelligence Index and cost per benchmark task~\citep{artificialanalysis_2026}.}
\label{tab:aa}
\begin{tabular}{llcc}
\toprule
\textbf{Model} & \textbf{Weights} & \textbf{Index} & \textbf{Cost per task (US\$)} \\
\midrule
Claude Opus 5.5 (max) & closed & 58 & 5.98 \\
GPT-6.1 Sol (max) & closed & 52 & 0.72 \\
Xiaomi MiMo-V2.6-Pro & open & 46 & 0.13 \\
Qwen3.8 Max & closed version of open family & 45 & 5.41 \\
Kimi K3 & open & 44 & 2.00 \\
\bottomrule
\end{tabular}
\end{table}

\subsection{GDPval: cost of models relative to experts}

\begin{table}[H]
\centering
\small
\caption{GDPval, Table 2: speed and cost improvements of models over experts~\citep{gdpval}. Expert baseline: 404 minutes and \usd{361} per task; review 109 minutes and \usd{86}.}
\label{tab:gdpval}
\begin{tabular}{lccccccc}
\toprule
 & & \multicolumn{3}{c}{\textbf{Speed}} & \multicolumn{3}{c}{\textbf{Cost}} \\
\cmidrule(lr){3-5}\cmidrule(lr){6-8}
\textbf{Model} & \textbf{Win rate} & Naive & Try 1$\times$ & Try $n\times$ & Naive & Try 1$\times$ & Try $n\times$ \\
\midrule
GPT-4o & 12.5\% & 327$\times$ & 0.87$\times$ & 0.46$\times$ & 5172$\times$ & 0.90$\times$ & 0.53$\times$ \\
o4-mini & 29.1\% & 186$\times$ & 1.02$\times$ & 1.06$\times$ & 1265$\times$ & 1.06$\times$ & 1.22$\times$ \\
o3 & 35.2\% & 161$\times$ & 1.08$\times$ & 1.28$\times$ & 480$\times$ & 1.13$\times$ & 1.47$\times$ \\
GPT-5 & 39.0\% & 90$\times$ & 1.12$\times$ & 1.39$\times$ & 474$\times$ & 1.18$\times$ & 1.63$\times$ \\
\bottomrule
\end{tabular}
\par\smallskip\footnotesize ``Naive'' compares unaided model and expert costs; ``Try'' includes expert review and redoing failed outputs. The ``Try 1$\times$'' column is the target of the value-cap law (Table~\ref{tab:valuecapfit}).
\end{table}

\subsection{Discovery runs by AI systems}

\begin{table}[H]
\centering
\small
\caption{Selected discoveries and their resources.}
\label{tab:discoveries}
\begin{tabularx}{\textwidth}{l L L l}
\toprule
\textbf{Date} & \textbf{Result} & \textbf{Resources} & \textbf{Source} \\
\midrule
Jul.\ 2025 & IMO gold-level performance (OpenAI, unreleased model) & ``thinks for hours''; not released for months & \citep{willison_imo} \\
May 2026 & Erd\H{o}s unit-distance conjecture disproved (internal OpenAI model) & checked by external mathematicians & \citep{humanprogress_unitdist} \\
Sep.\ 2026 & Navier--Stokes claim, forced case (internal OpenAI model); disputed & $\approx$10{,}000 agents, 88 h, $\approx$300\,bn output tokens, ``millions of dollars'' & \citep{mr_navier,willison_navier,bastounis_2026} \\
Sep.\ 2026 & Fermat's Last Theorem formalised in Lean (Anthropic) & 11 days, $\approx$6\,bn tokens & \citep{anthropic_fermat} \\
Sep.\ 2026 & New CRISPR-like enzyme system (Anthropic; preprint) & $\approx$950 agents, 21 h, 210\,m tokens & \citep{anthropic_enzyme} \\
Oct.\ 2026 & 722 mathematical manuscripts (OpenAI; not peer-reviewed) & $\approx$4{,}000 problems attempted & \citep{github_openai_math,lds_722} \\
Feb.\ 2025 & Superbug hypothesis reproduced (Google AI co-scientist) & 2 days vs.\ $\approx$10 years & \citep{telegraph_superbug} \\
Nov.\ 2025 & Kosmos autonomous discovery runs & 12 h $\approx$ 6 months of researcher time & \citep{kosmos} \\
Nov.\ 2023 & GNoME crystal structures (Google DeepMind) & 2.2\,m structures proposed & \citep{deepmind_gnome} \\
Nov.\ 2023 & Autonomous synthesis (A-Lab) & 41 of 58 targets in 17 days & \citep{nature_alab} \\
May 2025 & Data-centre coolant prototype (Microsoft Discovery) & $\approx$200 h & \citep{microsoft_discovery} \\
2026 & Jalapeño accelerator designed with OpenAI models (fabless) & $\approx$9 months, manufactured by TSMC & \citep{yahoo_jalapeno} \\
\bottomrule
\end{tabularx}
\end{table}

\subsection{Projections of the frontier laboratories}

\begin{table}[H]
\centering
\small
\caption{Successive vintages of leaked projections (US\$ bn).}
\label{tab:vintages}
\begin{tabularx}{\textwidth}{l l L l}
\toprule
\textbf{Laboratory} & \textbf{Vintage} & \textbf{Projection} & \textbf{Source} \\
\midrule
OpenAI & Sep.\ 2025 & Cumulative burn of 115 to 2029; revenue of $\approx$200 in 2030 & \citep{decoder_openai_111b} \\
OpenAI & Feb.\ 2026 & Burn of 25 (2026), 57 (2027), 85 (2028), 51 (2029); revenue above 280 in 2030 & \citep{decoder_openai_111b} \\
OpenAI & Jul.\ 2026 & Negative free cash flow of 278 over 2026--2030; revenue of 350 in 2030 & \citep{gvwire_openai_278b} \\
Anthropic & Nov.\ 2025 & Revenue of 70 in 2028; 77\% gross margin in 2028 & \citep{techcrunch_anthropic_70b} \\
Anthropic & Aug.\ 2026 & Revenue of 190--200 in 2028 (investor presentation) & \citep{graniteshares_anthropic_ipo} \\
\bottomrule
\end{tabularx}
\end{table}

\subsection{Capital expenditure of the largest cloud providers}

\begin{table}[H]
\centering
\small
\caption{Capital expenditure guidance for 2026 (US\$ bn), commercial backlog and cloud operating margin.}
\label{tab:capex}
\begin{tabularx}{\textwidth}{L >{\raggedright\arraybackslash}p{2.2cm} >{\raggedright\arraybackslash}p{2.0cm} >{\raggedright\arraybackslash}p{2.8cm} >{\raggedright\arraybackslash}p{2.6cm}}
\toprule
\textbf{Company} & \textbf{2026 capex guidance} & \textbf{Backlog / RPO} & \textbf{Cloud operating margin} & \textbf{Source} \\
\midrule
Alphabet & 195--205 & $\approx$514 & 35.6\% (Google Cloud) & \citep{alphabet_q2_2026} \\
Amazon & $\approx$220 & 496 & 39\% (AWS) & \citep{amazon_q2_2026} \\
Meta & 130--145 & --- & --- & \citep{meta_q2_2026} \\
Microsoft (calendar 2026) & $\approx$175 & 678 & --- & \citep{msft_fy26q4} \\
Oracle (fiscal 2027, gross) & 90--95 & 664 & --- & \citep{oracle_q1fy27} \\
\midrule
Total & $\approx$810--840 & $\approx$2{,}350 & & \\
\bottomrule
\end{tabularx}
\end{table}

\subsection{Nvidia's position as supplier, financier and guarantor}

\begin{table}[H]
\centering
\small
\caption{Nvidia, quarter ended 26 July 2026 (US\$ bn)~\citep{nvidia_cfo_q2fy27,nvidia_10q_q2fy27}.}
\label{tab:nvidia}
\begin{tabular}{lr}
\toprule
Revenue & 96.2 \\
of which data centre & 89.0 \\
Gross margin & 75.0\% \\
GAAP net income & 59.7 \\
Supply and capacity purchase obligations & 279 \\
Maximum exposure under guarantees & 108.5 \\
Equity investments (listed and unlisted) & $\approx$94 \\
\bottomrule
\end{tabular}
\end{table}

\section{Timeline of Key Events, 2024--2026}
\label{app:timeline}

\begin{table}[ht]
\centering
\small
\caption{Selected events relevant to the analysis.}
\label{tab:timeline}
\begin{tabularx}{\textwidth}{p{1.8cm} L}
\toprule
\textbf{Date} & \textbf{Event} \\
\midrule
Jan.\ 2024 & Isomorphic Labs signs discovery deals with Eli Lilly and Novartis (upfront, milestones, royalties)~\citep{isomorphic_lilly} \\
Oct.\ 2024 & Anthropic's chief executive publishes \emph{Machines of Loving Grace}~\citep{amodei_mlg} \\
Jul.\ 2025 & Unreleased OpenAI model reaches gold level at the International Mathematical Olympiad~\citep{willison_imo}; Pentagon frontier-AI agreements~\citep{techrepublic_cdao} \\
Nov.\ 2025 & USPTO rescinds its 2024 AI-inventorship guidance; AI treated as laboratory equipment~\citep{uspto_2025} \\
Dec.\ 2025 & OpenAI takes a stake in Thrive Holdings and embeds its teams in Thrive's companies~\citep{openai_thrive} \\
Jan.\ 2026 & OpenAI's chief financial officer: ``Licensing, IP-based agreements, and outcome-based pricing will share in the value created''~\citep{friar_blog} \\
Feb.\ 2026 & OpenAI chief executive on drug discovery: ``get some royalty''~\citep{bgov_altman}; OpenAI Frontier pairs FDEs with customers~\citep{openai_frontier} \\
Mar.\ 2026 & OpenAI closes \usd{122}\,bn at \usd{852}\,bn~\citep{siliconangle_openai_122b}; Anthropic designated a supply-chain risk by the Pentagon~\citep{bgov_supplychain} \\
May 2026 & Anthropic services firm with Blackstone, H\&F, Goldman~\citep{anthropic_services}; OpenAI Deployment Company~\citep{openai_deployco}; internal OpenAI model disproves Erd\H{o}s' unit-distance conjecture~\citep{humanprogress_unitdist}; Anthropic Series H at \usd{965}\,bn~\citep{anthropic_seriesh}; SpaceX--xAI registration statement claims a \usd{28.5}\,tn TAM~\citep{fortune_spacex_tam} \\
Jun.\ 2026 & Leiden Declaration on AI and mathematics~\citep{leiden_declaration}; OpenAI files a confidential S-1~\citep{yahoo_openai_s1} \\
Aug.\ 2026 & WSJ reports Anthropic's \usd{30}\,tn+ TAM~\citep{reuters_anthropic_30t}; Nvidia guarantees up to \usd{105}\,bn of OpenAI's Ohio lease~\citep{implicator_nvidia_105} \\
Sep.\ 2026 & OpenAI Navier--Stokes claim (10{,}000 agents, 88 hours)~\citep{mr_navier}; \emph{A Severe Misalignment} statement~\citep{mathandai_misalignment}; Anthropic enzyme discovery by 950 agents~\citep{anthropic_enzyme}; Anthropic draft prospectus leaked~\citep{fortune_anthropic_s1}; OpenAI advertises for a revenue-sharing and royalty deal lead~\citep{openai_jobs} \\
Oct.\ 2026 & OpenAI releases 722 AI-generated mathematical manuscripts~\citep{github_openai_math}; OpenAI run-rate reported at about \usd{50}\,bn~\citep{bloomberg_openai_50b}; Oracle credit-default swaps at a record~\citep{bloomberg_ai_debt} \\
\bottomrule
\end{tabularx}
\end{table}

\section{Evidence Base}
\label{app:evidence}

The evidence base behind this paper was compiled on 14~October~2026. It is organised in eighteen thematic files:
\begin{itemize}[nosep]
  \item the finances of OpenAI and Anthropic;
  \item other laboratories and the application layer;
  \item hyperscaler capital expenditure;
  \item specialist clouds and credit;
  \item sceptical analyses;
  \item semiconductors;
  \item open-weight and Chinese models;
  \item macroeconomic estimates;
  \item unit economics;
  \item the \usd{30}\,tn TAM and sector sizes;
  \item mathematics and internal models;
  \item academic mathematics;
  \item AI for drug and materials discovery;
  \item forward-deployed engineering and intellectual property;
  \item patent law and deal structures;
  \item U.S.\ policy;
  \item sectoral partnerships.
\end{itemize}
Each file lists its figures with date, source and the reliability grade of Section~\ref{sec:data}.

Two limitations of collection apply throughout. First, several primary sources were not machine-readable at the time of collection: openai.com, and some pages of the \emph{Wall Street Journal}, Bloomberg, Reuters and CNBC. Their content is cited through the outlets that relayed it, as indicated in the bibliography. Second, figures on the private laboratories derive from leaked documents and are graded accordingly.

\section{Context: Academic Research and the Laboratories}
\label{sec:academia}

This appendix documents context. It is not used in the derivations of the main text, and its claims are observational. Patent-as-a-Service needs inventive capacity, which until now lived mainly in universities. The appendix records how the frontier laboratories are displacing academic research, with mathematics as the leading case, and drawing some of its researchers towards them.

\subsection{Displacement}

Industry now produces almost all frontier AI research. The Stanford AI Index reports that industry produced ``nearly 90\%'' of notable models in 2024 and over 90\% in 2025~\citep{aiindex_2025_rd,aiindex_2026}.

In mathematics, the volume of output has changed by orders of magnitude. A single OpenAI release on 6~October~2026 contained 722 manuscripts~\citep{github_openai_math}. Cédric Villani, Fields medallist 2010, observed that ``no university in the world produces high-level mathematics at such a pace'', and called the moment ``certainly the most radical change in mathematics in at least four centuries''~\citep{franceinfo_maths}.

The infrastructure of academic exchange is under strain as well.
\begin{itemize}[nosep]
  \item arXiv now requires review articles and position papers in computer science to have passed peer review before posting, citing an ``unmanageable influx'' of submissions~\citep{arxiv_cs_policy}.
  \item \emph{Quanta Magazine} reports that activity on MathOverflow has fallen sharply~\citep{quanta_end_of_math}.
\end{itemize}

Mathematicians describe the effect on their discipline in stark terms:
\begin{itemize}[nosep]
  \item ``If we don't adapt, there's just no more math in 50 years'' (Daniel Litt)~\citep{quanta_end_of_math};
  \item ``You don't know if you're going to get scooped by the trillion-dollar company'' (Dor Minzer)~\citep{quanta_unique_games};
  \item on the Erd\H{o}s problems: ``Once AI started to solve them, there is no point anymore'' (Noga Alon)~\citep{quanta_erdos}.
\end{itemize}
Timothy Gowers did not sign the Fields medallists' statement. He nonetheless agrees ``on the fundamental point that we are facing a crisis''. He warns that ``a lot of people who would have done a PhD in mathematics'' will no longer do so, that ``funding will become much harder to come by'', and that ``the perception among policy-makers will be that mathematicians are no longer needed''~\citep{gowers_didnt_sign}.

\subsection{Collective responses}

The response of the mathematical community in 2026 has been organised and public.
\begin{itemize}[nosep]
  \item The \emph{Leiden Declaration} (June~2026), supported by the International Mathematical Union, gathered 4{,}333 signatures. It calls for research laboratories ``administratively and financially independent from industry''~\citep{leiden_declaration}.
  \item \emph{A Severe Misalignment of AI in Mathematics} (September~2026), signed initially by 25 and then by 28 Fields medallists, states: ``The goals of the AI companies and the goals of the mathematical community are severely misaligned''~\citep{mathandai_misalignment,sciam_fields25}.
  \item The European Mathematical Society noted that ``the model used in this current situation is internal to OpenAI and not generally accessible''~\citep{ems_statement}.
  \item The board of the Société Mathématique de France denounced ``bibliographic plundering'' and ``rumours of blackmail''~\citep{smf_statement}.
  \item OpenAI withdrew its sponsorship of a mathematics event at Caltech after criticism from researchers there~\citep{techcrunch_feud}.
  \item The Association for Human Mathematics, with 946 members, called on mathematicians ``to discontinue their work with OpenAI''~\citep{ahm_statement}.
  \item The OECD recorded the attribution dispute around the Navier--Stokes claim as an AI incident~\citep{oecd_incident}.
\end{itemize}

The French public broadcaster summarised the mood under the headline ``I even cried''. It reported Hugo Duminil-Copin, Fields medallist 2022, describing ``a monumental shock''~\citep{franceinfo_maths}.

\subsection{Recruitment}

As academic mathematics weakens, its strongest members move towards the laboratories.
\begin{itemize}[nosep]
  \item Jacob Tsimerman, Fields medallist 2026, took leave from the University of Toronto to join OpenAI, explaining: ``I thought going to a lab made the most sense at this moment''~\citep{vnexpress_tsimerman}.
  \item Ken Ono left his university post on extended leave to become founding mathematician of Axiom Math~\citep{wiki_ken_ono}.
  \item Mathematicians such as Levent Alpöge work at Anthropic~\citep{quanta_end_of_math}.
  \item \emph{Quanta Magazine} writes that ``companies such as OpenAI and Anthropic are competing directly against mathematicians (and poaching many of them)''~\citep{quanta_end_of_math}.
\end{itemize}

Below the stars, a market for mathematical labour has formed around the laboratories:
\begin{itemize}[nosep]
  \item contractors pay doctoral-level mathematicians \usd{70}--\usd{140} per hour to review AI-generated proofs for ``a leading AI research group''~\citep{mercor_job};
  \item Epoch AI paid up to \usd{7{,}500} per problem that defeated an OpenAI model~\citep{sciam_secret_meeting};
  \item the FrontierMath benchmark was commissioned by OpenAI, which ``retains ownership of these questions''~\citep{epoch_frontiermath}.
\end{itemize}
Columbia's Michael Harris describes the resulting position of mathematicians as that of ``Mechanical Turks''~\citep{harris_turks}. He also observes that ``the tech industry has been relying on the word of mathematicians, in their outreach to investors''~\citep{harris_exogenous}.

\subsection{Interpretation}

Taken together, these facts form a sequence:
\begin{enumerate}[nosep]
  \item the laboratories out-produce academic mathematics with internal systems;
  \item they use the results as public proof of inventive capacity, including towards investors;
  \item the academic path loses its attraction, its funding prospects and its claim to be needed;
  \item the strongest researchers move to the laboratories.
\end{enumerate}
One reading of the sequence is structural: the laboratories are displacing academic mathematics as the main producer of new results and drawing some of its researchers into the inventive capacity that an IP line requires. The record of this appendix is consistent with that reading. It does not test it, which would require data on the flows of researchers and research funding over several years, and the AI Index data cited above show no acceleration of the flow of new doctorates to industry. Mathematics comes first because it is the cleanest demonstration. The same sequence can be expected in chemistry, biology and materials science, the disciplines whose results are patentable.

\section{Context: United States Policy, 2025--2026}
\label{sec:politics}

This appendix documents context. It is not used in the derivations of the main text, and it concerns the United States only; European competition and patent authorities apply their own regimes (Section~\ref{sec:implications}). A laboratory that takes a share of the operating profit of production derived from its inventions in pharmaceuticals, defense and manufacturing might, in another era, attract U.S.\ competition authorities. The record of 2025--2026 suggests that the executive has subordinated competition policy to the goal of AI dominance, and that the state is itself designing institutions for intellectual property generated by AI.

\subsection{A state committed to dominance}

The administration stated its objective in its first week: ``to sustain and enhance America's global AI dominance''~\citep{eo_14179}. The July~2025 AI Action Plan opens with the President's call for ``unquestioned and unchallenged global technological dominance''~\citep{ai_action_plan}. It describes the expected outcome in terms that match the four target sectors of this paper: ``AI will enable Americans to discover new materials, synthesize new chemicals, manufacture new drugs, and develop new methods to harness energy---an industrial revolution''~\citep{ai_action_plan}. The Secretary of State added that ``winning the AI Race is non-negotiable''~\citep{wh_action_plan_release}. In September~2026 an executive order renamed the field: frontier systems ``increasingly represent not merely artificial intelligence, but a new era of Super Intelligence''~\citep{eo_14434}.

\subsection{Competition policy subordinated}

The Action Plan instructs the government to ``review all Federal Trade Commission (FTC) investigations commenced under the previous administration to ensure that they do not advance theories of liability that unduly burden AI innovation'', and to ``modify or set-aside'' final orders that do so~\citep{ai_action_plan}. The FTC applied the instruction: in December~2025 it vacated a consent order against an AI company on that basis~\citep{broadband_rytr}.

The FTC's chairman had already set the tone. In January~2025 he wrote that the Commission ``must not charge headlong to regulate AI. Such regulation could strangle this nascent technology in its cradle''. Of the staff report on the partnerships between Microsoft and OpenAI, and between Amazon, Google and Anthropic, he advised readers to ``skip Section 5 of the Report, or read it with tremendous skepticism''~\citep{ferguson_6b}.

The President described his own reasoning about the leading AI supplier: ``Look, we'll break this guy up'', then, on learning its market share, ``it would take at least 10 years to catch him \ldots\ And then I got to know Jensen, and now I see why''~\citep{techpolicy_trump}. The head of the Justice Department's Antitrust Division left in February~2026 amid tensions with the department's leadership and the White House~\citep{adn_slater}.

In March~2026 the Antitrust Division framed patents as a weapon of the AI race. It invoked ``a global race to harness the power of AI and other new technologies'' and stated that ``a robust intellectual property regime plays a big role in promoting innovation and competition''~\citep{doj_kallay}. An antitrust authority that defends strong patents in the name of the AI race is not positioned to challenge a model built on patents generated by AI.

Federal policy also aims to remove state-level constraints. An executive order of December~2025 created a federal task force to challenge state AI laws, and directed the FTC to state when such laws are pre-empted~\citep{eo_14365}. The investigations that remain open---the FTC's inquiry into Microsoft's cloud and AI business~\citep{bloomberg_ftc_msft}, and the Justice Department's remedies against Google's search monopoly~\citep{doj_google}---concern incumbents' control of distribution. They do not concern partnerships between AI laboratories and industry.

\subsection{The state as architect of AI-generated intellectual property}

The Genesis Mission, launched by executive order in November~2025, is presented as ``a historic national effort, comparable in urgency and ambition to the Manhattan Project''~\citep{eo_14363}. It mobilises the national laboratories of the Department of Energy and private partners for ``transformative scientific discovery''. Its domains include advanced manufacturing, biotechnology, critical materials, nuclear energy, quantum science and semiconductors~\citep{eo_14363}.

Its implementation section asks the government to:
\begin{quote}
``establish clear policies for ownership, licensing, trade-secret protections, and commercialization of intellectual property developed under the Mission, including innovations arising from AI-directed experiments''~\citep{eo_14363}.
\end{quote}
The U.S.\ government has thus put on its own agenda the question at the centre of this paper: who owns, licenses and commercialises inventions generated by AI.

The Department of Energy signed collaboration agreements with 24 organisations, including OpenAI, Anthropic, Google and Nvidia~\citep{doe_genesis_24}. By October~2026 partners had committed \usd{2.4}\,bn in tools and compute credits, of which \usd{200}\,m came from OpenAI and \usd{150}\,m from Anthropic~\citep{wh_science_2026}. The White House's science adviser summarised the purpose: to ``unlock breakthroughs in medicine, energy, materials science, and beyond''~\citep{wh_genesis_release}.

\subsection{The state as shareholder, and as a customer that wants to pay its way}

The administration has normalised taking equity and revenue shares in strategic technology companies:
\begin{itemize}[nosep]
  \item it took a 9.9\% stake in Intel~\citep{intel_usg};
  \item it became the largest shareholder of MP Materials, with a ten-year price floor and guaranteed purchase of output~\citep{mp_materials};
  \item it obtained ``15\% or more of the revenue generated from licensed sales'' of Nvidia chips to China~\citep{nvidia_10k_fy26};
  \item discussions on a possible government stake in OpenAI were reported in June~2026~\citep{wiki_openai}.
\end{itemize}
A state that itself takes a share of production in exchange for what it contributes has no doctrinal objection to a laboratory doing the same.

The state will not, however, pay for the build-out. After OpenAI's chief financial officer mentioned a federal ``backstop'', the White House's AI adviser replied: ``There will be no federal bailout for AI''~\citep{tbpn_backstop}. The introductory offers at one dollar per agency have given way to consumption-based pricing: the General Services Administration's September~2026 agreement with OpenAI charges per use at a discount~\citep{gsa_openai_2026}.

The 2026 exclusion of Anthropic from federal defense work, described in Section~\ref{sec:sectors}, completes the picture. The state chooses its partners and sets the terms, and it rewards the laboratories that accept them.

\subsection{The money has to come in}

The political economy therefore points in one direction:
\begin{itemize}[nosep]
  \item the state wants dominance and will not finance the laboratories' losses;
  \item it has subordinated antitrust to the AI race and defends strong patents;
  \item it is writing the rules for intellectual property generated by AI;
  \item it already takes equity and revenue shares itself.
\end{itemize}
The laboratories need to make money, and the policy environment leaves them free to do so through the route described in this paper. Where the conditions of Theorem~\ref{thm:paas} hold, Patent-as-a-Service is commercially attractive, and the political environment does not obstruct it.

\end{document}